\documentclass[10pt]{article}
\usepackage{etexcmds}
\usepackage[a4paper,top=2.6cm,bottom=2.6cm,left=2.7cm,right=2.7cm]{geometry} 
\usepackage{amsmath}%
\usepackage{amsthm}%
\usepackage{amsfonts}%
\usepackage{amssymb}%
\usepackage{mathrsfs}
\usepackage{braket}					
\usepackage{thmtools}
\usepackage{mathtools}
\usepackage{enumitem}
\usepackage{xcolor}%
\usepackage{graphicx}%
\usepackage{bm}
\usepackage{tikz}%
\usetikzlibrary{positioning,automata}%
\usetikzlibrary{cd}%
\usetikzlibrary{arrows,decorations,backgrounds,calc,shapes}
\usetikzlibrary{arrows.meta}
\usepackage{float}%
\usepackage{etoolbox}
\usepackage{changepage}
\usepackage{upgreek}
\usepackage{nccmath}    
\usepackage{comment}
\usepackage{ifthen}
\usepackage{dsfont}

\usepackage[colorinlistoftodos]{todonotes}

\usepackage{graphicx,subcaption}
\usepackage{booktabs} 
\usepackage{caption}                      
\usepackage{quoting} 
\usepackage{soul} 
\usepackage{natbib}
\usepackage[english]{babel}
\usepackage[utf8]{inputenc}
\usepackage[T1]{fontenc}
\usepackage{csquotes} 
\usepackage[left = `,%
right = ',%
leftsub = ``,%
rightsub = '']{dirtytalk} 
\MakeRobust{\say}
\newcommand{\Say}{\enquote}
\usepackage{epigraph}
\makeatletter
\patchcmd{\epigraph}{\@epitext{#1}}{\itshape\@epitext{#1}}{}{}
\makeatother
\usepackage{titlesec}
\titleformat{\section}
  {\normalfont\sc\centering}
  {\thesection}{1em}{}
\titleformat{\subsection}
  {\normalfont\centering}
  {\normalfont\sc\centering\thesubsection}{1em}{}{}
\titleformat{\subsubsection}
  {\normalfont\slshape\centering}
  {\normalfont\sc\centering\thesubsubsection}{1em}{}{}
\titleformat{\paragraph}[runin]
{\normalfont\slshape\normalsize}{\theparagraph}{1em}{}[.]
\makeatletter
\g@addto@macro\@floatboxreset\centering
\makeatother
\DeclareMathOperator{\supp}{supp}

\DeclareMathOperator*{\argmax}{arg\max}

\makeatletter
\def\th@plain{%
  \thm@notefont{}
  \itshape 
}
\def\th@definition{%
  \thm@notefont{}
  \normalfont 
}
\makeatother
\numberwithin{equation}{section}
\usepackage{stmaryrd}

\SetSymbolFont{stmry}{bold}{U}{stmry}{m}{n}
\DeclareMathAlphabet{\mathsfit}{\encodingdefault}{\sfdefault}{m}{sl}

\DeclareMathAlphabet{\mathbbsf}{U}{bbold}{m}{n}
\usepackage[bbgreekl]{mathbbol}

\DeclareSymbolFontAlphabet{\mathbbm}{bbold}
\DeclareSymbolFontAlphabet{\mathbb}{AMSb}
\newcommand{\mscr}{\mathscr}

\newcommand{\mbb}{\mathbb}

\newcommand{\Reals}{\mathbb{R}}

\newcommand{\varep}{\varepsilon}

\newcommand{\defined}{:=}

\newcommand{\abs}[1]{\left\lvert#1\right\rvert}				
\newcommand{\diff}{\mathrm{d}}

\newcommand{\convexhull}{\mathrm{co}}
\newcommand{\ProbMeas}{\mathcal{P}}
\newcommand{\GameForm}{\Phi}
\newcommand{\Players}{P}
\newcommand{\sender}{\mathrm{s}}
\newcommand{\receiver}{\mathrm{r}}
\newcommand{\States}{\Theta}
\newcommand{\state}{\theta}
\newcommand{\stateH}{\theta^H}
\newcommand{\stateL}{\theta^L}
\newcommand{\PsyGame}{\Psi}
\newcommand{\Actions}{A}
\newcommand{\action}{a}
\newcommand{\Inv}{I}
\newcommand{\NoInv}{N}
\newcommand{\Strats}{S}
\newcommand{\strat}{s}
\newcommand{\MStrats}{\Sigma}
\newcommand{\mstrat}{\sigma}
\newcommand{\utility}{u}
\newcommand{\guilt}{\gamma}
\newcommand{\belief}{\beta}
\newcommand{\prior}{\pi_{0}}
\newcommand{\posterior}{\pi}
\newcommand{\posteriorH}{\posterior_{\messagefun, \msg^{H}}}
\newcommand{\posteriorL}{\posterior_{\messagefun, \msg^{L}}}
\newcommand{\Bayesposterior}{\pi^{*}}
\newcommand{\Ibeliefs}{\alpha^{1}_\sender}
\newcommand{\IIbeliefr}{\beta^{2}_\receiver}
\newcommand{\Benchmark}{\mathbb{B}}
\newcommand{\lcutoffI}{\kappa^{I}}
\newcommand{\hcutoffN}{\kappa^{N}}
\newcommand{\DifferenceI}{\bm{\Delta}^{\Inv}}
\newcommand{\materialpay}{\mathsf{m}}
\newcommand{\EV}{\mbb{E}}	
\newcommand{\EU}{\mathbb{U}}
\newcommand{\BR}{\mathsf{BR}}
\newcommand{\AdvantageI}{\mbb{A}^{\Inv}}
\newcommand{\ExpdifferenceI}{\mathbbm{\Delta}^{I}}
\newcommand{\VaryingMessages}{\bar{M}}
\newcommand{\Messages}{M}
\newcommand{\messagefun}{\mu}
\newcommand{\FamMessageFuns}{\mscr{M}}
\newcommand{\FamMessageFunsDouble}{\FamMessageFuns_{2}}
\newcommand{\msg}{m}
\newcommand{\msgH}{\msg^H}
\newcommand{\msgL}{\msg^L}
\newcommand{\unmessagefun}{\messagefun^{0}}
\newcommand{\fullmessagefun}{\messagefun^{\bullet}}
\newcommand{\threshold}{\tau}
\newcommand{\GPBEresp}{\widehat{\mathcal{R}}^{\guilt}_\receiver}
\newcommand{\pureGPBEresp}{\widehat{\mathcal{P}}^{\guilt}_\receiver}
\newcommand{\minenvelopevalue}{\underline{\rho}^{\guilt}}
\newcommand{\maxenvelopevalue}{\overline{\rho}^{\guilt}}
\newcommand{\robustvalue}{\rho^{\guilt}_{*}}
\newcommand{\cheapmsg}{c}                   
\newcommand{\CheapMessages}{C}
\newcommand{\countermsg}{\overline{c}}                   
    
\newcommand{\countermessagefun}{\nu} 
\newcommand{\eqstrat}{\widehat{\strat}}
\newcommand{\eqmstrat}{\widehat{\sigma}}
\newcommand{\eqposterior}{\widehat{\posterior}}
\newcommand{\eqIbeliefs}{\widehat{\alpha}^{1}_\sender}
\newcommand{\eqIIbeliefr}{\widehat{\beta}^{2}_\receiver}
\newcommand{\eqSignals}{\Messages}
\newcommand{\eqmessagefun}{\widehat{\messagefun}}
\newcommand{\equnmessagefun}{\eqmessagefun^{0}}
\newcommand{\eqthreshold}{\widehat{\threshold}}
\newcommand{\eqGPBEresp}{\widehat{\rho}^{\guilt}_{\receiver}}
\newcommand{\eqGPBErespSP}{\widehat{\rho}^{\mathsf{SP}}_{\receiver}}
\newcommand{\eqGPBEhull}{\widehat{R}^{\guilt}_{\receiver}}
\newcommand{\upperenvelope}{\overline{e}^{\guilt}}
\newcommand{\lowerenvelope}{\underline{e}^{\guilt}}
\newcommand{\eaInv}{\iota^{\mathsf{ea}}}
\newcommand{\eqeaInv}{\widehat{\iota}^{\mathsf{ea}}}
\newcommand{\blindsInv}{\iota^{\mathsf{B}}}

\def\SetVertic{\egroup\;\hspace{-0.1cm}\middle|\hspace{-0.1cm}\;\bgroup}
{\catcode`\|=\active
  \xdef\Sets{\protect\expandafter\noexpand\csname Sets \endcsname}
  \expandafter\gdef\csname Sets \endcsname#1%
  	{\hspace{-0.05cm}\left\{\hspace{-0.08cm}%
     		\:{
     			\mathcode`\|32768\let|\SetVertic
     		#1}
     		\:\hspace{-0.08cm}\right\}}
}

{\catcode`\|=\active
  \xdef\Round{\protect\expandafter\noexpand\csname Round \endcsname}
  \expandafter\gdef\csname Round \endcsname#1{\left(%
     \:{
     \mathcode`\|32768\let|\SetVertic
     #1}\:\right)}
}

{\catcode`\|=\active
  \xdef\Rounds{\protect\expandafter\noexpand\csname Rounds \endcsname}
  \expandafter\gdef\csname Rounds \endcsname#1%
  	{\hspace{-0.05cm}\left(\hspace{-0.08cm}%
     		\:{
     			\mathcode`\|32768\let|\SetVertic
     		#1}
     		\:\hspace{-0.08cm}\right)}
}

{\catcode`\|=\active
  \xdef\Square{\protect\expandafter\noexpand\csname Square \endcsname}
  \expandafter\gdef\csname Square \endcsname#1{\left[%
     \:{
     \mathcode`\|32768\let|\SetVertic
     #1}\:\right]}
}

{\catcode`\|=\active
  \xdef\Squares{\protect\expandafter\noexpand\csname Squares \endcsname}
  \expandafter\gdef\csname Squares \endcsname#1%
  	{\hspace{-0.05cm}\left[\hspace{-0.08cm}%
     		\:{
     			\mathcode`\|32768\let|\SetVertic
     		#1}
     		\:\hspace{-0.08cm}\right]}
}

{\catcode`\|=\active
  \xdef\Angle{\protect\expandafter\noexpand\csname Angle \endcsname}
  \expandafter\gdef\csname Angle \endcsname#1{\left\langle%
     \:{
     \mathcode`\|32768\let|\SetVertic
     #1}\:\right\rangle}
}

{\catcode`\|=\active
  \xdef\Angles{\protect\expandafter\noexpand\csname Angles \endcsname}
  \expandafter\gdef\csname Angles \endcsname#1%
  	{\hspace{-0.05cm}\left\langle\hspace{-0.08cm}%
     		\:{
     			\mathcode`\|32768\let|\SetVertic
     		#1}
     		\:\hspace{-0.08cm}\right\rangle}
}
\usepackage{varioref}
\usepackage[pagebackref,hypertexnames=false]{hyperref}
\usepackage[noabbrev,nameinlink]{cleveref}
\Crefname{paragraph}{Section}{Sections}
\definecolor{egtgreen}{RGB}{75, 155, 8}
\definecolor{egtpurple}{RGB}{10, 33, 128}
\definecolor{egtred}{RGB}{103, 25, 15}
\definecolor{burgundy}{rgb}{0.5, 0.0, 0.13}
\definecolor{cyanp}{RGB}{45,129,173}
\definecolor{figureblue}{RGB}{54,88,110}
\definecolor{figurecopper}{RGB}{151,91,68}
\definecolor{figurecharcoal}{RGB}{83,89,93}
\hypersetup{colorlinks=true,linkcolor={egtred},citecolor=green!50!black,bookmarksnumbered=true}
\hypersetup{%
  pdfcreator={},
  pdfsubject={},%
  pdfproducer={},%
pdfinfo={%
  Title={Persuading a Guilty Conscience: Expectation Steering in Information Design},%
  Author={Guarino, Pf., Innocenti, F., Manzoni, E., Vaccari, F.},%
  ModDate={ },%
  CreationDate={ }%
}%
}
\newcommand{\mref}[2][cyanp]{%
\hypersetup{linkcolor=#1}%
\cref{#2}%
\hypersetup{linkcolor=burgundy}%
}
\newcommand{\Mref}[2][cyanp]{%
\hypersetup{linkcolor=#1}%
\Cref{#2}%
\hypersetup{linkcolor=burgundy}%
}
\newcommand{\Sref}[2][burgundy]{%
\hypersetup{linkcolor=#1}%
\Cref{#2}%
\hypersetup{linkcolor=burgundy}%
}
\usepackage{xpatch}
\makeatletter
\patchcmd{\BR@backref}{\newblock}{\newblock[}{}{}
\patchcmd{\BR@backref}{\par}{]\par}{}{}
\makeatother
\theoremstyle{plain}
\newtheorem{theorem}{Theorem}
\newtheorem{definition}{Definition}[section]
\newtheorem{proposition}[theorem]%
{Proposition}
\newtheorem{lemma}[theorem]{Lemma}
\newtheorem{corollary}[theorem]{Corollary}

\newtheorem{remark}{Remark}[section]
\theoremstyle{definition}

\newtheorem{assumption}{Assumption}
\theoremstyle{remark}
\newtheoremstyle{named}{}{}{\itshape}{}{\bfseries}{.}{.5em}{\thmnote{#3}}
\theoremstyle{named}

\makeatletter
\newtheoremstyle{axioms}{}{}{\itshape}{}{\bfseries}{.}{.5em}%
{#1 \thmnumber{#2} \@ifnotempty{#3}{ (\thmnote{#3})}}
\renewcommand\thmcontinues[1]{Continued}
\makeatletter
\def\thm@space@setup{%
  \thm@preskip=0.5cm 
  \thm@postskip=\thm@preskip 
}
\makeatother
\makeatletter
\newtheoremstyle{case}
  {5pt}
  {5pt}
  {\addtolength{\@totalleftmargin}{0em}
   \addtolength{\linewidth}{-1em}
   \parshape 1 1em \linewidth}
  {}
  {\normalfont}
  {.}
  {.5em}
  {}
\makeatother

\theoremstyle{case}

\AtEndEnvironment{proof}{\setcounter{step}{0}}
\AtEndEnvironment{proof}{\setcounter{Cases}{0}}
\newlength{\claimblockindent}
\makeatletter
\newcommand{\claimblockgeometry}{%
  \advance\@totalleftmargin by \claimblockindent
  \advance\linewidth by -2\claimblockindent
  \parshape 1 \@totalleftmargin \linewidth
  \parindent=0pt%
}
\makeatother

\newtheoremstyle{myclaimstyle} 
    {\topsep}                    
    {\topsep}                    
    {\itshape\claimblockgeometry} 
    {\parindent}                 
    {\itshape}                   
    {.}                          
    {.5em}                       
    {\thmname{#1}\thmnumber{~\ensuremath{#2}}\thmnote{ (#3)}}  

\theoremstyle{myclaimstyle}

\newtheorem{claim}{Claim}

\AtBeginEnvironment{proof}{\setcounter{claim}{0}\setcounter{proofclaim}{0}}
\declaretheoremstyle[
  spaceabove=3pt, spacebelow=6pt,
  headfont=\normalfont\itshape,
  notefont=\mdseries,
  bodyfont=\normalfont,
  postheadspace=.5em
]{innerproof}

\renewcommand\thmcontinues[1]{}

\declaretheoremstyle[
  spaceabove=3pt, spacebelow=6pt,
  headfont=\normalfont\itshape,
  notefont=\mdseries,
  bodyfont=\normalfont\claimblockgeometry,
  headindent=\parindent,
  postheadspace=.5em
]{proofclaimstyle}

\declaretheorem[style=proofclaimstyle, name=Proof of Claim, qed=$\square$]{proofclaim}
\renewcommand\thmcontinues[1]{}
\makeatletter
\AfterEndEnvironment{proofclaim}{\@afterindentfalse\@afterheading}
\makeatother
\usepackage{datetime}
\makeatletter
\newcommand\Romanmonth{\@Roman{\month}}
\makeatother
\newdateformat{mydate}{\THEDAY.\Romanmonth.\THEYEAR}
\title{\vspace{-1.3cm}Persuading a Guilty Conscience:\\Expectation Steering in Information Design%
\\ 
}
\author{%
{Pierfrancesco Guarino,\thanks{%
University of Udine (Department of Economics and Statistics -- DIES). %
\textit{E-mails:} \texttt{pf.guarino@hotmail.com} \& %
\texttt{pierfrancesco.guarino@uniud.it}.} } %
{Federico Innocenti,\thanks{%
 	University of Konstanz (Department of Economics). %
 	\textit{E-mail:} \texttt{f.innocenti93@gmail.com}.} } %
{Elena Manzoni,\thanks{%
 	University of Bergamo (Department of Economics). %
 	\textit{E-mail:} \texttt{elena.manzoni@unibg.it}.} } %
{\ \& }%
Federico Vaccari\thanks{%
 	University of Bergamo (Department of Economics). %
 	\textit{E-mail:} \texttt{vaccari.econ@gmail.com}.}%
}
\date{\mydate\today}
\newcommand{\gimvtarget}[1]{\hypertarget{gimv-#1}{}}
\begin{document}


\renewcommand\thmcontinues[1]{Continued}

\maketitle
\gimvtarget{paper-front}


\vspace{-0.5cm}

\begin{abstract}%
\noindent %
We study Bayesian persuasion when a receiver experiences guilt from disappointing a sender's expectations. Information design shapes not only beliefs about the state, but also what the receiver believes the sender expects (expectation steering). Guilt generates mixed-strategy equilibria and continuation-equilibrium multiplicity, allowing identical posteriors to support different actions, and can make the sender's expected payoff non-monotonic in guilt. We characterize optimal information structures under equilibrium selection: robust information design reproduces the standard Bayesian persuasion benchmark, whereas sender-favorable selection raises the probability of the sender's preferred action. Extensions show that sender self-persuasion can strengthen persuasion, whereas receiver communication can counteract it.

\bigskip


\end{abstract}

\tableofcontents

\bigskip

\epigraph{\Say{I'm not a shouter. I find that what was always effective with me as a kid, and Michelle and I find it effective with our kids, is just making people feel really guilty.}}
{---Barack Obama (\emph{The Guardian}, December 18, 2008)}

\epigraph{\Say{My biggest tool is love and caring and inspiring them to be all that they can be, but sometimes that doesn't work. So my sledgehammer is guilt. I use guilt.}}%
{---Paul Assaiante (\emph{Hartford Courant}, April 27, 2013)}

\section{Introduction}
\label{sec:introduction}

\subsection{Motivation \& Results}
\label{subsec:motivation_results}

One of the tenets of modern economics is that \emph{information} influences behavior. However, it is important to observe that such an influence does not arise \say{in a vacuum}, with \emph{emotions} playing a crucial role in the way in which information is processed and, as such, with their presence having an impact on behavior. Thus, it is this very point that we address in this paper: in particular, given that the realm of emotions is vast and multifaceted, we investigate in a persuasion setting \emph{à la} \cite{Kamenica_Gentzkow_2011} the impact that the receiver's feeling of \emph{guilt}---as capturing a \say{psychological} cost coming from disappointing the sender's expectations---can have on the receiver's behavior.

Our decision to focus on guilt as our \say{emotion of choice} with respect to persuasion is rather natural. On one side, guilt has already been operationalized in economic theory and its role in regulating social interactions and influencing individual behavior has been extensively studied both in applications and in experiments, with the present work in a position to build upon this literature.\footnote{See \Sref{subsec:related_literature}.} On the other side, guilt is---quite simply---a pervasive phenomenon in interpersonal relationships.\footnote{See, for example, \cite{Baumeister_et_al_1994} along with \cite{Elster_1989,Elster_1996}.} As such, it is natural to investigate how the presence of a receiver that can \say{feel guilty} is going to affect the choices of a sender who wants to persuade such a receiver, which is exactly what we accomplish in this work. In particular, standard information design \emph{à la} \cite{Kamenica_Gentzkow_2011}  models an environment where a---female---sender designs and commits to an information structure with the goal of shifting the---male---receiver's beliefs about the state of nature, to actually induce a change in the action perceived as optimal by him. Now, by incorporating the presence of guilt into this framework, we uncover an additional \say{persuasion channel}: by assuming that the receiver suffers a form of \say{disutility} when he believes his action has disappointed the sender (i.e., when he believes his action has fallen short in meeting the sender's expectations), we show that the sender can actually choose the information structure to shape the receiver's inference about her own expectations, raising the \say{psychological} cost of non-compliance. As a result, we identify \emph{expectation steering} as the central mechanism proper of information design in the presence of guilt. 

Thus, from a formal standpoint, our starting point lies in carefully distinguishing the theoretical objects upon which our endeavor is based. In particular, we build our framework around four notions:
\begin{enumerate}[leftmargin=*] 
\item that of game \emph{form}, which captures an interaction between a---female---sender and a---male---receiver, built on the notion of material payoff;

\item that of \emph{information structure}, to formally describe the device employed by the sender to persuade the receiver; 

\item that of \emph{belief-dependent game}, to internalize the presence of \emph{guilt} in the utility function of the receiver via a fixed nonnegative guilt parameter, which takes value $0$ when the receiver does not feel guilty, and the presence of the sender's first-order beliefs over the receiver's chosen action, which in turn induce the sender's expectations, \emph{and} receiver's second-order beliefs over the sender's first-order beliefs;\footnote{See \Sref{sec:discussion} \Say{Reduced Form Analysis} with respect to this point.}

\item that of a \emph{solution concept}, namely, a version of \emph{perfect Bayesian equilibrium},\footnote{As it is well known, there is no \emph{unique} notion of perfect Bayesian equilibrium. Here, we are referring to the one studied in \cite{Fudenberg_Tirole_1991}.} called \Say{Guilt-Dependent Perfect Bayesian Equilibrium}, which takes into account the specific elements of our framework as captured in Point (3), where we focus both on receiver's threshold pure strategies (i.e., pure strategies where the pure action chosen depends on a threshold over the receiver's posteriors) and mixed strategies.
\end{enumerate}

Given the theoretical framework described above and the benchmark result \emph{à la} \cite{Kamenica_Gentzkow_2011} with guilt parameter equal to $0$ that we capture in \Mref{lem:Kamenica_Gentzkow_2011}, in \Sref{sec:analysis}, we perform the analysis by fixing the guilt parameter as (strictly) positive. Thus, first of all, we introduce two cutoffs over posteriors, namely, a material cutoff, which is the value such that for all the posteriors above it investment is materially optimal, and the guilt-adjusted cutoff, which is the value such that guilt can \say{sustain} investment for all the posteriors at or above it. Building on this, we study how the receiver responds to a given message by addressing both the case of pure and mixed strategies. In particular, the receiver feels guilty when he disappoints the sender's expectations, with these expectations depending on how he is expected to act. Hence, his optimal action depends \emph{both} on his posterior belief \emph{and} on what he believes the sender expects him to do. As a result, guilt does not merely lower the posterior at which investment can be sustained, but it also creates an \emph{overlap region} of posteriors where both non-investment and investment are equilibrium continuation behavior, with an interior mixed response also available strictly inside it. In the mixed response, the receiver's probability of investing is pinned down by indifference and---interestingly---decreases both in the posterior and in the intensity of guilt: the more materially attractive investment is \emph{or} the stronger guilt is, the lower the expected investment needed to keep the receiver indifferent. 

Despite this multiplicity, two messages suffice for several purposes. By \Mref{prop:outcome_equivalence}, every pure equilibrium is outcome-equivalent for the sender to one in which she uses at most two messages and the receiver follows a threshold strategy. The receiver's expected utility is weakly higher in the latter equilibrium by \Mref{cor:outcome_equivalence}. For a fixed mixed continuation response that depends only on the posterior, \Mref{prop:two_messages_mixed} shows that two messages suffice whenever a sender-optimal message function exists. Different labels can nevertheless support different responses at the same posterior.

Given the two-message reduction described in the previous paragraph, we proceed by addressing pure and mixed equilibria. Thus, in \emph{pure equilibria}, where the focus is on threshold pure strategies as described above, we show in \Mref{th:pure_GPBE} that either the receiver invests after every message or the sender splits the prior into two posteriors, one ruling out the high state and one equal to a threshold compatible with a Guilt-Dependent Perfect Bayesian Equilibrium. In particular, if guilt is strong enough relative to the prior, in \Mref{cor:pooling_pure_GPBE} we show that the sender induces investment for sure without revealing anything; otherwise, as we show in \Mref{cor:persuasive_pure_GPBE}, her best pure equilibrium sends the \say{invest} message as often as possible by making the receiver exactly as optimistic as the guilt-adjusted cutoff, rather than the material cutoff as in standard Bayesian persuasion. Moving to \emph{mixed equilibria}, we solve the sender's problem via concavification: in \Mref{prop:sender_moderate_guilt} we show that, under \say{moderate guilt}, the optimal investment probability under the selected continuation response coincides with that attainable in the sender's best pure equilibrium; in \Mref{prop:sender_opt_high_guilt} we show that, under \say{high guilt}, the sender optimally induces two posteriors, namely, one ruling out the high state and one equal to the material cutoff, with the receiver investing for sure after the latter and with a probability that falls with guilt after the former. As a consequence, \Mref{prop:Vs_gamma} establishes that, under this selection, guilt has a non-monotonic effect on the sender's expected material payoff: first it increases it by lowering the posterior at which investment can be induced; it then leaves it unchanged once investment occurs with certainty; finally, it backfires, because stronger guilt lowers the investment probability that keeps the receiver indifferent.

To compare selections, \Mref{lem:response_correspondence} and \Mref{prop:response_envelopes} characterize the lowest and highest equilibrium investment probabilities at each posterior. Under the lower envelope the receiver invests only above the material cutoff. At that cutoff he is indifferent between the two pure continuation equilibria. Under the upper envelope he invests from the guilt-adjusted cutoff onward. By \Mref{prop:envelope_values}, the sender can approach the standard Bayesian persuasion value under the lower envelope. Under the upper envelope she obtains a strictly higher payoff, with investment certain whenever the prior is at or above the guilt-adjusted cutoff (\Mref{cor:envelope_values}). The difference measures the scope for expectation steering across selections. Moreover, any equilibrium that raises investment above the standard Bayesian persuasion benchmark leaves the receiver strictly worse off, even if he never disappoints her. We also show how two messages that induce the same posterior can sustain different investment probabilities.

We then ask who controls the expectation that enters the receiver's guilt. Under a robust criterion in the spirit of \cite{Dworczak_Pavan_2022}, the sender evaluates each message function at its least favorable continuation. The resulting supremum coincides with the benchmark value. Under \emph{self-persuasion}, the sender also designs a private message for herself. In \Mref{prop:self_persuasion} she attains the public sender-favorable value by observing the receiver's recommendation. This strictly improves on remaining blind when the prior lies below the guilt-adjusted cutoff. Learning only the state can weaken the expectation after a favorable recommendation in the low state. Finally, we consider the possibility that the receiver can communicate before acting. Cheap talk permits a continuation in which he signals when he intends not to invest and can then do so without disappointing the sender. A receiver who can commit to a reporting rule can implement the same continuation as under cheap talk. If the receiver plays this continuation after every experiment of the sender, choosing non-investment when materially indifferent, the sender's value falls to the robust value. 

Thus, in light of what we described above, a central implication of our analysis is that the presence of guilt makes \emph{expectation steering} an economic object: indeed, contrary to standard Bayesian persuasion, in the present context, the sender's information structure not only affects the receiver's posterior belief about the state of nature, but also affects the receiver's belief about the sender's expectations regarding the action he will choose. This additional belief object makes several institutional features payoff relevant that are immaterial in the canonical framework: whether the sender observes the realized message, whether the sender	coarsens her own information, whether the receiver can communicate with the sender, and whether the sender can restrict such communication. These features matter because they determine who controls the expectation benchmark entering the receiver's guilt term.

\subsection{Related Literature}
\label{subsec:related_literature}

This work contributes to two streams of literature. First of all, it contributes to \emph{information design}\footnote{See the surveys \cite{Kamenica_2019} and \cite{Bergemann_Morris_2019}, as well as the perspective on the topic described in \cite{Kamenica_et_al_2021}.} as originated in \cite{Kamenica_Gentzkow_2011}, who show that the value of committing to an information structure can be characterized by concavifying the sender's payoff as a function of the receiver's posterior. We also rely on the work on robust information design by \cite{Dworczak_Pavan_2022}, who study a designer who first maximizes her worst-case payoff over the receiver's exogenous information and the equilibrium selection, and then, among worst-case optimal policies, maximizes her expected payoff under her conjecture about both. Moreover, our need to explicitly introduce a game theoretical framework links the present work to the literature on Bayesian persuasion and game theory in the spirit of---among others---\cite{Bergemann_Morris_2016a, Bergemann_Morris_2016b}, \cite{Hedlund_2017}, \cite{Taneva_2019}, \cite{Mathevet_et_al_2020}, \cite{Koessler_Skreta_2023}, and \cite{Zeng_2026}. \cite{Bergemann_Morris_2016a} study Bayes correlated equilibrium, show that it characterizes the outcomes achievable under all information structures that expand a given one, and use it to compare information structures in games, whereas \cite{Bergemann_Morris_2016b} show how this concept reduces information design with many interacting receivers to a linear program, generalizing Bayesian persuasion. \cite{Hedlund_2017} studies persuasion by a sender who is privately informed about the state, so that the choice of the experiment itself acts as a signal. \cite{Taneva_2019} characterizes optimal information structures in finite games with multiple receivers, showing how private and correlated signals can benefit the designer. \cite{Mathevet_et_al_2020} develop a belief-based approach to information design in games, in which optimal designs are decomposed into a public and a private component. \cite{Koessler_Skreta_2023} study information design by a designer who is herself privately informed and characterize the resulting equilibrium outcomes. \cite{Zeng_2026} studies the persuasion of multiple interacting receivers under arbitrary equilibrium selection and possibly psychological preferences, characterizing when the sender can, without loss, categorize information through partitions. Differently from these contributions, in our setting the information structure determines not only the receiver's beliefs about the state, but also the sender's expectations about the receiver's action, which enter the receiver's payoff through guilt: hence, strategic interaction and equilibrium multiplicity arise even with a single receiver, with the present work characterizing optimal information structures explicitly under alternative equilibrium selections.

In second place, our analysis also contributes to the literature which incorporates psychological motivations into economic preferences by allowing utilities to depend on beliefs about strategies and outcomes in the spirit of \cite{Geanakoplos_et_al_1989}, who introduce psychological games in which payoffs depend on hierarchies of beliefs, and \cite{Battigalli_Dufwenberg_2009}, who extend this framework to dynamic games with updated beliefs about others' strategies and beliefs.\footnote{See also \cite{Battigalli_et_al_2019} for a general framework and \cite{Battigalli_Dufwenberg_2022} for a survey.} With respect to this literature, we focus specifically on \emph{guilt aversion}\footnote{See \Sref{sec:discussion} \Say{Testability} regarding the experimental literature on guilt aversion.} in line with \cite{Battigalli_Dufwenberg_2007}, who model guilt as the disutility of letting down others' expectations and show how it shapes equilibrium behavior in trust and related games.\footnote{See also \cite{Battigalli_et_al_2013}, who use guilt aversion to explain experimental evidence on deception in sender-receiver games.} Unlike this literature, which takes the players' information as given, we study how the sender---whose expectations the receiver dislikes disappointing---can design the information that shapes those very expectations.

Finally, blending the two aforementioned streams of literature, our paper also contributes to the growing list of contributions, such as \cite{Lipnowski_Mathevet_2018}, \cite{Schweizer_Szech_2018}, \cite{Mariotti_et_al_2023}, \cite{RiveraMora_2024}, and \cite{Eilat_Eliaz_2026}, that introduce belief-dependent preferences and psychological concerns in information economics at large. \cite{Lipnowski_Mathevet_2018} characterize optimal disclosure by a benevolent principal to an agent whose utility depends directly on her beliefs, as with anxiety or temptation. \cite{Schweizer_Szech_2018} study the optimal design of tests revealing life-changing information to an agent with anticipatory utility. \cite{Mariotti_et_al_2023} study credible information nudges for present-biased consumers and show that consumer-optimal nudges take a cutoff form. \cite{RiveraMora_2024} develops a revelation principle for mechanism design when agents' utilities depend on their hierarchical posterior beliefs about types, and applies it to auctions with image concerns. \cite{Eilat_Eliaz_2026} study information design and cheap talk when, due to negative reciprocity, the receiver's behavior or preferences turn against the sender as her communication strategy becomes less accurate. Whereas in these contributions the belief-dependent concerns are intrapersonal, relate to beliefs about types, or respond to how accurate the sender's design is, in our model the receiver's utility depends on another player's (i.e., the sender's) beliefs about his action, with information design operating by steering the expectations that trigger an interpersonal emotion.

\subsection{Synopsis}
\label{subsec:synopsis}

The remainder of the paper is organized as follows. In \Sref{sec:applications}, we describe potential applications for our model. In \Sref{sec:theoretical_framework}, we introduce the framework upon which our analysis is performed, with \Sref{sec:notation_benchmark} providing additional notation needed for our analysis along with a description of the benchmark information design result framed in our language. \Sref{sec:numerical_example} provides a first encounter with our results via a numerical example, whereas \Sref{sec:analysis} contains our full-fledged analysis. Finally, \Sref{sec:extensions} contains possible extensions to our model, with \Sref{sec:discussion} acting as a closure where we address various points stemming from our model. All the proofs of the results are relegated to \Sref{app:proofs}.

\section{Applications}
\label{sec:applications}\gimvtarget{paper-applications}

As pointed out in \Sref{subsec:motivation_results}, our model applies to environments where a sender commits to an information structure with the receiver caring not only about the state of nature, \emph{but also} about what the sender expected him to do.  It is this latter element which makes certain features relevant that are largely irrelevant in standard Bayesian persuasion. In particular, the following features---which are all manifestations of the \say{expectation-steering} channel---can all affect the receiver's perceived cost of disappointing the sender:
\begin{itemize}[leftmargin=*]
\item the labels attached to messages; 
\item the sender's own information; 
\item the presence of a receiver-to-sender communication channel.
\end{itemize}
Given that we address all these cases in our analysis in \Sref{sec:analysis} and \Sref{sec:extensions}, here we discuss real-world examples of these very phenomena.

\paragraph{Label Effects in Fundraising Categories} Fundraising guides recommend named giving tiers to charities.\footnote{See, for example, \cite{Weinger_2024}.} Consider a charity offering the same contribution opportunity under two labels. Even if the donor draws the same inference about the project's quality or urgency, the labels can differ in what he believes the charity expects him to give. In the model, distinct continuation equilibria at that posterior can sustain different probabilities of giving. The use of giving tiers illustrates the institutional practice. The two labels can also sustain the same probability of giving.
	
\paragraph{Sender Self-Persuasion in Clinical-Trial Governance} A Data Monitoring Committee may review unblinded interim results and recommend that a trial continue, change, or stop, while the sponsor remains blinded to the underlying comparisons.\footnote{See \cite{EMA_2005} and \cite{FDA_2006}.} The analogy concerns what the sponsor learns. In the model, suppose the sender observes the recommendation made to the receiver. After a favorable recommendation she expects investment, even in a low state pooled into that recommendation. If she instead learns only the state, her expectation in that low state is weaker. Committee guidance illustrates how an institution can separate a recommendation from the underlying data.
	
\paragraph{Receiver Communication in Fundraising Avoidance} In the field experiment of \citet{DellaVigna_et_al_2012}, a flyer announcing a fundraiser's visit reduced the probability that a household opened the door. Giving also fell when the flyer offered a \Say{Do Not Disturb} option. In our model the charity is the sender and the potential donor is the receiver. An advance refusal can lower the charity's expectation of a gift, allowing the donor to decline without disappointing that expectation. The experiment documents avoidance and social pressure. The model provides one interpretation of why advance communication may matter.
	
\bigskip
	
Taken together, these examples show the explanatory power of our model, which is---once more---built on the idea that, in the presence of guilt,  information design is not only about managing beliefs about the state of nature, but it is also about managing beliefs about expectations.

\section{Theoretical Framework}
\label{sec:theoretical_framework}

\subsection{Primitives}
\label{subsec:primitives}

In the following, we start by considering a doubleton set of \emph{states of nature} (henceforth, states) $\States \defined \Sets {\stateL, \stateH}$, where $\stateH$ (resp., $\stateL$) denotes the state \Say{High} (resp., \Say{Low}). Now, a \emph{game form with payoff uncertainty and material payoffs on} $\States$ (henceforth, material game) is a tuple
\begin{equation*}
\GameForm [\States] \defined \Angles { \Players, \prior, (\Actions_j, \materialpay_j)_{j \in \Players} },
\end{equation*}
where:
\begin{itemize}[leftmargin=*]
\item $\Players \defined \Sets { \sender, \receiver }$ denotes the set of \emph{players}, namely,  the \emph{sender} (she---viz., $\sender$) and the \emph{receiver} (he---viz., $\receiver$);
\item $\prior \in \ProbMeas (\States)$ denotes a full-support \emph{common prior} (henceforth, prior) on $\States$;\footnote{As it is customary, we let $\ProbMeas(X)$ denote the set of all ($\sigma$-additive) probability measures over an arbitrary set $X$.}

\item $\Actions_i$ is the \emph{set of actions} of player $i$, for every $i \in \Players$, where in particular $\Actions_\sender$ is a singleton irrelevant for the analysis (hence, not mentioned further) and $\Actions_\receiver \defined \Sets { \Inv, \NoInv }$, with $\Inv$ (resp.,  $\NoInv$) denoting action \Say{Invest} (resp., action \Say{Not Invest});

\item $\materialpay_i : \Actions_\receiver \times \States \to \Reals$ denotes  player $i$'s \emph{material payoff function}, where in particular we let $\materialpay_i (\action, \state)$ denote the material payoff from the receiver choosing action $\action \in \Actions_\receiver$ in state $\state \in \States$. 
\end{itemize}
Considering the notion of material game set forth above, the set of states $\States$ captures the presence of uncertainty via the prior $\prior$, with a \emph{belief} being any element $\belief \in \ProbMeas(\States)$. Since $\States$ is a doubleton, throughout this paper, we employ the canonical identification of $\ProbMeas (\States)$ with $[0,1]$ whenever possible: as a result, we represent each belief $\belief \in \ProbMeas (\States)$ via $\belief (\stateH) \in [0,1]$, e.g., $\prior$ stands for $\prior (\stateH)$ with $\prior (\stateL) = 1 - \prior$. 

Now, we make the following two initial assumptions concerning the players' material preferences. 

\begin{assumption}[Sender's Material Preferences]
\label{ass:sender_preferences}
We assume that 
\begin{equation}
\label{eq:sender_state_independence}
\materialpay_\sender (\action, \stateH) = \materialpay_\sender (\action, \stateL) 
\end{equation}
for every $\action \in \Actions_\receiver$ and
\begin{equation}
\label{eq:sender_preferences}
\materialpay_\sender (\NoInv, \state) < \materialpay_\sender (\Inv, \state) 
\end{equation}
for every $\state \in \States$.
\end{assumption}

\begin{assumption}[Receiver's Material Preferences]
\label{ass:receiver_preferences}
We assume that 
\begin{align*}
\materialpay_\receiver (\Inv, \stateL)  & < \materialpay_\receiver (\NoInv, \stateL) ,\\
\materialpay_\receiver (\NoInv, \stateH) & < \materialpay_\receiver (\Inv, \stateH) .
\end{align*}
\end{assumption}

Thus, concerning the sender, \Mref{ass:sender_preferences} captures that her material preferences are state-independent and that she prefers the receiver to take action $\Inv$ regardless of the state, whereas  \Mref{ass:receiver_preferences} captures that the receiver prefers action $\NoInv$ when the state is $\stateL$ and action $\Inv$ when the state is $\stateH$.  Hence, in light of \Mref{eq:sender_state_independence}, we simply write $\materialpay_\sender (\action)$ to refer to the sender's material payoff at a given action $\action \in \Actions_\receiver$ omitting the reference to a state $\state \in \States$.

In the following, given a state $\state \in \States$, we let 
\begin{equation*}
\DifferenceI_i (\state) \defined %
\materialpay_i (\Inv, \state) - %
\materialpay_i (\NoInv, \state) 
\end{equation*}
denote the \emph{state-dependent difference in player $i$'s material payoff} that arises from the receiver choosing $\Inv$ or $\NoInv$. In particular, concerning the sender, in light of \Mref{eq:sender_state_independence}, we write $\DifferenceI_\sender$ omitting any reference to a state $\state \in \States$. Thus, building on the notation just introduced, we rephrase \Mref{ass:sender_preferences} and \Mref{ass:receiver_preferences} via $\DifferenceI_i$.
	
\begin{remark}[Players' Material Preferences Differences]
\label{rem:players_preferences_differences}
We have
\begin{equation*}
0 < \DifferenceI_\sender
\end{equation*}
and
\begin{equation*}
\DifferenceI_\receiver (\stateL) < 0 < \DifferenceI_\receiver (\stateH) .
\end{equation*}
\end{remark}
	
Given that in the following, as it is customary, we let $\EV^p [r]$ denote the expected value of an arbitrary random variable $r$ evaluated with probability $p$, for any belief $\belief$ we let
\begin{equation}
\begin{aligned}
\label{eq:receiver_advantage_Inv}
\AdvantageI_\receiver (\belief) \defined & %
\, \EV^{\belief} \Squares { \materialpay_\receiver (\Inv, \state) - \materialpay_\receiver (\NoInv, \state) } \\%
= & \, \Squares { \belief \cdot \DifferenceI_\receiver (\stateH) } + \Squares { (1 - \belief ) \cdot \DifferenceI_\receiver (\stateL) } %
\end{aligned}
\end{equation}
denote the \emph{receiver's relative material expected \say{advantage} of choosing $\Inv$ over $\NoInv$}, with the previous---affine---formula naturally extended to every $x \in \Reals$.

\begin{remark}
\label{rem:advantage_property}
Given a belief $\belief$, $\AdvantageI_\receiver (\cdot)$ is continuous and strictly increasing in $\belief$, with $\AdvantageI_\receiver (0) < 0 < \AdvantageI_\receiver (1)$.
\end{remark}	
	
Finally, we introduce one last assumption, built on the new piece of notation just introduced.

\begin{assumption}[Receiver's Preferences given the Prior]
\label{ass:advantage_prior}
Given $\prior$, $\AdvantageI_\receiver (\prior) < 0$.
\end{assumption}

The rationale behind \Mref{ass:advantage_prior} is that, according to the prior $\prior$, the receiver strictly prefers $\NoInv$ to $\Inv$, which creates a tension between his and the sender's preferences as captured in \Mref{eq:sender_preferences} from \Mref{ass:sender_preferences}.

\subsection{Information Structures} 
\label{subsec:information_structures}\gimvtarget{paper-information}

In our definition of material game set forth in \Sref{subsec:primitives} we have that $\Actions_\sender$ is a singleton. However, the sender can provide evidence about the state $\theta$ by committing to a device that provides information about it, where the sender's commitment is perfect in the sense that the aforementioned device, called \Say{information structure}, actually chosen by the sender to convey information regarding the state is publicly observed and binding. 

Thus, an \emph{information structure on} $\States$ is a tuple $\Angles { \VaryingMessages , \messagefun }$, where $\VaryingMessages$ is a finite \emph{set of messages}
and $\messagefun \in  [\ProbMeas (\VaryingMessages)]^{\States}$ is a \emph{message function},\footnote{The message function is alternatively called \Say{experiment} (in the spirit of \cite{Blackwell_1953}) or \Say{signal function}. Also, here, as it is customary, given two sets $X$ and $Y$, we let $Y^X$ denote the set of all functions from $X$ to $Y$.} which induces a family of message distributions $(\messagefun ( \cdot | \state))_ {\state \in \States}$ on the finite set $\VaryingMessages$. Thus, for the purpose of our analysis, we fix a finite message space $\Messages$ by assuming that it satisfies the following richness assumption.

\begin{assumption}[Message Space Richness]
\label{ass:message_space_richness}
The finite message space $\Messages$ is such that there exist at least two distinct messages $\msgL$ and $\msgH$ with $\{\msgL, \msgH\} \subseteq \Messages$, i.e., $\abs{\Messages} \geq \abs{\States}$.
\end{assumption}

Fixing our finite message space $\Messages$ along with \Mref{ass:message_space_richness} allows us to identify a given information structure $\Angles { \Messages , \messagefun }$ via the corresponding message function $\messagefun$. Thus, given that we let 
\begin{equation}
\label{eq:unconditional_prob}
\messagefun (\msg)  \defined %
\Squares {\prior \cdot \messagefun (\msg | \stateH) }  + %
\Squares { (1- \prior)  \cdot \messagefun (\msg | \stateL ) }
\end{equation}
denote the \emph{unconditional probability of message $\msg$ given message function $\messagefun$}, and we let 
\begin{equation*}
\supp \messagefun \defined \Set { \msg \in \Messages | \messagefun (\msg) > 0 }
\end{equation*}
denote the support of the message function $\messagefun$. Now, in the following, we let  $\FamMessageFuns \defined [\ProbMeas (\Messages)]^{\States}$ denote the set of message functions on $\States$ given $\Messages$, with $\FamMessageFunsDouble \subseteq \FamMessageFuns$ denoting the subset of message functions such that $\supp \messagefun \subseteq \{\msgL, \msgH\}$ for every $\messagefun \in \FamMessageFunsDouble$, where it is worth mentioning that in the present setting with two states we have that $\FamMessageFunsDouble = [0,1]^2$.

Given a message function $\messagefun$, we let $\posterior_{\messagefun,\msg}$ denote the \emph{posterior belief over $\stateH \in \States$ (henceforth, posterior) induced by message function $\messagefun \in \FamMessageFuns$ and message $\msg \in \Messages$}, where $\posterior_{\messagefun} \defined (\posterior_{\messagefun, \msg})_{\msg \in \supp \messagefun}$ denotes the \emph{family of posteriors over $\stateH \in \States$ induced by message function $\messagefun \in \FamMessageFuns$}. Now, rather importantly, there is a posterior that deserves special attention.

\begin{definition}[Bayesian Posterior]
\label{def:Bayes_posterior}
Given a message function $\messagefun$ and a message $\msg \in \supp \messagefun$, the \emph{Bayesian posterior induced by message function $\messagefun \in \FamMessageFuns$ and message $\msg \in \supp \messagefun$} is the posterior
\begin{equation*}
\Bayesposterior_{\messagefun, \msg} \defined %
\dfrac{\prior \cdot \messagefun (\msg | \stateH) }{\messagefun (\msg) } ,
\end{equation*}
with $\Bayesposterior_{\messagefun} \defined (\Bayesposterior_{\messagefun,\msg})_{\msg \in \supp \messagefun}$.
\end{definition}

We deem a receiver \emph{Bayesian} if the receiver forms a Bayesian posterior for every $\messagefun \in \FamMessageFuns$ and $\msg \in \supp \messagefun$, with the induced distribution of posteriors \emph{Bayes plausible} if 
\begin{equation}
\label{eq:Bayes_plausibility}
\sum_{\msg \in \supp \messagefun} \messagefun (\msg)  \cdot \Bayesposterior_{\messagefun,\msg} = \prior ,
\end{equation}
i.e., if its expectation equals the prior. Now, a message function $\messagefun$ is
\begin{itemize}[leftmargin=*]
\item \emph{uninformative} if $\Bayesposterior_{\messagefun, \msg} = \prior$ for every $\msg \in \supp \messagefun$,\footnote{Alternatively, if $\messagefun \Rounds { \msg | \stateL } = \messagefun \Rounds { \msg | \stateH }$ for every $\msg \in \Messages$.} where we let $\unmessagefun$ denote an arbitrary uninformative message function on $\Messages$,

\item \emph{fully revealing} if  $\Bayesposterior_{\messagefun, \msg} \in \{0,1\}$ for every $\msg \in \supp \messagefun$, with $\fullmessagefun$ denoting a fully revealing message function on $\Messages$.
\end{itemize}
Thus, given that in the following we occasionally let $\posterior$ denote an arbitrary posterior, in light of the previous definition, a message function $\messagefun$ and a message $\msg \in \supp \messagefun$ \emph{implement posterior $\posterior$} if $\posterior = \Bayesposterior_{\messagefun, \msg}$, where this terminology naturally extends to a message function $\messagefun$ implementing a family of posteriors.

Thus, augmenting the notion of material game with a given information structure via a message function provides the following commonly known \emph{timeline} in the interaction:
\begin{enumerate}[leftmargin=*,label=\arabic*)]
\item the sender commits to a message function $\messagefun$;

\item the receiver observes $\messagefun$;

\item Nature draws a state $\state \in \States$ according to the prior $\prior$;

\item a message $\msg \in \Messages$ obtains according to $\messagefun ( \cdot | \state) \in \ProbMeas (\Messages)$;

\item the sender observes the message $\msg \in \Messages$;

\item finally, the receiver 
\begin{enumerate}[leftmargin=*,label=\roman*)]
\item observes $\msg \in \Messages$,

\item forms a posterior $\posterior_{\messagefun, \msg}$ about the realized $\state \in \States$,

\item chooses an action $\action \in \Actions_\receiver$.
\end{enumerate}
\end{enumerate}
One point regarding the timeline just described is that it is irrelevant whether it is the sender who observes the message first (as described above) or rather it is the receiver: what is crucial for the present model is that the receiver has to know that the sender does observe the message before he chooses his action.
	
Now, the introduction of information structures in this section provides support for \Mref{ass:advantage_prior}. Indeed, persuasion has bite only if $\AdvantageI_\receiver (\prior) < 0$, since the sender's problem is trivial when $\AdvantageI_\receiver (\prior) > 0$ in light of the fact that any message function $\messagefun$ that leaves the receiver's optimal action unchanged relative to the receiver's behavior at the prior belief is optimal.

\subsection{Belief-Dependent Games \& Preferences} 
\label{subsec:belief-dependent_games_preferences}

Building on the previous sections, a \emph{belief-dependent game} (henceforth, game) built on a material game $\GameForm [\States]$ is a tuple 
\begin{equation*}
\PsyGame [\States] \defined \Angles { \GameForm [\States] ,  (\Strats_j , \utility_j)_{j \in \Players} }
\end{equation*}
where:
\begin{itemize}[leftmargin=*]
\item $\Strats_i$ is player $i$'s set of \emph{strategies} for every $i \in \Players$, with $\Strats \defined \prod_{j \in \Players} \Strats_j$ and $\Strats_{-i} \defined \prod_{j \in \Players \setminus \{i\}} \Strats_j$;

\item $\utility_i$ is player $i$'s \emph{utility function}.
\end{itemize}

Regarding strategies, for the sender we focus only on \emph{pure} strategies with $\Strats_\sender \defined \FamMessageFuns$, whereas a \emph{pure strategy of the receiver} is a function
\begin{equation*}
\strat_\receiver : \FamMessageFuns \times \Messages \to \Actions_\receiver
\end{equation*}
with $\MStrats_\receiver$ denoting the set of \emph{mixed strategies of the receiver} as canonically defined, with the understanding that from now on we treat pure strategies as \emph{degenerate} mixed strategies (i.e., as degenerate random variables). Thus, in light of what we just introduced, in the following, a \emph{history} is a pair $(\messagefun, \msg)$.

Concerning the utility functions, for the sender we have that 
\begin{equation*}
\utility_\sender : \Actions_\receiver \to \Reals
\end{equation*}
is the \emph{sender's utility function} with $\utility_\sender \defined \materialpay_\sender$, i.e., sender's utility \say{collapses} to material payoff.\footnote{In principle, $\utility_\sender$ may depend on $\Theta$ as well, but given our assumptions it does not.} Now, 
given that $\ProbMeas (\Strats_\receiver)$ denotes the space of sender's first-order beliefs, in the following, we focus on  $\ProbMeas (\Actions_\receiver)$ as the relevant space for our analysis, since this is the one needed for the purpose of capturing the sender's beliefs regarding the \emph{action} eventually chosen by the receiver. Hence, we let 
\begin{equation*}
\Ibeliefs  :  \FamMessageFuns \times \Messages \to \ProbMeas (\Actions_\receiver) 
\end{equation*}
denote a \emph{history-dependent sender's first-order belief over the receiver's actions} (henceforth, first-order belief),\footnote{\label{foot:FOB}See \Sref{sec:discussion} \Say{Reduced Form Analysis} with respect to this point.} where we let
\begin{align}
\EV^{\Ibeliefs (\messagefun, \msg)} [\materialpay_{\sender}] \defined %
 \sum_{\action \in \Actions_\receiver} \Ibeliefs \Rounds {\action | \messagefun, \msg } \cdot  \materialpay_\sender(\action) 
& =  \Ibeliefs \Rounds {\Inv | \messagefun, \msg } \cdot  \materialpay_\sender(\Inv) + %
\big( 1 -  \Ibeliefs \Rounds {\Inv | \messagefun, \msg } \big) \cdot  \materialpay_\sender (\NoInv) \notag \\
& = \materialpay_\sender (\NoInv)+  \Ibeliefs \Rounds {\Inv | \messagefun, \msg } \cdot  \DifferenceI_\sender \label{eq:sender_expected_material} 
\end{align}
denote the \emph{sender's expected material payoff given first-order belief} $\Ibeliefs (\messagefun, \msg)$.

Regarding the receiver, first of all, we observe that $\ProbMeas \big(\Strats_\sender \times \ProbMeas (\Strats_\receiver) \big)$  denotes the set of the receiver's  second-order beliefs, i.e., receiver's beliefs over the sender's strategies \emph{and} the sender's beliefs regarding the receiver's action. Now, given that at every history $(\messagefun, \msg)$ every second-order belief of the receiver puts probability $1$ on $\messagefun \in \Strats_\sender$ and that---building on the notion of sender's first-order belief as introduced above---our focus is on $\ProbMeas (\Actions_\receiver)$ rather than on $\ProbMeas (\Strats_\receiver)$, we let
\begin{equation*}
\IIbeliefr : \FamMessageFuns \times \Messages \to \ProbMeas \big( \ProbMeas (\Actions_\receiver) \big) 
\end{equation*}
denote a \emph{receiver's second-order belief over the sender's first-order belief over the receiver's actions} (henceforth, second-order belief),\footnote{As for \Sref{foot:FOB}, see \Sref{sec:discussion} \Say{Reduced Form Analysis} with respect to this point.} from which we have
\begin{equation*}
\EV^{\IIbeliefr (\messagefun, \msg)} [ \Ibeliefs \Rounds { \Inv }] \defined %
\int_{\ProbMeas (\Actions_\receiver)} \Ibeliefs \Rounds { \Inv } \,  \diff \IIbeliefr (\messagefun, \msg) 
\end{equation*}
denoting the (payoff-relevant) \emph{receiver's expectation induced by the receiver's second-order belief $\IIbeliefr (\messagefun, \msg)$ over the sender's first-order beliefs over} $\Actions_\receiver$, with $\EV^{\IIbeliefr (\messagefun, \msg)} [ \Ibeliefs (\Inv)] \in [0,1]$. Now, given what we just introduced, we let 
\begin{equation*}
\Benchmark_\receiver [\IIbeliefr (\messagefun, \msg)] \defined%
\materialpay_\sender (\NoInv) + \EV^{\IIbeliefr (\messagefun, \msg)} [ \Ibeliefs \Rounds { \Inv }] \cdot \DifferenceI_\sender
\end{equation*}
denote the \emph{receiver's \say{benchmark} expectation given his second-order belief $\IIbeliefr (\messagefun, \msg) \in \ProbMeas \big( \ProbMeas (\Actions_\receiver) \big)$ of the sender's expectation given her first-order belief}, where it is immediate that $\Benchmark_\receiver [\IIbeliefr (\messagefun, \msg)] \in \Squares { \materialpay_\sender (\NoInv), \materialpay_\sender (\Inv) }$. Armed with this notion, we let
\begin{equation*}
\utility_\receiver : %
\Actions_\receiver \times \States \times \ProbMeas \big(\ProbMeas (\Actions_\receiver) \big)  \to %
\Reals
\end{equation*}
denote the \emph{receiver's utility function} defined as
\begin{equation}
\label{eq:receiver_utility_function}
\utility_\receiver \Rounds { \action , \state, \IIbeliefr (\messagefun, \msg) } \defined %
\materialpay_\receiver (\action , \state) - %
\guilt \cdot \max %
\Sets { \Benchmark_\receiver [\IIbeliefr (\messagefun, \msg)]  - \materialpay_\sender (\action) , 0}  ,
\end{equation}
which captures the idea that the receiver faces a trade-off between maximizing his material payoff and taking into account the sender's material expectation coming from the sender's belief over the receiver action, where $\guilt \in \Reals_{\geq 0}$ is a \emph{guilt sensitivity parameter} which---crucially---captures how relevant the component concerning the sender's expectation is for the receiver: thus, in particular, we have that the receiver's utility \say{collapses} to his material payoff (i.e., $\utility_\receiver = \materialpay_\receiver$) when $\guilt$ is equal to $0$. Now, given a history $(\messagefun, \msg)$, it should be observed that, whereas $\utility_\receiver \Rounds { \Inv  , \state, \IIbeliefr (\messagefun, \msg)} = \materialpay_\receiver (\Inv , \state)$, we actually have 
\begin{align}
\utility_\receiver \Rounds { \NoInv , \state, \IIbeliefr (\messagefun, \msg) } & = %
\materialpay_\receiver (\NoInv , \state) - \guilt \cdot %
\Squares { \Benchmark_\receiver [\IIbeliefr (\messagefun, \msg)]  - \materialpay_\sender (\NoInv) } %
\notag \\
& = %
\materialpay_\receiver (\NoInv , \state) - \guilt \cdot %
\Squares { \materialpay_\sender (\NoInv) + \EV^{\IIbeliefr (\messagefun, \msg)} [\Ibeliefs (\Inv)] \cdot \DifferenceI_\sender  - \materialpay_\sender (\NoInv) } %
\notag \\ 
& = \materialpay_\receiver (\NoInv , \state) - \guilt \cdot %
\EV^{\IIbeliefr  (\messagefun, \msg)} [\Ibeliefs (\Inv) ] \cdot \DifferenceI_\sender  %
\label{eq:receiver_utility_function_NoInv},
\end{align}
in light of the fact that the first equality comes from \Mref{eq:receiver_utility_function} due to $\Benchmark_\receiver [\IIbeliefr(\messagefun, \msg) ]  - \materialpay_\sender (\NoInv) \geq 0$.

Finally, building on the previous notions, given a history $(\messagefun, \msg)$, we let
\begin{equation}
\begin{aligned}
\label{eq:receiver_expected_utility}
\EU_\receiver \Rounds{ \mstrat_\receiver \Rounds { \messagefun, \msg } , \posterior_{\messagefun, \msg}, \IIbeliefr (\messagefun, \msg)} %
\defined %
\posterior_{\messagefun, \msg} \cdot %
\Bigg( & \sum_{\action \in \Actions_\receiver} %
\mstrat_\receiver \Rounds{ \action | \messagefun, \msg } \cdot %
\utility_\receiver \Rounds{ \action, \stateH, \IIbeliefr (\messagefun, \msg) } \Bigg) + \\%
& (1 - \posterior_{\messagefun, \msg}) \cdot %
\Bigg( \sum_{\action \in \Actions_\receiver} %
\mstrat_\receiver \Rounds{ \action | \messagefun, \msg } \cdot %
\utility_\receiver \Rounds{ \action, \stateL, \IIbeliefr (\messagefun, \msg) } \Bigg)
\end{aligned}
\end{equation}
denote the \emph{von Neumann--Morgenstern (expected) utility of the receiver given posterior $\posterior_{\messagefun, \msg}$ induced by history $(\messagefun, \msg)$, and second-order belief $\IIbeliefr (\messagefun, \msg)$}, which---naturally---captures the idea that the receiver chooses a possibly mixed action $\mstrat_\receiver \Rounds{ \cdot | \messagefun, \msg } \in \ProbMeas (\Actions_\receiver)$ with posterior $\posterior_{\messagefun, \msg}$ after having observed message $\msg \in \Messages$ by taking into account his second-order belief $\IIbeliefr (\messagefun, \msg)$.

\subsection{Equilibrium Notion} 
\label{subsec:equilibrium_notion}

Given a game $\PsyGame [\States]$, we want to obtain behavioral predictions given assumptions of interest. Thus, building on \Mref{eq:receiver_expected_utility}, given a history $(\messagefun, \msg)$, a posterior $\posterior_{\messagefun, \msg}$ and a second-order belief $\IIbeliefr (\messagefun, \msg)$, we let 
\begin{equation*}
\begin{aligned}
\BR_\receiver \big( \posterior_{\messagefun, \msg}, \IIbeliefr (\messagefun, \msg) \big) \defined \Set { \mstrat^{*}_\receiver (\messagefun, \msg) \in \ProbMeas (\Actions_\receiver) | %
\mstrat^{*}_\receiver (\messagefun, \msg) \in \argmax_{\mstrat_\receiver (\messagefun, \msg) \in \ProbMeas (\Actions_\receiver) } \EU_\receiver \big( \mstrat_\receiver \Rounds {\messagefun, \msg }, \posterior_{\messagefun, \msg}, \IIbeliefr (\messagefun, \msg) \big)  }
\end{aligned}
\end{equation*}
denote the \emph{receiver's best-reply correspondence}.

Now, given what is written above, our focus is on a form of \emph{perfect Bayesian equilibrium} that takes into account the peculiarities of our framework, which we now define. 

\begin{definition}[Guilt-Dependent Perfect Bayesian Equilibrium]
\label{def:GPBE}\gimvtarget{paper-assessment}
A \emph{guilt-dependent perfect Bayesian equilibrium} (henceforth, GPBE) is an assessment
\begin{equation*}
\Rounds { \eqmessagefun, \eqmstrat_{\receiver} , \eqposterior , \eqIbeliefs, \eqIIbeliefr },
\end{equation*}
where $\eqmessagefun$ is the equilibrium message function, $\eqmstrat_{\receiver}$ is the receiver's equilibrium strategy, the family of posteriors $\eqposterior$ is the equilibrium family of posteriors, $\eqIbeliefs$ is the sender's equilibrium first-order belief, and $\eqIIbeliefr$ is the receiver's equilibrium second-order belief, which satisfies the following properties.
\begin{enumerate}[leftmargin=*,label=\arabic*)]
\item{(Sender's Optimality)} Given the receiver's equilibrium strategy $\eqmstrat_{\receiver}$, the sender's message function maximizes her expected material payoff, i.e.,
\begin{equation*}
\eqmessagefun \in \arg\max_{\messagefun} \sum_{\msg \in \supp \messagefun}
\messagefun (\msg) \cdot  %
\Squares { \eqmstrat_\receiver \Rounds { \Inv | \messagefun, \msg } \cdot \materialpay_{\sender} (\Inv) + %
\big( 1- \eqmstrat_\receiver \Rounds { \Inv | \messagefun, \msg } \big) \cdot \materialpay_{\sender} (\NoInv) } .
\end{equation*}
\item{(Bayesian Consistency)} For every message function $\messagefun$, the receiver's equilibrium family of posteriors $\eqposterior_{\messagefun}$ is
\begin{itemize}[leftmargin=*]
\item the Bayesian posterior $\eqposterior_{\messagefun, \msg} = \Bayesposterior_{\messagefun, \msg}$ if $\msg \in \supp \messagefun$ and

\item $\eqposterior_{\messagefun, \msg} = \posterior_{\messagefun, \msg}$ for an arbitrary posterior $\posterior_{\messagefun, \msg} \in \ProbMeas (\States)$ if $\msg \notin \supp \messagefun$.
\end{itemize}

\item{(Receiver's Sequential Rationality)} At every history $(\messagefun, \msg)$, $\eqmstrat_{\receiver} (\messagefun, \msg) \in \BR_{\receiver} \big( \eqposterior_{\messagefun, \msg}, \eqIIbeliefr (\messagefun, \msg) \big)$.

\item{(First-Order Belief Consistency)} At every history $(\messagefun, \msg)$, $\eqIbeliefs (\messagefun, \msg) = \eqmstrat_\receiver \Rounds { \cdot | \messagefun, \msg}$.

\item{(Second-Order Belief Consistency)} At every history $(\messagefun, \msg)$, $\eqIIbeliefr (\messagefun, \msg) = \delta_{\eqIbeliefs (\messagefun, \msg)}$.\footnote{Here, as it is customary, we let $\delta$ denote the Dirac measure.}
\end{enumerate}
\end{definition}

In the following, with the expression \Say{continuation game at $(\messagefun, \msg)$} we informally refer to the receiver's decision problem after history $(\messagefun, \msg)$. Thus, given an arbitrary history $(\messagefun, \msg)$ and a posterior $\posterior_{\messagefun, \msg} \in \ProbMeas (\States)$, we define the \emph{GPBE continuation response correspondence}
\begin{equation*}
\GPBEresp (\posterior_{\messagefun, \msg}) \defined
\Set { \mstrat_\receiver \Rounds{ \Inv | \messagefun, \msg} \in [0,1] \, | \, %
\mstrat_\receiver (\messagefun, \msg) \in \BR_\receiver \big( \posterior_{\messagefun, \msg} , \delta_{\mstrat_\receiver \Rounds{ \cdot | \messagefun, \msg }} \big) } ,
\end{equation*}
where we let $\pureGPBEresp  (\posterior_{\messagefun, \msg})$ denote the corresponding \emph{pure GPBE continuation response correspondence}, i.e., $\pureGPBEresp (\posterior_{\messagefun, \msg}) \defined \GPBEresp (\posterior_{\messagefun, \msg}) \cap \{0,1\}$, with the understanding that in the following we abuse notation by directly referring to the actions $\NoInv$ (for $0$) and $\Inv$ (for $1$) when employing $\pureGPBEresp$. Hence, the GPBE continuation response correspondence captures the receiver's equilibrium behavior for every possible continuation game.

Property (2) requires Bayes' rule after every message in the support of the observed message function. This also applies when the sender has deviated from $\eqmessagefun$. Only a message that the observed function assigns zero probability permits an arbitrary posterior.

Now, given a GPBE $\Rounds { \eqmessagefun, \eqmstrat_{\receiver} , \eqposterior , \eqIbeliefs, \eqIIbeliefr }$, its \emph{strategy part} is $(\eqmessagefun , \eqmstrat_{\receiver})$ with a message $\msg \in \eqSignals$ \emph{on-the-equilibrium-path} (alternatively, on-path) if $\msg \in \supp \eqmessagefun$. Finally, when dealing with the receiver's pure strategies, we focus on a convenient class of them, namely, the receiver's threshold pure strategies, where a \emph{receiver's threshold pure strategy for threshold} $\threshold \in [0,1]$ is a pure strategy such that
\begin{equation}
\label{eq:nondegenerate_actions_cutoff}
\strat^{\threshold}_\receiver (\messagefun, \msg) =
\begin{cases}
\NoInv, & \text{if } \posterior_{\messagefun, \msg}  < \threshold ,\\[7pt]
\Inv, & \text{if } \posterior_{\messagefun, \msg}  \geq \threshold .
\end{cases}
\end{equation}
In particular, in the following, we deem a threshold $\threshold \in [0,1]$  \emph{GPBE-compatible} if $\strat^{\threshold}_\receiver (\messagefun, \msg) \in \pureGPBEresp (\posterior_{\messagefun, \msg})$ for every posterior $\posterior_{\messagefun, \msg} \in [0,1]$. 

Now, the strategy part of a GPBE assessment can be used via the correspondence $\GPBEresp$ (and \emph{a fortiori} the correspondence $\pureGPBEresp$) as the starting point of the subsequent analysis of a given continuation game. Indeed, from Properties (4)-(5) in \Mref{def:GPBE}, at every history $(\messagefun, \msg)$, the payoff-relevant expectation induced by the receiver's second-order belief $\eqIIbeliefr (\messagefun, \msg)$ coincides with the receiver's equilibrium probability of choosing $\Inv$, i.e., 
\begin{equation}
\label{eq:expectation_consistency}
\EV^{\eqIIbeliefr (\messagefun, \msg)} [\Ibeliefs (\Inv) ] = %
\eqIbeliefs \Rounds {\Inv | \messagefun, \msg} =  %
\eqmstrat_\receiver \Rounds { \Inv | \messagefun, \msg } . 
\end{equation}
Accordingly, the first and second-order beliefs can be suppressed in the subsequent analysis whenever this does not lead to any ambiguity with the receiver's behavior in a continuation game represented solely by the GPBE continuation response correspondence $\GPBEresp$. 

It has to be observed that in the following we \emph{always} use the symbol $\widehat{\cdot}$ to denote \say{objects} that are part of an equilibrium, e.g., we write $\eqmessagefun$ to refer to the \emph{equilibrium} message function, with $\messagefun$ denoting an \emph{arbitrary} message function.

\section{Notation \& Benchmark}
\label{sec:notation_benchmark}

For the purpose of the analysis that follows, we now introduce the following pieces of notation built on \Mref{eq:receiver_advantage_Inv}. In particular, we let 
\begin{equation*}
\hcutoffN \defined \dfrac{-\DifferenceI_\receiver (\stateL)}{\DifferenceI_\receiver (\stateH)-\DifferenceI_\receiver (\stateL)} 
\end{equation*}
denote the \emph{material cutoff (over posteriors) such that} $\AdvantageI_\receiver (\posterior) \leq 0$ for every $\posterior \leq \hcutoffN$, i.e., the highest posterior such that $\NoInv$ is \say{profitable}, with $\posterior$ denoting a posterior $\posterior \in \ProbMeas (\States)$. Hence, $\AdvantageI_\receiver (\hcutoffN) = 0$ and $\AdvantageI_\receiver (\posterior) > 0$ for every $\posterior > \hcutoffN$. Also, we let
\begin{align*}
\lcutoffI (\guilt)  \defined \dfrac{-\guilt \cdot \DifferenceI_\sender-\DifferenceI_\receiver (\stateL)}{\DifferenceI_\receiver (\stateH) - \DifferenceI_\receiver (\stateL)} 
\end{align*}
denote the \emph{guilt-adjusted cutoff (over posteriors) such that} $\AdvantageI_\receiver (\posterior) \geq -\guilt \cdot \DifferenceI_\sender$ for every $\posterior \geq \lcutoffI (\guilt)$, i.e., from \Mref{rem:advantage_property}, $\max \{0, \lcutoffI (\guilt)\}$ is the lowest posterior such that $\Inv$ is \say{profitable}, with $\posterior$ denoting---once more---a posterior $\posterior \in \ProbMeas (\States)$.\footnote{Observe that $\max \{0, \lcutoffI (\guilt)\}$ comes from the fact that $\lcutoffI (\guilt)$ can be negative.}

\begin{remark}
\label{rem:cutoffs}
We have that:
\begin{enumerate}[leftmargin=*,label=\arabic*)]
\item $\lcutoffI (\guilt) \leq \hcutoffN$ with $\lcutoffI  (\guilt)  = \hcutoffN$ if  and only if $\guilt = 0$;

\item $\AdvantageI_\receiver \big( \lcutoffI  (\guilt) \big) = -\guilt \cdot \DifferenceI_\sender$;

\item $\lcutoffI (\guilt)>0$ if and only if $\guilt<- \dfrac{\DifferenceI_\receiver (\stateL)}{\DifferenceI_\sender}$.
\end{enumerate}
\end{remark}

Thus, in light of \Mref{rem:cutoffs}(3) and the fact that we can have $\lcutoffI (\guilt) < 0$, we let the \emph{overlap region} be the interval of posteriors relevant for our analysis given by $\Squares{ \max \{0,\lcutoffI(\guilt)\}, \hcutoffN }$.

Now, we obtain the benchmark upon which we are going to compare our analysis of persuasion in the presence of guilt. Hence, for this purpose, here we consider the case where the receiver \say{feels no guilt}, that is, $\guilt = 0$, where we have $\lcutoffI (\guilt) = \hcutoffN$ in light of \Mref{rem:cutoffs}(1). In this case, following \cite{Kamenica_Gentzkow_2011}, we obtain the following lemma, which characterizes the optimal information design of the sender in standard Bayesian persuasion.
	
\begin{lemma}[\cite{Kamenica_Gentzkow_2011}]
\label[lemma]{lem:Kamenica_Gentzkow_2011}
Given $\guilt = 0$, $\prior<\hcutoffN$, and the equilibrium message function $\eqmessagefun \in \FamMessageFunsDouble$ with the receiver choosing $\Inv$ if indifferent, the sender implements the family of posteriors $\eqposterior_{\eqmessagefun}$ where
\begin{itemize}[leftmargin=*]
\item $\msgL$ implements $0$ and
\item $\msgH$ implements $\eqposterior_{\eqmessagefun , \msgH} \defined \hcutoffN$, 
\end{itemize}
with
\begin{equation}
\begin{aligned}
\label{eq:KG11}
\eqmessagefun \Rounds {\msgH | \stateH } & = 1 ,\\ 
\eqmessagefun \Rounds { \msgH | \stateL } & = %
\dfrac{\prior}{(1-\prior)} \cdot \dfrac{(1-\eqposterior_{\eqmessagefun , \msgH})}{\eqposterior_{\eqmessagefun , \msgH}},
\end{aligned}
\end{equation}
and $\eqmessagefun (\msgH) = \dfrac{\prior}{\eqposterior_{\eqmessagefun , \msgH}}$.
\end{lemma}

Given that it is immediate to observe that \Mref{eq:KG11} is the result of Bayes plausibility as in \Mref{eq:Bayes_plausibility}, this benchmark highlights the three key differences between the model presented in this paper and the information design literature:
\begin{enumerate}[leftmargin=*,label=\arabic*)]
\item  the receiver may have multiple equilibrium responses on an interval of posteriors, rather than at a single posterior;

\item guilt influences the sender-optimal information design and, in particular, it may induce the receiver to play a mixed strategy;

\item under the mixed continuation response in \mref{eq:selected_response}, the sender's expected payoff is non-monotonic in guilt.
\end{enumerate}

\section{A Numerical Example}
\label{sec:numerical_example}\gimvtarget{paper-example}

For the following analysis, we assume that $\guilt > 0$ and we consider the material game $\GameForm [\States]$ with  $\prior \defined \dfrac{1}{4}$ which we now describe.  Concerning the sender's material payoff (which depends only on the receiver action), we assume that 
\begin{align*}
\materialpay_\sender (\NoInv) & \defined 0 , \\
\materialpay_\sender (\Inv) & \defined 1 ,
\end{align*}
from which $\DifferenceI_\sender = 1$. Regarding the receiver's material payoff, we assume the following values,
\begin{align*}
\materialpay_\receiver (\Inv, \stateL ) & \defined -1 ,\\
\materialpay_\receiver (\NoInv, \stateL) = \materialpay_\receiver (\NoInv, \stateH) & \defined 0 , \\
\materialpay_\receiver (\Inv, \stateH) & \defined 1 ,
\end{align*}
from which it follows that 
\begin{equation*}
\DifferenceI_\receiver (\stateL) = - 1 < 1 = \DifferenceI_\receiver (\stateH) .
\end{equation*}
As a result, for any posterior $\posterior$, we have
\begin{align*}
\AdvantageI_\receiver (\posterior) & = %
\posterior \cdot  \DifferenceI_\receiver (\stateH) + %
(1-\posterior) \cdot  \DifferenceI_\receiver (\stateL) \\
& = 2 \cdot \posterior - 1
\end{align*}
with
\begin{equation*}
\lcutoffI (\guilt)=\dfrac{1-\guilt}{2} , \qquad \hcutoffN=\dfrac{1}{2} ,
\end{equation*}
from which we have $\lcutoffI (\guilt) \neq \hcutoffN$ in light of the fact that we assumed $\guilt > 0$.

Given this material game, we obtain the corresponding game $\PsyGame [\States]$ by introducing information structures via message functions as in \Sref{subsec:information_structures}. Thus, we can  now consider an arbitrary GPBE assessment $\Rounds { \eqmessagefun, \eqmstrat_{\receiver} , \eqposterior , \eqIbeliefs, \eqIIbeliefr }$, where the goal of the analysis that follows is to characterize the elements of this GPBE assessment. Thus, the first step of our analysis is to characterize the receiver's equilibrium action at any history $(\messagefun, \msg)$, which in turn implements posterior $\posterior_{\messagefun, \msg}$. In particular, we have that the sender's expected material payoff given $\eqmstrat_\receiver \Rounds { \Inv | \messagefun , \msg }$ is
\begin{equation*}
\EV^{\eqmstrat_\receiver (\messagefun , \msg)} [\materialpay_{\sender}] = %
\eqmstrat_\receiver \Rounds { \Inv | \messagefun , \msg } \cdot \materialpay_\sender (\Inv) + \big( 1 - \eqmstrat_\receiver \Rounds { \Inv | \messagefun , \msg } \big) \cdot \materialpay_\sender (\NoInv) = \eqmstrat_\receiver \Rounds { \Inv | \messagefun , \msg } .
\end{equation*}
Now, from Properties (4)-(5) of \Mref{def:GPBE}, we have that
\begin{equation*}
\EV^{\eqmstrat_\receiver (\messagefun , \msg )} [\materialpay_{\sender}] = %
\eqmstrat_\receiver \Rounds { \Inv | \messagefun , \msg } = %
\EV^{\eqIIbeliefr  (\messagefun , \msg )} [\Ibeliefs (\Inv)] = %
\Benchmark_\receiver[\eqIIbeliefr  (\messagefun , \msg )] ,
\end{equation*}
where we additionally have 
\begin{align*}
\EU_\receiver \big(\NoInv,\posterior,\eqIIbeliefr  (\messagefun , \msg ) \big) & = - \guilt \cdot \eqmstrat_\receiver \Rounds { \Inv | \messagefun , \msg } ,\\
\EU_\receiver \big(\Inv,\posterior,\eqIIbeliefr  (\messagefun , \msg ) \big) & = 2\cdot \posterior-1 .
\end{align*}
We next impose the receiver's best-response conditions: 
\begin{itemize}[leftmargin=*]
\item if $\eqmstrat_\receiver \Rounds { \Inv | \messagefun , \msg } = 0$, $\NoInv$ must be optimal;

\item if $\eqmstrat_\receiver \Rounds { \Inv | \messagefun , \msg } \in (0, 1)$, the two actions must yield equal expected utility;

\item if $\eqmstrat_\receiver \Rounds { \Inv | \messagefun , \msg } = 1$, $\Inv$ must be optimal. 
\end{itemize}
Solving these conditions jointly with Properties (4)-(5) of \Mref{def:GPBE} characterizes the continuation equilibria at each posterior. Only after specifying a selection from those continuation equilibria do we solve the sender's global information-design problem and identify $\eqmessagefun$. Thus, with respect to this, we have the following:
\begin{enumerate}[leftmargin=*]
\item if $\posterior>\hcutoffN=\dfrac12$, the unique continuation equilibrium prescribes investment with probability $1$;

\item if $\posterior=\hcutoffN=\dfrac12$, both pure investment and pure non-investment are continuation equilibria, and there is no strictly interior mixed equilibrium;

\item if $\posterior<\hcutoffN=\dfrac12$, pure non-investment is a continuation equilibrium, with pure investment being a continuation equilibrium if and only if $\posterior\geq\lcutoffI(\guilt)$ and with a strictly interior mixed equilibrium existing if and only if $\posterior \in (\lcutoffI(\guilt) , \hcutoffN)$, in which case its investment probability is
\begin{equation*}
\eqmstrat_\receiver \Rounds { \Inv | \messagefun , \msg } = %
-\dfrac{\AdvantageI_\receiver (\posterior)}{\guilt} = %
\dfrac{1-2 \cdot \posterior}{\guilt} \in (0,1) .
\end{equation*}
\end{enumerate}

Now, in what follows, we assume that $\guilt > 1$, which we associate in \Sref{subsubsec:mixed_strategy_equilibria} with the idea of having \emph{high guilt}, from which it follows that $\lcutoffI (\guilt) < 0$. Thus, for every $\posterior \in \bigg[0, \dfrac{1}{2} \bigg)$, pure investment, pure non-investment, and a strictly interior mixed continuation equilibrium coexist, whereas at $\posterior = \dfrac{1}{2}$, only the two pure continuation equilibria remain. We now compare two continuation-equilibrium selections.

First, consider the \say{optimistic} selection, under which the receiver invests with probability $1$ after every history $(\messagefun,\msg)$: this is sequentially rational for $\guilt>1$ because $\AdvantageI_\receiver(\posterior)+\guilt>0$ at every $\posterior\in[0,1]$. Therefore, the sender receives the maximal payoff $1$ under any message function. Thus, for example, taking the uninformative message function
\begin{equation*}
\equnmessagefun \Rounds { \msgH | \stateH } = %
\equnmessagefun \Rounds { \msgH | \stateL } \defined \dfrac{1}{2}
\end{equation*}
yields a GPBE where the sender's payoff is $1$.

Second, consider the mixed continuation response defined as\footnote{It can be shown that this continuation response is a specific instance of the more general \Mref{eq:selected_response} introduced in \Sref{subsubsec:mixed_strategy_equilibria} when $\guilt>1$.}
\begin{equation}
\label{eq:selected_response_example}
\eqGPBEresp (\posterior) \defined
\begin{cases}
\dfrac{1-2\posterior}{\guilt}, & \text{if } \posterior \in \bigg[0, \dfrac{1}{2} \bigg),\\[12pt]
1, & \text{if } \posterior \in \Squares {\dfrac{1}{2}, 1 }.
\end{cases}
\end{equation}
In particular, the selection assigns pure investment at the material cutoff $\hcutoffN = \dfrac{1}{2}$. Hence, it follows that a sender-optimal message function is
\begin{equation*}
\eqmessagefun \Rounds { \msgH | \stateL } \defined \dfrac{1}{3} , \qquad
\eqmessagefun \Rounds { \msgH | \stateH } \defined 1 ,
\end{equation*}
which implements
\begin{equation*}
\eqposterior_{\eqmessagefun, \msgH} = \dfrac{1}{2},\qquad
\eqposterior_{\eqmessagefun, \msgL} = 0 ,
\end{equation*}
with $\eqmessagefun(\msgH)=\dfrac{1}{2}$. From this we have that the receiver invests with probability $1$ after $\msgH$ and with probability $\dfrac{1}{\guilt}$ after $\msgL$, with the sender's expected material payoff in equilibrium
\begin{equation*}
\EV^{\eqmstrat_\receiver} [\materialpay_\sender] = \dfrac{1}{2}+\dfrac{1}{2 \cdot \guilt}.
\end{equation*}
Moreover, along the selected mixed GPBE,
\begin{equation*}
\dfrac{\diff}{\diff \guilt} %
\EV^{\eqmstrat_\receiver} [\materialpay_\sender] = %
-\dfrac{1}{2 \cdot \guilt^2}< 0.
\end{equation*}

Thus, the example illustrates that the high-guilt negative comparative static depends on continuation equilibrium selection. Under the optimistic selection the sender obtains $1$, whereas under \Mref{eq:selected_response_example} the sender optimally implements the posteriors $0$ and $\hcutoffN$ and receives $\dfrac{1}{2} + \dfrac{1}{2 \cdot \guilt}$. The distinction is caused by the selected continuation responses, not by a direct reduction in the material attractiveness of investment.

\section{Analysis}
\label{sec:analysis}

Expanding the intuition provided in \Sref{sec:numerical_example}, the analysis performed in this section is built on the assumption that $\guilt > 0$, that is, the receiver \say{feels guilt}, which is captured via the parameter $\guilt$ entering his utility function as in \Mref{eq:receiver_utility_function} and possibly affecting his behavior.

\subsection{Receiver's Optimal Action}
\label{subsec:receiver_optimal_action}

Introducing guilt makes the sender's problem more complex, because the receiver may have multiple optimal actions given some posterior belief $\posterior$ following different second-order beliefs $\IIbeliefr$. 

First of all, given a posterior $\posterior \in \ProbMeas (\States)$, we observe that the receiver's pure GPBE continuation response correspondence  is given by 
\begin{equation}
\label{eq:BR_pure_recalled}
\pureGPBEresp (\posterior) =
\begin{cases}
\{\NoInv\}, & \text{if }  \posterior \in \big[ 0, \max \{0,\lcutoffI(\guilt) \} \big) , \\[7pt]
\{\NoInv, \Inv\}, & \text{if }  \posterior \in \Squares { \max \{0,\lcutoffI(\guilt)\}, \hcutoffN } , \\[7pt]
\{\Inv\}, & \text{if }  \posterior > \hcutoffN ,
\end{cases}
\end{equation}
where---as previously mentioned---here we are abusing notation with $\NoInv$ standing for $0$ and $\Inv$ for $1$. It is important to observe that \Mref{eq:BR_pure_recalled} can alternatively be described in terms of $\AdvantageI_\receiver (\posterior)$. Indeed, this is the result of the fact that in a pure equilibrium with $\eqstrat_\receiver (\eqmessagefun, \msg) = \Inv$ we have $\Benchmark_{\receiver} [\eqIIbeliefr (\eqmessagefun, \msg)] = \materialpay_{\sender}(\Inv)$, from which we have
\begin{align*}
\EU_{\receiver} \big( \Inv,\posterior, \eqIIbeliefr (\eqmessagefun, \msg) \big) & = \EV^{\posterior}\Squares { \materialpay_{\receiver} (\Inv,\state)} ,\\
\EU_{\receiver} \big( \NoInv,\posterior, \eqIIbeliefr (\eqmessagefun, \msg) \big) & = \EV^{\posterior} \Squares { \materialpay_{\receiver}(\NoInv,\state) } -\guilt \cdot \DifferenceI_{\sender} .
\end{align*}
Now, $\Inv$ as a pure equilibrium strategy is sequentially rational if and only if $\EU_{\receiver} \big( \Inv,\posterior,\eqIIbeliefr (\eqmessagefun, \msg) \big) \geq \EU_{\receiver} \big(\NoInv,\posterior,\eqIIbeliefr (\eqmessagefun, \msg) \big)$, which leads by substitution to
\begin{equation*}
\EV^{\posterior} \Squares { \materialpay_{\receiver} (\Inv, \state) } \geq
\EV^{\posterior} \Squares {\materialpay_{\receiver} (\NoInv, \state) } - \guilt \cdot \DifferenceI_{\sender} %
\implies 
\EV^{\posterior} \Squares { \materialpay_{\receiver} (\Inv, \state) - \materialpay_{\receiver} (\NoInv, \state) } \geq - \guilt  \cdot \DifferenceI_{\sender} ,
\end{equation*}
which along with \Mref{eq:receiver_advantage_Inv} gives
\begin{equation}
\label{eq:advantage_investment}
\AdvantageI_{\receiver} (\posterior) \geq - \guilt \cdot \DifferenceI_{\sender} ,
\end{equation}
from which we have $\NoInv$ if $\AdvantageI_\receiver (\posterior) \leq 0$ and $\Inv$ if $\AdvantageI_\receiver (\posterior) \geq - \guilt \cdot  \DifferenceI_\sender$.

Now, the receiver could also play a mixed strategy. In particular, in this section we write $\eqmstrat^{\guilt}_{\receiver} \Rounds { \Inv | \eqmessagefun, \msg }$ to emphasize the dependence of this object on the value of the parameter $\guilt$. Thus, recalling \Mref{eq:receiver_utility_function_NoInv}, if the receiver chooses $\NoInv$ we obtain that the potential loss coming from the presence of guilt is equal to
\begin{equation*}
\guilt \cdot  \EV^{\eqIIbeliefr (\eqmessagefun, \msg)} [\Ibeliefs (\Inv) ] \cdot \DifferenceI_\sender = %
\guilt \cdot  \eqmstrat^{\guilt}_{\receiver} \Rounds { \Inv | \eqmessagefun, \msg }  \cdot  \DifferenceI_\sender ,
\end{equation*}
where the right-hand side comes from  \Mref{eq:expectation_consistency} under $\eqmessagefun$ and the usage of $\eqmstrat^{\guilt}_{\receiver} \Rounds { \Inv | \eqmessagefun, \msg }$ as defined above. Thus, letting 
\begin{equation}
\label{eq:EU_difference_receiver}
\ExpdifferenceI_{\receiver} \big( \eqposterior_{\eqmessagefun, \msg}, \eqmstrat^{\guilt}_{\receiver} \Rounds { \Inv | \eqmessagefun, \msg }  \big) \defined %
\AdvantageI_\receiver (\eqposterior_{\eqmessagefun, \msg}) + \guilt \cdot  \eqmstrat^{\guilt}_{\receiver} \Rounds { \Inv | \eqmessagefun, \msg }  \cdot  \DifferenceI_\sender
\end{equation}
denote the \emph{receiver's expected utility difference between choosing $\Inv$ and choosing $\NoInv$ at $(\eqposterior_{\eqmessagefun, \msg}, \eqmstrat^{\guilt}_{\receiver} \Rounds { \Inv | \eqmessagefun, \msg })$}, we have that a nondegenerate mixed equilibrium strategy at $\msg$ requires $\ExpdifferenceI_{\receiver} (\eqposterior_{\eqmessagefun, \msg}, \eqmstrat^{\guilt}_{\receiver} \Rounds { \Inv | \eqmessagefun, \msg }) = 0$. This condition implies that, in a nondegenerate mixed equilibrium,
\begin{equation*}
\eqmstrat^{\guilt}_{\receiver} \Rounds { \Inv | \eqmessagefun, \msg }  = %
-\dfrac{\AdvantageI_\receiver (\eqposterior_{\eqmessagefun, \msg})}{\guilt \cdot  \DifferenceI_\sender} \in (0,1).
\end{equation*}
	
The expression for $\eqmstrat^{\guilt}_{\receiver} \Rounds { \Inv | \eqmessagefun, \msg }$ has a simple interpretation: in an interior mixed equilibrium, the receiver must be indifferent between investing and not investing. When $\AdvantageI_\receiver (\eqposterior_{\eqmessagefun, \msg})<0$, investing is materially unattractive with indifference sustained only if not investing is also costly from a \say{psychological} standpoint, where this psychological cost is proportional to the sender's expected gain over her payoff from $\NoInv$ after observing message $\msg$ (which, in turn, is proportional to the probability with which she expects investment) and, as a result, to the equilibrium probability $\eqmstrat^{\guilt}_{\receiver} \Rounds { \Inv | \eqmessagefun, \msg }$ with which the receiver invests. Thus, the equilibrium mixing probability is the value of $\eqmstrat^{\guilt}_{\receiver} \Rounds { \Inv | \eqmessagefun, \msg }$ that makes the guilt cost coming from choosing $\NoInv$ exactly offset the receiver's material loss from choosing $\Inv$, i.e.,
\begin{equation*}
\guilt \cdot  \eqmstrat^{\guilt}_{\receiver} \Rounds { \Inv | \eqmessagefun, \msg }  \cdot  \DifferenceI_\sender = %
-\AdvantageI_\receiver (\eqposterior_{\eqmessagefun, \msg}) .
\end{equation*}
Alternatively, for any posterior in the overlap region such that $\eqposterior_{\eqmessagefun, \msg} \in \big[ \max \{0,\lcutoffI(\guilt)\}, \hcutoffN \big) \setminus \{\lcutoffI(\guilt)\}$,\footnote{This notation emphasizes that we remove $\lcutoffI(\guilt)$ whenever it is \say{relevant} by inducing a response that is pure.} the interior mixed equilibrium strategy is
\begin{equation*}
\eqmstrat^{\guilt}_{\receiver} \Rounds { \Inv | \eqmessagefun, \msg } = %
-\dfrac{\AdvantageI_\receiver (\eqposterior_{\eqmessagefun, \msg})}{\guilt \cdot \DifferenceI_\sender} \in (0,1) .
\end{equation*}
In particular, this expression explains why the mixed equilibrium probability is decreasing in the posterior belief $\eqposterior_{\eqmessagefun, \msg}$. Since $\AdvantageI_\receiver (\cdot)$ is strictly increasing as in \Mref{rem:advantage_property}, a higher posterior makes investment less unattractive from a material point of view. Hence, less guilt is needed to keep the receiver indifferent, and this is achieved by a lower expected probability of investment. Formally, for $\eqposterior_{\eqmessagefun, \msg} \in \big[ \max \{0,\lcutoffI(\guilt)\}, \hcutoffN \big) \setminus \{\lcutoffI(\guilt)\}$,
\begin{equation*}
\dfrac{\partial \eqmstrat^{\guilt}_{\receiver} \Rounds { \Inv | \eqmessagefun, \msg } }{\partial \eqposterior_{\eqmessagefun, \msg}} = %
- \dfrac{\diff \AdvantageI_\receiver (\eqposterior_{\eqmessagefun, \msg}) }{\diff \eqposterior_{\eqmessagefun, \msg}} \Rounds { \dfrac{1}{\guilt \cdot  \DifferenceI_\sender} } = %
-\dfrac{\DifferenceI_\receiver (\stateH) - \DifferenceI_\receiver (\stateL) }{\guilt \cdot  \DifferenceI_\sender} < 0.
\end{equation*}
	
The comparative static with respect to $\guilt$ has the same logic, conditional on being in the strict interior mixed region. A larger $\guilt$ means that each unit of expected investment generates a larger guilt cost from choosing $\NoInv$. Hence, a smaller value of $\eqmstrat^{\guilt}_{\receiver} \Rounds { \Inv | \eqmessagefun, \msg }$ is sufficient to make the receiver indifferent. Therefore,
\begin{equation*}
\dfrac{\partial \eqmstrat^{\guilt}_{\receiver} \Rounds {\Inv | \eqmessagefun, \msg}}{\partial \guilt} = %
\dfrac{\AdvantageI_\receiver (\eqposterior_{\eqmessagefun, \msg})}{\guilt^2 \cdot  \DifferenceI_\sender} < 0,
\end{equation*}
because $\AdvantageI_\receiver (\eqposterior_{\eqmessagefun, \msg})<0$ on the strict interior mixed region.
	
This negative comparative static should be distinguished from the effect of $\guilt$ on the size of the overlap region. Since $\lcutoffI (\guilt)$ solves $\AdvantageI_\receiver \big(\lcutoffI (\guilt) \big) = -\guilt \cdot \DifferenceI_\sender$, an increase in $\guilt$ lowers $\lcutoffI (\guilt)$. Hence, the overlap region $\Squares{ \max \{0,\lcutoffI(\guilt)\}, \hcutoffN }$ expands downward: posteriors that previously supported only non-investment may enter the region in which both investment and non-investment (and, in its interior, mixing) are equilibrium responses. Once $\lcutoffI(\guilt)\leq 0$, its feasible lower endpoint remains at $0$. Once such a posterior is inside the overlap region, however, the interior mixed probability is decreasing in $\guilt$.
	
This also clarifies the discontinuity of the selected response. The discontinuity does not come from the indifference condition itself, but rather it comes from switching across equilibrium regimes:
\begin{itemize}[leftmargin=*]
\item below $\lcutoffI (\guilt)$, only non-investment is selected;

\item inside $\big[ \max \{0,\lcutoffI(\guilt)\}, \hcutoffN \big)$, the selected mixed response is governed by $\eqmstrat^{\guilt}_{\receiver} \Rounds { \Inv | \eqmessagefun, \msg }  = - \dfrac{\AdvantageI_\receiver (\eqposterior_{\eqmessagefun, \msg})}{\guilt \cdot \DifferenceI_\sender}$; 

\item above $\hcutoffN$, investment is materially optimal. 
\end{itemize}
Thus, as posteriors cross the relevant cutoffs, the selected response moves from pure non-investment to the mixed region, and then to pure investment.
		
When $\AdvantageI_\receiver (\posterior) \in \Squares { -\guilt \cdot \DifferenceI_\sender, 0 }$, the same posterior $\posterior$ can support multiple equilibria: two pure equilibria and, when the inequalities are strict, one mixed equilibrium. As a result, two distinct messages that induce the same posterior $\posterior$ could support different equilibrium responses, generating a \emph{label effect} which we address in \Sref{subsec:labeling_effect}.

\subsection{Two-Message Reduction}
\label{subsec:two-message_reduction}

In this section we show that focusing on message functions belonging to $\FamMessageFunsDouble$ is---in a sense to be made precise---without loss of generality both when the focus is on pure GPBE \emph{and} on mixed GPBE. Thus, when considering message functions belonging to $\FamMessageFunsDouble$ implementing distinct posteriors, we label the messages so that $\msgH$ implements the higher posterior probability of $\stateH$, with $\msgL$ implementing  the lower posterior, where it is understood that this labeling is without loss of generality and does \emph{not} imply that either message fully reveals the state.

\subsubsection{The Case of Pure Strategy Equilibria}
\label{subsubsec:two-message_pure}

This subsection formalizes a convenient \Say{without loss of generality} reduction for \emph{pure GPBE}. For the purpose of characterizing equilibrium \emph{outcomes}, it suffices to consider pure GPBE in which (i) the receiver follows a threshold rule in the posterior and (ii) the sender uses at most two messages on the equilibrium path.

Given that in our framework the sender's material payoff depends only on whether the receiver chooses $\Inv$ or $\NoInv$, we adopt the following notion of outcome-equivalence: given two pure GPBE $\Rounds { \eqmessagefun, \eqstrat_{\receiver} , \eqposterior , \eqIbeliefs, \eqIIbeliefr }$ and $\Rounds { \eqmessagefun', \eqstrat'_{\receiver} , \eqposterior' , \widehat{\alpha}^{1'}_{\sender} , \widehat{\beta}^{2'}_\receiver }$, the pure GPBE strategy parts $(\eqmessagefun, \eqstrat_\receiver)$ and $(\eqmessagefun',\eqstrat'_\receiver)$ are \emph{outcome-equivalent for the sender} if
\begin{equation*}
\sum_{\msg \in \supp \eqmessagefun} \eqmessagefun (\msg)
\cdot \eqstrat_\receiver \Rounds{\Inv | \eqmessagefun,\msg} =
\sum_{\msg \in \supp \eqmessagefun'} \eqmessagefun' (\msg) \cdot
\eqstrat'_\receiver \Rounds{\Inv | \eqmessagefun',\msg}.
\end{equation*}
In particular, two outcome-equivalent pure GPBE strategy parts yield the same sender expected payoff, because
\begin{equation*}
\EV^{\eqstrat_\receiver} [\materialpay_\sender] =
\materialpay_\sender(\NoInv) + 
\Squares{
\sum_{\msg \in \eqSignals}
\eqmessagefun (\msg)
\cdot
\eqstrat_\receiver
\Rounds{\Inv | \eqmessagefun,\msg}
}
\cdot \DifferenceI_\sender ,
\end{equation*}
where $\sum_{\msg \in \eqSignals} \eqmessagefun (\msg) \cdot \eqstrat_\receiver \Rounds{\Inv | \eqmessagefun,\msg}$ captures the probability of having $\Inv$. Recalling \Mref{eq:BR_pure_recalled} and the fact that on the interval $\Squares { \max \{0,\lcutoffI(\guilt)\}, \hcutoffN }$ both $\Inv$ and $\NoInv$ belong to the pure GPBE continuation response correspondence, we obtain the following result.

\begin{proposition}
\label[proposition]{prop:outcome_equivalence}
Given a pure GPBE $\Rounds { \eqmessagefun, \eqstrat_{\receiver} , \eqposterior , \eqIbeliefs, \eqIIbeliefr }$ there exists a pure GPBE $\Rounds { \eqmessagefun', \eqstrat'_{\receiver} , \eqposterior' , \widehat{\alpha}^{1'}_{\sender} , \widehat{\beta}^{2'}_\receiver }$ such that:
\begin{enumerate}[leftmargin=*]
\item \emph{(Outcome Equivalence)} $(\eqmessagefun',\eqstrat'_\receiver)$ is outcome-equivalent to $(\eqmessagefun,\eqstrat_\receiver)$;

\item \emph{(Receiver Threshold)} there exists a GPBE-compatible threshold $\eqthreshold \in \Squares{ \max\{0,\lcutoffI(\guilt)\}, \hcutoffN }$ with $\eqstrat'_\receiver = \eqstrat^{\eqthreshold}_\receiver$ and $\eqstrat^{\eqthreshold}_\receiver \Rounds{\Inv | \eqmessagefun', \msg} = 1$ if and only if $\eqposterior'_{\eqmessagefun',\msg} \geq \eqthreshold$ on the equilibrium path;

\item \emph{(Two-Message Policy)} the equilibrium message function $\eqmessagefun'$ is such that $\eqmessagefun' \in \FamMessageFunsDouble$.
\end{enumerate}
\end{proposition}

\Mref{prop:outcome_equivalence} does \emph{not} claim that every pure GPBE must literally be characterized by threshold receiver behavior in the original message space. Rather, it shows that, for the purpose of characterizing pure-GPBE investment frequencies and thus sender payoffs, one may restrict attention to outcome-equivalent pure GPBE with GPBE-compatible threshold receiver behavior and at most two on-path messages.

The reduction in \Mref{prop:outcome_equivalence} is stated in terms of sender outcome-equivalence. This is the relevant notion for the sender because her material payoff depends only on the equilibrium probability with which the receiver chooses $\Inv$. The receiver's payoff, instead, also depends on the distribution of states conditional on the receiver's action. Nevertheless, the same reduction is useful for studying the pure GPBE that is most favorable to the receiver. The reason is that, for any fixed equilibrium probability of $\Inv$, the threshold two-message construction places as much probability mass as possible on state $\stateH$ conditional on $\Inv$.

We can now state the result we are after, which establishes that the receiver's highest expected utility attainable via a pure GPBE, whenever attained, is attained via a pure GPBE with at most two on-path messages and a receiver's threshold pure strategy for a  GPBE-compatible threshold.

\begin{corollary}
\label[corollary]{cor:outcome_equivalence}
Given a pure GPBE $\Rounds { \eqmessagefun, \eqstrat_{\receiver} , \eqposterior , \eqIbeliefs, \eqIIbeliefr }$ there exists a pure GPBE $\Rounds { \eqmessagefun', \eqstrat'_{\receiver} , \eqposterior' , \widehat{\alpha}^{1'}_{\sender} , \widehat{\beta}^{2'}_\receiver }$ such that $(\eqmessagefun',\eqstrat'_\receiver)$ is an outcome-equivalent pure GPBE strategy part of $(\eqmessagefun,\eqstrat_\receiver)$ with $\eqmessagefun' \in \FamMessageFunsDouble$ and with GPBE-compatible threshold receiver behavior such that 
\begin{equation*}
\begin{aligned}
\sum_{\msg' \in \supp \eqmessagefun'} \eqmessagefun' (\msg') \cdot 
\EU_{\receiver} 
\Rounds{\eqstrat'_{\receiver}\Rounds{\cdot | \eqmessagefun',\msg'},
\eqposterior'_{\eqmessagefun', \msg' },
\widehat{\beta}^{2'}_\receiver \Rounds{\eqmessagefun',\msg'}} \geq
\sum_{\msg \in \supp \eqmessagefun }
\eqmessagefun (\msg) \cdot 
\EU_{\receiver} 
\Rounds{\eqstrat_{\receiver}\Rounds{\cdot | \eqmessagefun,\msg},
\eqposterior_{\eqmessagefun,\msg},
\eqIIbeliefr \Rounds{\eqmessagefun,\msg}}.
\end{aligned}
\end{equation*}
\end{corollary}

\subsubsection{The Case of Mixed Strategy Equilibria}
\label{subsubsec:two-message_mixed}

In this section, we consider a GPBE in which the receiver's equilibrium continuation response is posterior-measurable, where we deem a receiver's equilibrium continuation response \emph{posterior-measurable} if, for every pair of message functions $\messagefun, \messagefun' \in \FamMessageFuns$ and messages $\msg \in \supp \messagefun$ and $\msg' \in \supp \messagefun'$,
\begin{equation*}
\Bayesposterior_{\messagefun,\msg} = \Bayesposterior_{\messagefun',\msg'}
\quad\Longrightarrow\quad
\eqmstrat_\receiver(\Inv\mid\messagefun, \msg) =
\eqmstrat_\receiver(\Inv\mid\messagefun', \msg') ,
\end{equation*}
i.e., the receiver's equilibrium probability of investment depends only on the Bayesian posterior induced by the observed message, independently of the message function and message generating that posterior.

Recalling \Mref{eq:sender_expected_material} and \Mref{eq:expectation_consistency} with respect to the receiver's equilibrium strategy, given a message function $\messagefun$, the sender's expected material payoff is
\begin{equation*}
\EV^{\eqmstrat_\receiver (\messagefun, \cdot)} [\materialpay_\sender ] = %
\materialpay_\sender (\NoInv) + %
\Squares { %
\sum_{\msg \in \Messages} %
\messagefun (\msg) \cdot %
\eqmstrat_\receiver \Rounds{ \Inv | \messagefun,\msg} %
} %
\cdot \DifferenceI_\sender.
\end{equation*}
From Bayes plausibility, if the GPBE continuation response is posterior-measurable, the sender's expected material payoff depends on each on-path message only through its induced posterior and its unconditional probability. The sender's information-design problem can consequently be represented as a problem over distributions of posterior beliefs with mean $\prior$. Thus, this is everything needed to obtain that a message function that is \say{optimal} for the information design problem of the sender can be chosen with at most two on-path messages.

\begin{proposition}
\label[proposition]{prop:two_messages_mixed}\gimvtarget{paper-reduction}
Given a posterior-measurable GPBE continuation response, if there exists a message function $\messagefun^* \in \FamMessageFuns$ such that
\begin{equation*}
\messagefun^*
\in
\arg\max_{\messagefun\in\FamMessageFuns}
\sum_{\msg\in\supp\messagefun}
\messagefun(\msg)\,
\eqmstrat_\receiver(\Inv\mid\messagefun,\msg) ,
\end{equation*}
then there exists a message function $\eqmessagefun \in \FamMessageFunsDouble$ satisfying
\begin{equation*}
\eqmessagefun
\in
\arg\max_{\messagefun\in\FamMessageFuns}
\sum_{\msg\in\supp\messagefun}
\messagefun(\msg)\,
\eqmstrat_\receiver(\Inv\mid\messagefun,\msg).
\end{equation*}
\end{proposition}

The result holds the continuation response fixed across message functions.

\subsection{Equilibria} 
\label{subsec:equilibria}

\subsubsection{Pure Strategy Equilibria}
\label{subsubsec:pure_strategy_equilibria}

Building on \Sref{subsubsec:two-message_pure}, in this section we characterize via $\pureGPBEresp$ all pure GPBE within the class of profiles in which:
\begin{enumerate}[leftmargin=*,label=\alph*)]
\item the sender chooses a message function $\messagefun \in \FamMessageFunsDouble$, i.e., she uses at most the two on-path messages $\msgH$ and $\msgL$;

\item the receiver follows a threshold pure strategy. 
\end{enumerate}
Thus, for the purpose of the following analysis, we assume that $\messagefun \in \FamMessageFunsDouble$. Now, when $\messagefun (\msgH) \in (0,1)$, Bayes' rule implies posteriors $\posterior_{\messagefun, \msg}$ for $\msg \in \{\msgL, \msgH\}$ such that
\begin{align*}
\posteriorH  = \dfrac{\prior \cdot \messagefun \Rounds {\msgH | \stateH} }{\messagefun (\msgH)} , 
\qquad
\posteriorL  = \dfrac{\prior \cdot \left(1 - \messagefun \Rounds {\msgH | \stateH } \right)}{1-\messagefun (\msgH)}.
\end{align*}
From Bayes plausibility as in \Mref{eq:Bayes_plausibility} on this doubleton message space, we need to have
\begin{equation}
\label{eq:Bayes_plausibility_doubleton}
\prior = \messagefun (\msgH) \cdot \posteriorH + \big( 1 - \messagefun (\msgH) \big) \cdot \posteriorL ,
\end{equation}
where it should be observed that any tuple $\big(\messagefun (\msgH), (\posteriorL, \posteriorH) \big) \in (0,1) \times [0,1]^2$  satisfying \Mref{eq:Bayes_plausibility_doubleton} can be implemented by a message function $\bar{\messagefun}$.\footnote{Observe that we have $\messagefun (\msgH) \in (0,1)$, since at the boundaries Bayes' rule has no bite.} Also,  since we are interested in two-message equilibria where the two messages induce \emph{different} actions, we focus for the receiver on the non-degenerate case where
\begin{equation}
\label{eq:nondegenerate_actions}
\strat_\receiver (\messagefun, \msg) =
\begin{cases}
\NoInv , & \text{if } \msg = \msgL ,\\[7pt]
\Inv , &  \text{if } \msg = \msgH ,
\end{cases}
\end{equation}
which, in terms of \Mref{eq:nondegenerate_actions_cutoff}, is equivalent to requiring $\threshold \in (\posteriorL, \posteriorH]$. 

\paragraph{The Receiver's Problem} Fix $(\messagefun, \threshold)$ such that $\threshold \in (\posteriorL, \posteriorH]$ holds with the receiver's pure strategy as in  \Mref{eq:nondegenerate_actions}. Building on Property (3) of \Mref{def:GPBE}, we now impose sequential rationality at each message, from which we have that:
\begin{itemize}[leftmargin=*]
\item the receiver plays $\NoInv$ after $\msgL$, which is sequentially rational from \Mref{eq:BR_pure_recalled} if and only if $\posteriorL$ is such that
\begin{equation*}
\posteriorL\leq \hcutoffN 
\quad\Longleftrightarrow\quad
\AdvantageI_\receiver (\posteriorL) \leq 0 ;
\end{equation*}

\item the receiver plays $\Inv$ after $\msgH$, which is sequentially rational from \Mref{eq:BR_pure_recalled} if and only if $\posteriorH$ is such that
\begin{equation*}
\posteriorH\geq \lcutoffI(\guilt)
\quad\Longleftrightarrow\quad
\AdvantageI_\receiver (\posteriorH) \geq  - \guilt \cdot \DifferenceI_\sender ,
\end{equation*}
where the derivation uses that $\AdvantageI_\receiver (\cdot)$ is strictly increasing and $\AdvantageI_\receiver \big( \lcutoffI(\guilt) \big) = - \guilt \cdot \DifferenceI_\sender$ from \Mref{rem:cutoffs}(2).
\end{itemize}
	
\paragraph{Feasible Thresholds}
Given posteriors $(\posteriorL, \posteriorH)$, the existence of a threshold $\threshold$ such that $\threshold \in (\posteriorL, \posteriorH]$ is equivalent to $\posteriorL < \posteriorH$. Therefore, in this two-message threshold class, receiver sequential rationality reduces to the pair of posterior constraints
\begin{equation}
\label{eq:receiver_constraints_two_message}
\lcutoffI(\guilt) \leq \posteriorH,
\qquad 
\posteriorL\leq \hcutoffN .
\end{equation}

\paragraph{The Receiver's Equilibrium Threshold Pure Strategy}
In light of what is written above, we have that the \emph{receiver's equilibrium threshold pure strategy} is
\begin{equation*}
\eqstrat^{\eqthreshold}_\receiver (\messagefun, \msg) \defined
\begin{cases}
\NoInv, & \text{if } \eqposterior_{\messagefun, \msg} \in [0, \eqthreshold) ,\\[7pt]
\Inv, & \text{if } \eqposterior_{\messagefun, \msg}  \in [\eqthreshold , 1] 
\end{cases}
\end{equation*}
for $\eqthreshold \in (\eqposterior_{\eqmessagefun, \msgL}, \eqposterior_{\eqmessagefun, \msgH}] \cap \Squares { \max \{ 0, \lcutoffI (\guilt) \} , \hcutoffN }$, in line with \Mref{eq:nondegenerate_actions_cutoff} appropriately taking into account the points above.

\paragraph{The Sender's Design Problem}
Given that the sender strictly prefers the receiver to choose $\Inv$ rather than $\NoInv$ from \Mref{ass:sender_preferences}, under \Mref{eq:nondegenerate_actions}, the sender's expected payoff is
\begin{align*}
\EV^{\eqstrat_\receiver} [\materialpay_\sender] = \materialpay_\sender(\NoInv) +
\underbrace{\sum_{\msg \in \supp \messagefun} \messagefun (\msg) \cdot  \eqstrat_\receiver \Rounds { \Inv | \messagefun, \msg}}_{\messagefun (\msgH)} \cdot  \DifferenceI_\sender  . 
\end{align*}
Thus, within this class, the sender chooses $\messagefun$ in order to maximize $\messagefun (\msgH)$ subject to the receiver's constraints in \Mref{eq:receiver_constraints_two_message}. Equivalently, the sender chooses the tuple $\big(\messagefun (\msgH), (\posteriorL, \posteriorH) \big)$ satisfying \Mref{eq:Bayes_plausibility_doubleton}. Thus, we now solve
\begin{equation}
\begin{aligned}
\label{eq:sender_problem}
\max_{\big(\messagefun (\msgH), (\posteriorH, \posteriorL) \big)}\quad & \messagefun (\msgH) \\
\text{s.t.}\quad 
& \prior = \messagefun (\msgH) \cdot \posteriorH + (1-\messagefun (\msgH)) \cdot \posteriorL, \\
& 0 \leq \posteriorL < \eqthreshold \leq \posteriorH \leq 1 , \\
& \lcutoffI (\guilt) \leq \posteriorH , \\
& \posteriorL \leq \hcutoffN 
\end{aligned}
\end{equation}
for the purpose of obtaining the sender's equilibrium message function $\eqmessagefun \in \FamMessageFunsDouble$ which induces the equilibrium family of posteriors $\eqposterior$. Observe how, by assuming that $\messagefun (\msgH) \in (0,1)$ is feasible under the above constraints, it follows that, among all the feasible tuples $\big( \messagefun (\msgH), (\posteriorL, \posteriorH) \big)$, the sender can (weakly) increase $\messagefun (\msgH)$ by (weakly) decreasing $\posteriorL$ and (weakly) decreasing $\posteriorH$ down to the smallest value consistent with $\posteriorH \geq \eqthreshold$.
	
\begin{lemma}
\label[lemma]{lem:binding_structure_pure}
Given a GPBE-compatible threshold $\eqthreshold \in \Squares { \max\{0,\lcutoffI(\guilt)\}, \hcutoffN }$ such that $\prior < \eqthreshold$, the message function $\eqmessagefun$ that solves \Mref{eq:sender_problem} implements
\begin{equation}
\label{eq:optimal_posteriors}
\eqposterior_{\eqmessagefun, \msgL} = 0,
\qquad
\eqposterior_{\eqmessagefun, \msgH} = \eqthreshold
\end{equation}
with $\eqmessagefun (\msgH) = \dfrac{\prior}{\eqthreshold}$.
\end{lemma}

We now characterize pure GPBE within the two-message threshold class.

\begin{theorem}[Characterization of Pure GPBE]
\label{th:pure_GPBE}
Given the equilibrium message function $\eqmessagefun \in \FamMessageFunsDouble$ and receiver's equilibrium threshold pure strategy $\eqstrat^{\eqthreshold}_{\receiver}$ with threshold $\eqthreshold \in \big[ \max \{ 0, \lcutoffI (\guilt) \}, \hcutoffN \big]$, the strategy profile $(\eqmessagefun, \eqstrat^{\eqthreshold}_\receiver )$ is part of a pure GPBE if and only if $(\eqmessagefun, \eqstrat^{\eqthreshold}_\receiver )$ satisfies one of the following.
\begin{enumerate}[leftmargin=*]
\item \emph{(Full-Investment)} %
We have $\eqthreshold \leq \prior$ and  $\eqposterior_{\eqmessagefun,\msg} \geq \eqthreshold$ for every on-path $\msg \in \eqSignals$, in which case $\eqstrat^{\eqthreshold}_\receiver (\eqmessagefun, \msg) = \Inv$ for every on-path $\msg \in \eqSignals$.
\item \emph{(Persuasive Equilibria)} %
We have $\prior < \eqthreshold$ and 
\begin{equation*}
\eqposterior_{\eqmessagefun, \msgL} = 0 , \qquad %
\eqposterior_{\eqmessagefun, \msgH} = \eqthreshold 
\end{equation*}
with $\eqmessagefun (\msgH)  = \dfrac{\prior}{\eqthreshold}$, in which case $\eqstrat^{\eqthreshold}_\receiver (\eqmessagefun, \msgL) = \NoInv$ and  $\eqstrat^{\eqthreshold}_\receiver (\eqmessagefun, \msgH) = \Inv$.
\end{enumerate}
\end{theorem}

Regarding \Mref{th:pure_GPBE}(1), the following corollary captures the case of pooling equilibria, where the sender chooses the uninformative message function $\equnmessagefun \in \FamMessageFunsDouble$.

\begin{corollary}[Pooling Full-Investment Equilibria]
\label[corollary]{cor:pooling_pure_GPBE}
Given $\equnmessagefun \in \FamMessageFunsDouble$ and a receiver's threshold pure strategy $\eqstrat^{\eqthreshold}_\receiver$ with GPBE-compatible threshold $\eqthreshold \in \big[ \max \{ 0, \lcutoffI (\guilt) \}, \prior \big]$, the strategy profile $(\equnmessagefun, \eqstrat^{\eqthreshold}_\receiver )$ is part of a pure GPBE where:
\begin{enumerate}[leftmargin=*,label=\arabic*)]
\item \emph{\Say{Yes Man} Pooling.} if $\lcutoffI (\guilt) \leq 0$,\footnote{Equivalently, $\AdvantageI_\receiver (0) = \DifferenceI_\receiver (\stateL) \geq -\guilt \cdot \DifferenceI_\sender$.} then there exists a pure GPBE such that $\eqstrat^{\eqthreshold}_\receiver (\equnmessagefun, \msg) = \Inv$ for every $\msg \in \supp \equnmessagefun$;
\item \emph{High Prior Pooling.} if $\lcutoffI (\guilt) \in (0,1]$ and $\prior \geq \lcutoffI (\guilt)$, then there exists a pure GPBE such that $\eqstrat^{\eqthreshold}_\receiver (\equnmessagefun, \msg) = \Inv$ for every $\msg \in \supp \equnmessagefun$.
\end{enumerate}
\end{corollary}
	
Regarding \Mref{th:pure_GPBE}(2), the following corollary identifies the sender's best pure GPBE by first restricting attention to pure GPBE-compatible continuation behavior, to then select the posterior distribution that maximizes the sender's probability of investment. 
	
\begin{corollary}[Canonical Persuasive On-Path Implementation]
\label[corollary]{cor:persuasive_pure_GPBE}
Given $\lcutoffI(\guilt) \in (0,1]$ and $\prior < \lcutoffI(\guilt)$, let
\begin{equation*}
\eqmessagefun \Rounds { \msgH | \stateH } \defined 1,\qquad
\eqmessagefun \Rounds { \msgH | \stateL } \defined \dfrac{\prior \cdot (1-\lcutoffI(\guilt))}{(1 - \prior)\cdot \lcutoffI (\guilt)} ,
\end{equation*}
and $\eqmessagefun \Rounds { \msgL | \state } \defined 1 - \eqmessagefun \Rounds {\msgH | \state }$ for every $\state \in \States$, which implements
\begin{equation*}
\eqposterior_{\eqmessagefun, \msgL} = 0 , \qquad
\eqposterior_{\eqmessagefun, \msgH} = \lcutoffI(\guilt),
\end{equation*}
with $\eqmessagefun (\msgH) = \dfrac{\prior}{\lcutoffI(\guilt)}$, and let $\eqstrat^{\eqthreshold}_{\receiver}$ be the receiver's threshold pure strategy with threshold $\eqthreshold = \lcutoffI(\guilt)$. Then, $(\eqmessagefun, \eqstrat^{\eqthreshold}_{\receiver})$ is the strategy part of a pure GPBE in which
\begin{equation*}
\eqstrat^{\eqthreshold}_{\receiver} (\eqmessagefun, \msgL) = \NoInv ,
\qquad
\eqstrat^{\eqthreshold}_{\receiver} (\eqmessagefun, \msgH) = \Inv ,
\end{equation*}
with $\NoInv$ sequentially rational at $\eqposterior_{\eqmessagefun, \msgL}=0$ and $\Inv$ sequentially rational at $\eqposterior_{\eqmessagefun, \msgH} = \lcutoffI(\guilt)$. Moreover, no pure GPBE induces $\Inv$ with probability higher than $\dfrac{\prior}{\lcutoffI(\guilt)}$.
\end{corollary}

When $\prior < \lcutoffI (\guilt)$, the equilibrium \Say{Invest} message is engineered to induce the \emph{lowest} posterior at which investment is still sequentially rational, namely $\lcutoffI (\guilt)$, whereas the \Say{do not invest} message drives beliefs to $0$. This maximizes the frequency of $\msgH$ (hence, of investment) subject to Bayes plausibility. This logic is consistent with standard Bayesian persuasion as in  \Mref{lem:Kamenica_Gentzkow_2011}, but with a twist: guilt as captured via $\guilt>0$ allows the sender to induce message $\msgH$ more frequently as $\lcutoffI (\guilt) <\hcutoffN$. If guilt is sufficiently strong so that $\lcutoffI (\guilt) \leq \prior$, then the receiver's belief that the sender expects investment is sufficient to induce the receiver to invest even if investment is not optimal for the receiver when considering only his expected material payoff given his prior belief. In this case, the sender can send message $\msgH$ with probability $1$.

\subsubsection{Mixed Strategy Equilibria}
\label{subsubsec:mixed_strategy_equilibria}

In the following, given an arbitrary posterior $\posterior \in \ProbMeas (\States)$, we let $\eqGPBEresp : \ProbMeas (\States) \to \ProbMeas (\Actions_\receiver)$ denote the \emph{receiver's selected mixed GPBE response}\footnote{It is understood that, given the convention set forth in \Sref{subsec:primitives}, this actually takes scalars as inputs and provides scalars as outputs.} capturing the probability of having $\Inv$ defined\footnote{As in the case of \Mref{eq:BR_pure_recalled}, this can be alternatively defined via the relation between $\AdvantageI_\receiver(\posterior)$ and $-\guilt \cdot \DifferenceI_\sender$.} as 
\begin{equation}
\label{eq:selected_response}
\eqGPBEresp (\posterior) \defined
\begin{cases}
0, & \text{if } \posterior \in \big[ 0, \max \{0,\lcutoffI(\guilt) \} \big), \\[4pt]
-\dfrac{\AdvantageI_\receiver(\posterior)}{\guilt \cdot \DifferenceI_\sender}, %
& \text{if } \posterior \in \big[ \max \{0,\lcutoffI(\guilt) \} , \hcutoffN \big), \\[10pt]
1, & \text{if } \posterior \geq \hcutoffN .
\end{cases}
\end{equation}
Thus, given a $\messagefun \in \FamMessageFunsDouble$ with induced family of posteriors $\posterior_{\messagefun}$ and recalling \Mref{eq:sender_expected_material}, the sender's expected payoff is
\begin{equation}
\label{eq:sender_payoff_selected}
\sum_{\msg \in \supp \messagefun} \messagefun (\msg) \cdot \EV^{\eqGPBEresp \Rounds{\posterior_{\messagefun,\msg}}} [\materialpay_\sender] = %
\materialpay_\sender (\NoInv) + \Squares{ \sum_{\msg \in \supp \messagefun} \messagefun (\msg) \cdot \eqGPBEresp \Rounds{\posterior_{\messagefun,\msg}} } \cdot \DifferenceI_\sender ,
\end{equation}
where $\sum_{\msg \in \supp \messagefun} \messagefun (\msg) \cdot \eqGPBEresp \Rounds{\posterior_{\messagefun,\msg}}$ captures the probability that the receiver chooses $\Inv$ under the message function $\messagefun$. Now, since $\materialpay_\sender (\NoInv)$ and $\DifferenceI_\sender$ are constant with respect to states (since state-independent), the sender's problem reduces to choosing $\messagefun$ to maximize $\sum_{\msg \in \supp \messagefun} \messagefun (\msg) \cdot \eqGPBEresp \Rounds{ \posterior_{\messagefun,\msg} }$, where we can solve this problem using the concavification method described in \cite{Kamenica_Gentzkow_2011}. Hence, for this purpose, let $\eqGPBEhull$ denote the concave closure of $\eqGPBEresp$, i.e., 
\begin{equation}
\label{eq:cav}
\eqGPBEhull (\posterior) \defined %
\sup \Set { z | (\posterior, z) \in \convexhull (\eqGPBEresp) },
\end{equation}
where $\convexhull(\eqGPBEresp)$ denotes the convex hull of the graph of $\eqGPBEresp$. By construction, $\eqGPBEhull(\posterior)$ is the smallest concave function that lies everywhere weakly above $\eqGPBEresp(\posterior)$ and it represents the highest investment probability achievable through information design given guilt parameter $\guilt$.

Assuming without loss of generality that message $\msgH$ is the recommendation to choose action $\Inv$, we now solve the sender's optimal persuasion problem in closed form, distinguishing two cases depending on the \say{intensity} of guilt as parameterized via $\guilt$.

First, we consider the case of moderate guilt, where we deem guilt \emph{moderate} if $\guilt<-\dfrac{\DifferenceI_\receiver (\stateL)}{\DifferenceI_\sender}$, where it holds that $\lcutoffI (\guilt) \in (0,1)$.

\begin{proposition}[Sender's Equilibrium Message Function under Moderate Guilt]
\label[proposition]{prop:sender_moderate_guilt}
Given $\guilt<-\dfrac{\DifferenceI_\receiver (\stateL)}{\DifferenceI_\sender}$, the sender's equilibrium message function $\eqmessagefun$ is such that:
\begin{enumerate}[leftmargin=*]
\item if $\prior\geq \lcutoffI(\guilt)$, then $\eqmessagefun$ induces $\Inv$ with probability $1$;

\item if $\prior < \lcutoffI(\guilt)$, then $\eqmessagefun$ induces posteriors $\{0,\lcutoffI(\guilt)\}$. 
\end{enumerate}
\end{proposition}

Regarding \Mref{prop:sender_moderate_guilt}(2), from Bayes plausibility, it holds that
\begin{equation*}
\eqmessagefun (\msgH) = \dfrac{\prior}{\lcutoffI(\guilt)} ,
\end{equation*}
with $\eqGPBEresp (0)=0$ and $\eqGPBEresp \big(\lcutoffI (\guilt) \big)=1$. Therefore, under moderate guilt, the equilibrium probability of $\Inv$ which is \say{optimal} for the sender equals
\begin{equation}
\label{eq:rho_star_moderate}
\sum_{\msg \in \supp \eqmessagefun} \eqmessagefun (\msg) \cdot %
\eqGPBEresp \Rounds{\eqposterior_{\eqmessagefun,\msg}} = %
\begin{cases}
\dfrac{\prior}{\lcutoffI(\guilt)}, & \text{if } \prior< \lcutoffI(\guilt) ,\\[9pt]
1, & \text{if } \prior \geq \lcutoffI (\guilt),
\end{cases}
\end{equation}
where this equilibrium coincides with the one identified using threshold pure strategies in \Mref{cor:persuasive_pure_GPBE} for $\prior< \lcutoffI(\guilt)$, whereas for $\prior \geq \lcutoffI(\guilt)$ it yields the same investment probability as the pooling equilibria of \Mref{cor:pooling_pure_GPBE}, although the uninformative message function is optimal under the selected response only if $\prior = \lcutoffI(\guilt)$. In particular, \Sref{fig:r_hat_and_cav} shows geometrically with the concavification approach the solution to the sender's problem for the case of moderate guilt:
\begin{itemize}[leftmargin=*]
\item for $\posterior < \lcutoffI(\guilt)$ the receiver never invests;

\item for $\posterior \in \big[ \max \{0,\lcutoffI(\guilt)\}, \hcutoffN \big)$ the investment probability decreases linearly;

\item for $\posterior \geq \hcutoffN$ the receiver always invests. 
\end{itemize}
Finally, regarding the prior, for a prior $\prior < \lcutoffI(\guilt)$ the concave closure yields $\eqGPBEhull(\prior) = \dfrac{\prior}{\lcutoffI(\guilt)} < 1$, whereas for a prior $\prior' \geq \lcutoffI(\guilt)$ it yields $\eqGPBEhull(\prior') = 1$.

\begin{figure}
\centering
\begin{tikzpicture}[
    >=Stealth,
    thick,
    scale=1.0,
    dot/.style={circle, fill, inner sep=2pt},
    odot/.style={circle, draw, fill=white, inner sep=2pt, line width=1pt}
]

\def\qone{1.8}
\def\qzero{4.5}
\def\Xmax{6.0}
\def\Ymax{4.0}
\def\plo{0.9}
\def\pprime{3.2}

\pgfmathsetmacro{\cavlo}{\Ymax * \plo / \qone}

\draw[->] (0,0) -- (\Xmax+0.5, 0) node[right] {$\posterior$};
\draw[->] (0,0) -- (0, \Ymax+0.5) node[above] {$\eqGPBEresp(\posterior)$};

\foreach \x/\lbl in {
    \plo/{$\prior$},
    \qone/{$\lcutoffI(\guilt)$},
    \pprime/{$\prior'$},
    \qzero/{$\hcutoffN$},
    \Xmax/{$1$}
}{
    \draw (\x, 2pt) -- (\x, -2pt);
    \node[below, font=\small] at (\x, 0) {\lbl};
}

\node[below left, font=\small] at (0,0) {$0$};

\draw (2pt, \Ymax) -- (-2pt, \Ymax);
\node[left, font=\small] at (0, \Ymax) {$1$};

\draw (2pt, \cavlo) -- (-2pt, \cavlo);
\node[left, font=\small] at (0, \cavlo)
    {$\dfrac{\prior}{\lcutoffI(\guilt)}$};

\draw[dashed, thin, gray]
    (\qone, 0) -- (\qone, \Ymax);

\draw[dashed, thin, gray]
    (\qzero, 0) -- (\qzero, \Ymax);

\draw[dashed, thin, gray]
    (0, \Ymax) -- (\Xmax+0.3, \Ymax);

\draw[dashed, thin, gray]
    (\plo, 0) -- (\plo, \cavlo);

\draw[dashed, thin, gray]
    (0, \cavlo) -- (\plo, \cavlo);

\draw[dashed, thin, gray]
    (\pprime, 0) -- (\pprime, \Ymax);

\draw[figureblue, very thick]
    (0,0) -- (\qone, 0);

\draw[figureblue, very thick]
    (\qone, \Ymax) -- (\qzero, 0);

\draw[figureblue, very thick]
    (\qzero, \Ymax) -- (\Xmax, \Ymax);

\node[odot] at (\qone, 0)      {};
\node[dot]  at (\qone, \Ymax)  {};
\node[odot]  at (\qzero, 0)     {};
\node[dot] at (\qzero, \Ymax) {};

\draw[figurecopper, very thick, dashed]
    (0, 0) -- (\qone, \Ymax) -- (\Xmax, \Ymax);

\node[dot, figurecopper]
    at (\plo, \cavlo) {};

\node[dot, figurecopper]
    at (\pprime, \Ymax) {};

\node[figureblue, font=\small, above, fill=white, inner sep=1.5pt]
    at (1.10, 0.24)
    {$\eqGPBEresp = 0$};

\node[figureblue, font=\small, fill=white, inner sep=1.5pt, right=3pt]
    at ({(\qone+\qzero)/2 + 0.65}, {\Ymax/2})
    {$\eqGPBEresp
    =
    -\dfrac{\AdvantageI_\receiver(\posterior)}
    {\guilt \cdot  \DifferenceI_\sender}$};

\node[figureblue, font=\small, above]
    at ({(\qzero+\Xmax)/2}, \Ymax)
    {$\eqGPBEresp = 1$};

\draw[figureblue, very thick]
    (\Xmax-1.25, \Ymax-0.5)
    --
    (\Xmax-0.35, \Ymax-0.5)
    node[right, black, font=\small]
    {$\eqGPBEresp(\posterior)$};

\draw[figurecopper, very thick, dashed]
    (\Xmax-1.25, \Ymax-1.1)
    --
    (\Xmax-0.35, \Ymax-1.1)
    node[right, black, font=\small]
    {$\eqGPBEhull(\posterior)$};
\end{tikzpicture}
\caption{The receiver's investment probability $\eqGPBEresp(\posterior)$ (solid) and its concave closure $\eqGPBEhull(\posterior)$ (dashed, see \mref{eq:cav}) under moderate guilt, $\lcutoffI(\guilt)>0$. Filled and open circles on the solid curve distinguish the selected response from its one-sided limits. The dots at $\prior$ and $\prior'$ mark the investment probabilities the sender can induce at those priors.}
\label{fig:r_hat_and_cav}
\end{figure}

We now address the case of high guilt, where we deem guilt \emph{high} if $\guilt \geq - \dfrac{\DifferenceI_\receiver (\stateL)}{\DifferenceI_\sender}$. In this case, it holds that $\lcutoffI(\guilt) \leq 0$. Thus, the guilt-adjusted cutoff is weakly below the lowest feasible posterior belief. Moreover, although $\Inv$ is a best reply even at
very \say{pessimistic} posteriors, under the receiver's selected mixed GPBE
response $\eqGPBEresp$, the mixing formula applies for $\posterior \in [0, \hcutoffN)$, whereas $\eqGPBEresp (\posterior) = 1$ for $\posterior \geq \hcutoffN$.

\begin{proposition}[Sender's Equilibrium Message Function under High Guilt]
\label[proposition]{prop:sender_opt_high_guilt}
Given $\guilt \geq -\dfrac{\DifferenceI_\receiver (\stateL)}{\DifferenceI_\sender}$ and $\prior < \hcutoffN$, a sender's equilibrium message function $\eqmessagefun$ induces two posteriors, that is, $\{0, \hcutoffN\}$ with $\eqmessagefun (\msgH) = \dfrac{\prior}{\hcutoffN}$ and
\begin{equation*}
\eqGPBEresp (0) = -\dfrac{\AdvantageI_\receiver (0)}{\guilt \cdot \DifferenceI_\sender} %
= -\dfrac{\DifferenceI_\receiver (\stateL)}{\guilt \cdot \DifferenceI_\sender} \in (0,1],
\qquad
\eqGPBEresp (\hcutoffN) = 1
\end{equation*}
with $\eqGPBEresp (\posterior) = 1$ for $\posterior>\hcutoffN$.
\end{proposition}

This equilibrium differs from the one identified using threshold pure strategies. Indeed, when focusing on pure strategies, high guilt allows the sender to induce investment with probability $1$. Instead, under strict high guilt, as we consider mixed strategies, the low equilibrium posterior belief induces an interior probability of investing; at the knife edge, this probability equals $1$. In particular, \Sref{fig:r_hat_cav_q1neg} shows geometrically with the concavification approach the solution to the sender's problem for the case of high guilt: 
\begin{itemize}[leftmargin=*]
\item $\eqGPBEresp$ decreases linearly from $- \dfrac{\AdvantageI_\receiver (0)}{\guilt \cdot \DifferenceI_\sender} \in (0,1]$ at $\posterior = 0$ toward $0$ as $\posterior$ goes to $\hcutoffN$, 

\item while $\eqGPBEresp (\hcutoffN) = 1$ and $\eqGPBEresp (\posterior) = 1$ for $\posterior > \hcutoffN$. 
\end{itemize}
The concave closure rises linearly from $\Rounds { 0, -\dfrac{\AdvantageI_\receiver (0)}{\guilt \cdot \DifferenceI_\sender}}$ to $(\hcutoffN, 1)$ and is flat at $1$ thereafter. Since $\prior < \hcutoffN$, under strict high guilt the concave closure yields $\eqGPBEhull(\prior) \in \Rounds{\dfrac{-\AdvantageI_\receiver(0)}{\guilt\cdot\DifferenceI_\sender}, 1 }$, whereas at the knife edge $\lcutoffI (\guilt) = 0$ it yields $\eqGPBEhull (\prior) = 1$.

\begin{figure}
\centering
\begin{tikzpicture}[
        >=Stealth,
        thick,
        scale=1.0,
        dot/.style={circle, fill, inner sep=2pt},
        odot/.style={circle, draw, fill=white, inner sep=2pt, line width=1pt}
    ]

    \def\qzero{3.5}
    \def\Xmax{6.0}
    \def\Ymax{4.0}
    \def\plo{1.4}    

    \pgfmathsetmacro{\rzero}{0.34 * \Ymax}

    \pgfmathsetmacro{\cavlo}{\rzero + (\Ymax - \rzero) * \plo / \qzero}

    \draw[->] (0,0) -- (\Xmax+0.5, 0) node[right] {$\posterior$};
    \draw[->] (0,0) -- (0, \Ymax+0.5) node[above] {$\eqGPBEresp(\posterior)$};

    \foreach \x/\lbl in {
        \plo/{$\prior$},
        \qzero/{$\hcutoffN$},
        \Xmax/{$1$}
    }{
        \draw (\x, 2pt) -- (\x, -2pt);
        \node[below, font=\small] at (\x, 0) {\lbl};
    }
    \node[below left, font=\small] at (0,0) {$0$};

    \draw (2pt, \Ymax) -- (-2pt, \Ymax);
    \node[left, font=\small] at (0, \Ymax) {$1$};
    \draw (2pt, \rzero) -- (-2pt, \rzero);
    \node[left, font=\small] at (0, \rzero)
        {$\dfrac{-\AdvantageI_\receiver (0)}{\guilt \cdot \DifferenceI_\sender}$};
    \draw (2pt, \cavlo) -- (-2pt, \cavlo);
    \node[left, font=\small] at (0, \cavlo)
        {$\eqGPBEhull (\prior)$};

    \draw[dashed, thin, gray] (\qzero, 0)  -- (\qzero, \Ymax);
    \draw[dashed, thin, gray] (0, \Ymax)   -- (\Xmax+0.3, \Ymax);
    \draw[dashed, thin, gray] (0, \rzero)  -- (\qzero, \rzero);
    \draw[dashed, thin, gray] (\plo, 0)    -- (\plo, \cavlo);
    \draw[dashed, thin, gray] (0, \cavlo)  -- (\plo, \cavlo);

    \draw[figureblue, very thick] (0, \rzero) -- (\qzero, 0);
    \draw[figureblue, very thick] (\qzero, \Ymax) -- (\Xmax, \Ymax);

    \node[dot]  at (0, \rzero)     {};
    \node[odot]  at (\qzero, 0)     {};
    \node[dot] at (\qzero, \Ymax) {};

    \draw[figurecopper, very thick, dashed]
        (0, \rzero) -- (\qzero, \Ymax) -- (\Xmax, \Ymax);

    \node[dot, figurecopper] at (\plo, \cavlo) {};

    \node[figureblue, font=\small, fill=white, inner sep=1.5pt, right=4pt]
        at ({(\qzero)/2 - 0.3}, {\rzero/2 + 0.66})
        {$\eqGPBEresp = -\dfrac{\AdvantageI_\receiver (\posterior)}{\guilt \cdot  \DifferenceI_\sender}$};
    \node[figureblue, font=\small, above] at ({(\qzero+\Xmax)/2}, \Ymax)
        {$\eqGPBEresp = 1$};

    \draw[figureblue, very thick]
        (\Xmax-1.8, \Ymax-0.8) -- (\Xmax-0.8, \Ymax-0.8)
        node[right, black, font=\small] {$\eqGPBEresp (\posterior)$};
    \draw[figurecopper, very thick, dashed]
        (\Xmax-1.8, \Ymax-1.4) -- (\Xmax-0.8, \Ymax-1.4)
        node[right, black, font=\small] {$\eqGPBEhull (\posterior)$};
\end{tikzpicture}
\caption{The receiver's investment probability $\eqGPBEresp(\posterior)$ (solid) and its concave closure $\eqGPBEhull(\posterior)$ (dashed) under strict high guilt, $\lcutoffI(\guilt)<0$. The receiver sometimes invests even at posterior zero. The point on the dashed line gives the highest investment probability the sender can induce at $\prior$ under this selection.}
\label{fig:r_hat_cav_q1neg}
\end{figure}

Finally, we now tackle the issue of how the sender's equilibrium expected payoff changes with respect to the parameter $\guilt$. Interestingly, it turns out that guilt is not necessarily beneficial to the sender, even though it creates incentives for the receiver to invest: in particular, it is beneficial up to a point, which---when surpassed---leads to a backfire.

\begin{proposition}[Sender's Equilibrium Expected Payoff]
\label[proposition]{prop:Vs_gamma}\gimvtarget{paper-payoff}
The sender's equilibrium expected payoff is as in \Mref{eq:sender_payoff_selected} and depends on $\guilt$ as follows.
\begin{enumerate}[leftmargin=*]
\item \emph{(Moderate Guilt)} If $\guilt < -\dfrac{\DifferenceI_\receiver (\stateL)}{\DifferenceI_\sender}$ and $\prior < \lcutoffI(\guilt)$, it holds that
\begin{equation*}
\sum_{\msg \in \supp \eqmessagefun}
\eqmessagefun (\msg) \cdot 
\eqGPBEresp \Rounds{\eqposterior_{\eqmessagefun,\msg}} = \dfrac{\prior}{\lcutoffI(\guilt)},
\end{equation*}
where $\dfrac{\prior}{\lcutoffI(\guilt)}$ is strictly increasing in $\guilt$.

\item \emph{(High Guilt)} If $\guilt \geq -\dfrac{\DifferenceI_\receiver (\stateL)}{\DifferenceI_\sender}$ and $\prior < \hcutoffN$, it holds that
\begin{equation}
\label{eq:Vs_high_gamma}
\sum_{\msg \in \supp \eqmessagefun}
\eqmessagefun (\msg) \cdot \eqGPBEresp \Rounds{\eqposterior_{\eqmessagefun,\msg}} =
\dfrac{\prior}{\hcutoffN}\cdot 1 + \left(1-\dfrac{\prior}{\hcutoffN}\right) \cdot \eqGPBEresp (0)
= \dfrac{\prior}{\hcutoffN} + \left( 1-\dfrac{\prior}{\hcutoffN}\right) \cdot 
\dfrac{-\DifferenceI_\receiver (\stateL)}{\guilt \cdot \DifferenceI_\sender},
\end{equation}
which is strictly decreasing in $\guilt$, reflecting that in the selected mixed equilibrium the investment probability $\eqGPBEresp(0)$ decreases in $\guilt$. 

\item \emph{(Moderate Guilt, High Prior)} If $\guilt < -\dfrac{\DifferenceI_\receiver (\stateL)}{\DifferenceI_\sender}$ and $\prior \geq \lcutoffI(\guilt)$, the sender induces investment with probability $1$ and the equilibrium expected payoff is constant in $\guilt$.
\end{enumerate}
\end{proposition}

Under the selected response $\eqGPBEresp$, greater guilt initially allows the sender to induce investment at a lower posterior. Her payoff then stays constant over the range in which she induces investment with certainty. Once guilt is sufficiently high, the receiver invests less often after $\msgL$ because a smaller probability of investment suffices to keep him indifferent after bad news. The sender's payoff falls over this range.

With the payoffs in \Sref{sec:numerical_example}, \Sref{fig:sender_payoff_guilt} shows that investment is certain under $\eqGPBEresp$ for $1/2\leq\guilt\leq1$. For $\guilt>1$, sender-favorable selection continues to sustain investment for sure.

\begin{figure}[tbp]
\centering
\begin{tikzpicture}[>=Stealth, thick, x=2.05cm, y=4.25cm,
    selected/.style={figureblue, very thick},
    favorable/.style={figurecopper, very thick, dashed},
    benchmark/.style={figurecharcoal, thick, densely dotted}]

\draw[->] (0,0) -- (4.30,0) node[right] {$\guilt$};
\draw[->] (0,0) -- (0,1.13) node[above right, inner xsep=0pt] {Sender's expected material payoff};
\foreach \x/\ticklabel in {0.5/{1/2},1/{1},2/{2},3/{3},4/{4}} {
    \draw (\x,2pt) -- (\x,-2pt);
    \node[below, font=\small] at (\x,0) {$\ticklabel$};
}
\node[below left, font=\small] at (0,0) {$0$};
\foreach \y/\ticklabel in {0.5/{1/2},1/{1}} {
    \draw (2pt,\y) -- (-2pt,\y);
    \node[left, font=\small] at (0,\y) {$\ticklabel$};
}
\foreach \x in {0.5,1} {
    \draw[gray, thin, dashed] (\x,0) -- (\x,1);
}

\draw[benchmark] (0,0.5) -- (4,0.5);
\draw[selected] plot[domain=0:0.5, samples=50] (\x,{1/(2*(1-\x))});
\draw[selected] (0.5,1) -- (1,1);
\draw[selected] plot[domain=1:4, samples=100] (\x,{0.5+0.5/\x});
\draw[favorable] (1,1) -- (4,1);

\node[figurecopper, below left, font=\small, inner sep=2pt]
    at (4,0.996) {Sender-favorable selection};
\node[figureblue, above left, font=\small, inner sep=2pt]
    at (4,0.72) {Selected response $\eqGPBEresp$};
\node[figurecharcoal, below left, font=\small, inner sep=2pt]
    at (4,0.49) {Benchmark without guilt};
\end{tikzpicture}
\caption[The sender's expected material payoff as guilt varies]{The sender's expected material payoff as guilt varies in the example of \Sref{sec:numerical_example}, where $\prior=1/4$, $\DifferenceI_\receiver(\stateL)=-1$, and $\DifferenceI_\receiver(\stateH)=\DifferenceI_\sender=1$. The solid curve gives the payoff under $\eqGPBEresp$. Sender-favorable selection yields the same payoff through $\guilt=1$ and yields one thereafter (dashed). The dotted line marks the payoff without guilt.}
\label{fig:sender_payoff_guilt}
\end{figure}

\subsection{Equilibrium-Response Envelopes}
\label{subsec:equilibrium-response_envelopes}

The previous analysis shows that guilt preferences make the receiver's continuation behavior set-valued. For a given posterior belief, the receiver may have more than one equilibrium response. This subsection organizes this multiplicity by describing the lower and upper envelopes of the receiver's equilibrium-response correspondence. This will be useful for interpreting the extensions below. Specifically, robust information design selects the lower envelope, sender-favorable label effects select the upper envelope, whereas the selected response studied above takes values between these envelopes (and can coincide with either envelope).

Fix a posterior $\posterior$. First of all, it should be recalled that the receiver's equilibrium analysis (built on the properties in \Mref{def:GPBE}) in the continuation game implies that the receiver's equilibrium probability of investment belongs to the continuation response correspondence $\GPBEresp (\posterior_{\messagefun, \msg})$ previously characterized. Thus, for this purpose, we now use this correspondence to identify the lowest and highest investment probabilities that can be supported by continuation equilibria at each posterior, where the next result characterizes $\GPBEresp(\posterior)$.

\begin{lemma}
\label[lemma]{lem:response_correspondence}\gimvtarget{paper-responses}
The continuation-equilibrium investment probabilities are given by
\begin{equation*}
\GPBEresp(\posterior) =
\begin{cases}
\{0\}, & \text{if } \AdvantageI_\receiver (\posterior) < - \guilt \cdot \DifferenceI_\sender,\\[6pt]

\{0,1\}, & \text{if } \AdvantageI_\receiver (\posterior)\in\{-\guilt \cdot \DifferenceI_\sender,0\},\\[6pt]

\Sets {0,\,-\dfrac{\AdvantageI_\receiver (\posterior)}{\guilt \cdot \DifferenceI_\sender},\, 1 },
& \text{if } -\guilt\cdot \DifferenceI_\sender<\AdvantageI_\receiver (\posterior)<0,\\[10pt]

\{1\}, & \text{if } \AdvantageI_\receiver (\posterior)>0.
\end{cases}
\end{equation*}
\end{lemma}

\Mref{lem:response_correspondence} shows that guilt preferences shift the receiver's cutoff and also create a region of posterior beliefs in which several equilibrium responses can be sustained. At a posterior in the overlap region, non-investment is optimal when the receiver expects not to invest, whereas investment is optimal when he expects to invest with sufficiently high probability. The same posterior can therefore support different continuation outcomes.

We now define the lower and upper envelopes of the continuation response correspondence, with
\begin{align*}
\lowerenvelope (\posterior)  \defined \min \GPBEresp(\posterior)
\end{align*}
denoting the lower envelope of the continuation response correspondence and
\begin{align*}
\upperenvelope (\posterior) & \defined \max \GPBEresp(\posterior)
\end{align*}
denoting its upper envelope. Now, whereas the lower envelope selects the continuation equilibrium most \say{favorable} to the receiver (and least favorable to the sender), the upper envelope is the response most \say{favorable} to the sender.

\begin{proposition}
\label[proposition]{prop:response_envelopes}
For every $\posterior \in[0,1]$, we have that
\begin{equation*}
\lowerenvelope (\posterior) =
\begin{cases}
0 & \text{if } \AdvantageI_\receiver (\posterior)\leq 0,\\[6pt]
1 & \text{if } \AdvantageI_\receiver (\posterior)>0,
\end{cases}
\qquad 
\upperenvelope(\posterior) =
\begin{cases}
0 & \text{if } \AdvantageI_\receiver (\posterior) < - \guilt \cdot \DifferenceI_\sender, \\[6pt]
1 & \text{if } \AdvantageI_\receiver (\posterior) \geq - \guilt \cdot \DifferenceI_\sender ,
\end{cases}
\end{equation*}
with $\eqGPBEresp$ such that $\eqGPBEresp(\posterior) \in [\lowerenvelope (\posterior), \upperenvelope(\posterior)]$ for every $\posterior \in [0,1]$.
\end{proposition}

\Mref{prop:response_envelopes} separates three objects. The lower envelope coincides with the material best response from the benchmark model. Investment occurs only above the material cutoff $\hcutoffN$. The upper envelope instead uses the entire guilt-induced overlap region. Investment can be sustained already at $\lcutoffI(\guilt)$. The selected response lies between these two envelopes, with equality possible at cutoff posteriors. Thus, the model does not deliver a single response function unless one specifies how continuation equilibria are selected.

The lower envelope also has a receiver-side interpretation. In the interior of the overlap region, the receiver strictly prefers the continuation in which he does not invest. At the material cutoff he is indifferent between the two pure continuations.

\begin{lemma}
\label[lemma]{lem:sender_worst_receiver_best}
Given a posterior $\posterior$, among the continuation equilibria of the game at $\posterior$, the equilibrium that minimizes the sender's payoff also maximizes the receiver's continuation payoff.
\end{lemma}

Thus, selecting the sender-worst continuation always maximizes the receiver's continuation payoff. At $\posterior=\hcutoffN$, selecting investment also maximizes his payoff. This tie matters for whether the sender attains the value. We let
\begin{equation*}
\minenvelopevalue \defined %
\sup_{\messagefun \in \FamMessageFuns} \sum_{\msg\in\supp\messagefun}\messagefun (\msg) \cdot \lowerenvelope(\posterior_{\messagefun,\msg})
\end{equation*}
denote the \emph{lower envelope value} (i.e., the supremal investment probability when the lower envelope is selected) and

\begin{equation*}
\maxenvelopevalue \defined %
\sup_{\messagefun \in \FamMessageFuns} \sum_{\msg\in\supp\messagefun}\messagefun (\msg) \cdot \upperenvelope(\posterior_{\messagefun,\msg})
\end{equation*}
denote the \emph{upper envelope value} (i.e., the supremum of the investment probability when the upper envelope is selected), we now characterize these values.

\begin{proposition}
\label[proposition]{prop:envelope_values}\gimvtarget{paper-envelopes}
The lower envelope value is
\begin{equation*}
\minenvelopevalue=\dfrac{\prior}{\hcutoffN} 
\end{equation*}
and the upper envelope value is
\begin{equation}
\label{eq:max_envelope_value}
\maxenvelopevalue=
\begin{cases}
1, & \text{if } \prior\geq \lcutoffI(\guilt),\\[6pt]
\dfrac{\prior}{\lcutoffI(\guilt)}, & \text{if } \prior<\lcutoffI(\guilt) .
\end{cases}
\end{equation}
\end{proposition}

\begin{corollary}
\label[corollary]{cor:envelope_values}
If $\prior < \hcutoffN$, then $\minenvelopevalue < \maxenvelopevalue$.
\end{corollary}

\Mref{prop:envelope_values} and \Mref{cor:envelope_values} give a compact way to interpret the rest of the paper. The lower envelope delivers the supremum of the standard Bayesian-persuasion investment probability under the tie-breaking rule favoring non-investment at the material cutoff. It is the investment-probability supremum obtained when continuation equilibria are selected in the receiver's favor; the supremum need not be attained. The upper envelope gives the most favorable equilibrium value for the sender. It uses the fact that investment can be sustained already at the guilt-adjusted cutoff $\lcutoffI(\guilt)$. Finally, the difference $\maxenvelopevalue-\minenvelopevalue$ is the maximal value of the expectation-steering channel relative to the robust benchmark.

Thus, the selected mixed response studied in the main analysis lies between these two envelopes. The economic content of the model is not that guilt simply moves the Bayesian-persuasion cutoff, but rather that it creates a continuation response	correspondence. 

Whenever an equilibrium raises the probability of investment above the benchmark $\prior/\hcutoffN$, the receiver's ex ante expected utility falls below its benchmark level. To see why, fix the equilibrium probability of investment. A threshold equilibrium of \Mref{th:pure_GPBE} gives the receiver the highest expected utility attainable at that probability. In this equilibrium he invests whenever the state is $\stateH$ and never disappoints the sender. Any investment above the benchmark therefore occurs in $\stateL$, where investing lowers his material payoff. The \hyperlink{proof-receiver-welfare}{Appendix} establishes the bound for both pure and mixed equilibria.

\subsection{Labeling Effect}
\label{subsec:labeling_effect}\gimvtarget{paper-labels}

In a pure GPBE, the threshold reduction preserves the sender's investment probability. With a fixed posterior-measurable response, two messages also suffice whenever the sender's maximum is attained. We now examine what the receiver can do when his continuation behavior may depend on the message label. Two messages can convey the same information about the state and induce different beliefs about the sender's expectations.

We now illustrate this point by using the numerical environment from \Sref{sec:numerical_example}. Thus, $\AdvantageI_\receiver (\posterior) = 2\cdot\posterior-1$, $\hcutoffN=\dfrac{1}{2}$, and $\DifferenceI_\sender=1$. Fix $\guilt>1$. Then, $\lcutoffI(\guilt)=\dfrac{1-\guilt}{2}<0$, so every posterior $\posterior \in \Rounds { 0, \dfrac{1}{2} }$ belongs to the overlap region. By \Mref{lem:response_correspondence}, such a posterior supports three continuation equilibrium responses, $0$, $1$, and $\dfrac{1-2\cdot\posterior}{\guilt}$. Also, in the following, we assume that $\Messages \defined \{\msg_1,\msg_2,\msg_3\}$, with $\msg_1 := \msgL$ and $\msg_3 := \msgH$, and that the sender chooses a message function $\messagefun$ such that the receiver's posterior equals the \emph{same} value $\posterior$ after both $\msg_1$ and $\msg_2$, that is,
\begin{equation}
\label{eq:same_posterior_two_labels}
\posterior_{\messagefun,\msg_1} = \posterior_{\messagefun,\msg_2} = \posterior \in \Rounds { 0, \dfrac{1}{2} },
\qquad\text{while}\qquad
\posterior_{\messagefun,\msg_3} > \dfrac{1}{2} .
\end{equation}
For concreteness, take $\prior=1/4$, $\posterior=1/8$, and $\posterior_{\messagefun,\msg_3}=1$. Give $\msg_3$ probability $1/7$ and split the remaining probability $6/7$ between $\msg_1$ and $\msg_2$, giving each positive probability. Every such split yields the stated posteriors. The split matters for the overall investment probability once the receiver responds differently to the two labels.

Because the posterior is $\posterior<1/2$ after both $\msg_1$ and $\msg_2$, the continuation game following either label has the same payoff-relevant posterior belief. However, the continuation game admits multiple equilibria at that posterior. Therefore, it is possible to specify locally consistent, sequentially rational continuation responses in which the receiver plays different equilibrium investment probabilities depending on the label, even though the posterior is identical.

For example, select the pure equilibrium $\eqmstrat_\receiver \Rounds { \Inv | \messagefun,\msg_1 } =0$ after $\msg_1$ and the interior mixed equilibrium $\eqmstrat_\receiver \Rounds { \Inv | \messagefun,\msg_2} = \dfrac{1-2\cdot \posterior}{\guilt}$ after $\msg_2$, i.e.,
\begin{equation}
\label{eq:label_effect_profile}
\eqmstrat_\receiver(\Inv | \messagefun,\msg_1)=0,
\qquad
\eqmstrat_\receiver(\Inv | \messagefun,\msg_2)=\dfrac{1-2\cdot\posterior}{\guilt},
\qquad
\eqmstrat_\receiver(\Inv | \messagefun,\msg_3)=1.
\end{equation}

We now verify that \Mref{eq:label_effect_profile} is sequentially rational given the posteriors \Mref{eq:same_posterior_two_labels}. After observing $\msg_1$, the receiver expects $\eqmstrat_\receiver \Rounds { \Inv | \messagefun,\msg_1 }=0$, so the guilt term from choosing $\NoInv$ is $\guilt \cdot \eqmstrat_\receiver \Rounds { \Inv | \messagefun,\msg_1} =0$. Since $\posterior<\dfrac{1}{2}$, we have $\AdvantageI_\receiver (\posterior)<0$, hence
\begin{equation*}
\ExpdifferenceI_\receiver (\posterior, 0) = 2 \cdot \posterior-1<0,
\end{equation*}
so $\NoInv$ is strictly optimal and $\eqmstrat_\receiver \Rounds { \Inv | \messagefun,\msg_1 } =0$ is sequentially rational. After receiving $\msg_2$, the receiver expects $\eqmstrat_\receiver \Rounds { \Inv | \messagefun,\msg_2 } = \dfrac{1-2\cdot\posterior}{\guilt}$, so the guilt term from choosing $\NoInv$ is $\guilt \cdot \eqmstrat_\receiver \Rounds { \Inv | \messagefun,\msg_2 } = 1-2\posterior$, from which
\begin{equation*}
\ExpdifferenceI_\receiver \left(\posterior,\dfrac{1-2\cdot\posterior}{\guilt}\right)=0,
\end{equation*}
so the receiver is indifferent between $\Inv$ and $\NoInv$, and any mixing is optimal. In particular, mixing with probability $\eqmstrat_\receiver \Rounds { \Inv | \messagefun,\msg_2 }= \dfrac{1-2\posterior}{\guilt}$ is sequentially rational. After observing $\msg_3$, and because $\posterior_{\messagefun,\msg_3}>\dfrac{1}{2}$, we have $\AdvantageI_\receiver (\posterior_{\messagefun,\msg_3})>0$ and $\Inv$ is strictly optimal regardless of the guilt term, hence, $\eqmstrat_\receiver \Rounds { \Inv | \messagefun,\msg_3 } = 1$ is sequentially rational. Thus, \Mref{eq:label_effect_profile} is consistent with sequential rationality at each information set.

In this continuation assessment, messages $\msg_1$ and $\msg_2$ induce the \emph{same posterior} $\posterior_{\messagefun,\msg_1} = \posterior_{\messagefun,\msg_2}=\posterior$, yet the receiver invests with \emph{different} probabilities, i.e.,
\begin{equation*}
\eqmstrat_\receiver \Rounds { \Inv | \messagefun,\msg_1 } = 0 \neq %
\eqmstrat_\receiver \Rounds {\Inv | \messagefun,\msg_2 } = %
\dfrac{1-2\cdot\posterior}{\guilt}>0.
\end{equation*}
Accordingly, the sender's benchmark payoff entering the guilt term differs across labels despite identical posteriors,
\begin{equation*}
\Benchmark_\receiver \Squares { \eqIIbeliefr(\messagefun,\msg_1) }
\neq
\Benchmark_\receiver \Squares { \eqIIbeliefr(\messagefun,\msg_2) }.
\end{equation*}
This is exactly the \emph{labeling effect}: because the continuation game admits multiple continuation equilibria at the same posterior, distinct message labels that carry the same informational content can still support different equilibrium continuation behavior, different psychologically consistent second-order beliefs, and different sender benchmarks entering the receiver's utility.

These responses establish a labeling effect in the continuation game. To support them as part of a full GPBE, the sender must also prefer this message function to every deviation. For $\guilt=3/2$, giving probabilities $1/7$, $5/7$, and $1/7$ to $\msg_1$, $\msg_2$, and $\msg_3$ yields investment probability $1/2$. The upper-envelope value $\maxenvelopevalue$ remains an upper bound for every selection.

The comparison with the selected mixed response $\eqGPBEresp $ depends on the guilt region. In the moderate-guilt case, $\lcutoffI(\guilt)>0$, the sender-optimal policy under $\eqGPBEresp $ already induces posteriors $\{0,\lcutoffI(\guilt)\}$ and achieves investment probability $\dfrac{\prior}{\lcutoffI(\guilt)}$ whenever $\prior < \lcutoffI(\guilt)$. Hence, sender-favorable labels do not improve the optimum. In the high-guilt case, $\lcutoffI(\guilt)\leq 0$, pure investment is sequentially rational at every posterior. Thus, selecting the sender-favorable continuation equilibrium at each posterior allows investment with probability $1$, whereas the selected mixed response $\eqGPBEresp$ generally yields a lower payoff. This comparison concerns equilibrium selections, not a separately established gain from labels. For example, when $\prior < \hcutoffN$,
\begin{equation*}
\sum_{\msg \in \supp \eqmessagefun} \eqmessagefun (\msg) \cdot \eqGPBEresp (\eqposterior_{\eqmessagefun,\msg} ) = \dfrac{\prior}{\hcutoffN} + \Rounds { 1-\dfrac{\prior}{\hcutoffN} } \cdot \dfrac{-\DifferenceI_\receiver (\stateL)}{\guilt \cdot \DifferenceI_\sender} 
\end{equation*}
whenever $\guilt>\dfrac{-\DifferenceI_\receiver (\stateL)}{\DifferenceI_\sender}$.

Thus, labels can change what happens after a message at a given posterior. A sender who can select the upper envelope obtains its value with one or two posteriors. She pools at $\prior$ when $\prior\geq\lcutoffI(\guilt)$ and uses $0$ and $\lcutoffI(\guilt)$ otherwise. The difference between this value and the payoff under $\eqGPBEresp$ measures the consequences of selecting different continuations.

\section{Extensions}
\label{sec:extensions}\gimvtarget{paper-extensions}

The extensions in this section clarify the role of the expectation-steering channel. Whereas in standard information design the sender controls information only about the state, in the presence of guilt, she also affects the receiver's belief about the sender's expectations. As a result, the relevant question is not only what the receiver learns about the state, but also who controls the expectation benchmark against which the receiver evaluates his action. Thus, self-persuasion (addressed in \Sref{subsec:persuasion_self-persuasion}) can move outcomes toward the \say{sender-favorable} envelope, because it allows the sender to influence which continuation equilibrium is played and what the receiver believes the sender expects. On the contrary, robust information design (covered in \Sref{subsec:robust_information_design}) evaluates the sender's design under the receiver-favorable envelope with receiver communication (addressed in \Sref{subsec:receiver_communication}) moving outcomes toward it by protecting the receiver from expectation steering.

\subsection{Robust Information Design}
\label{subsec:robust_information_design}

An alternative way to address the multiplicity of the receiver's continuation equilibria is to adopt a robust information-design criterion in the spirit of \citet{Dworczak_Pavan_2022}. Under this criterion, the sender evaluates a message function under the assumption that, whenever several continuation equilibria are available after a posterior belief, the receiver selects the one that is worst for the sender.

In the notation of \Sref{subsec:equilibrium-response_envelopes}, robust information design corresponds to selecting the lower envelope $\lowerenvelope (\posterior) = \min \GPBEresp (\posterior)$. From \Mref{prop:response_envelopes}, this selection induces investment if and only if $\posterior > \hcutoffN$. Hence, the robust response coincides with the receiver's material best response in the benchmark model without guilt, with non-investment selected at indifference. \Mref{lem:sender_worst_receiver_best} gives this criterion a receiver-side interpretation. In the overlap region $[0,1]\cap [\lcutoffI(\guilt),\hcutoffN]$, the sender-worst continuation equilibrium is also optimal for the receiver. At $\hcutoffN$ both pure continuations give him the same payoff. The robust criterion selects $\NoInv$ there.

Given that we let $\robustvalue$ denote the supremum robust investment probability, this value follows immediately from \Mref{prop:envelope_values} with 
\begin{equation*}
\robustvalue = \minenvelopevalue = \dfrac{\prior}{\hcutoffN}.
\end{equation*}
This coincides with the optimal investment probability in the standard Bayesian persuasion problem with investment-favorable tie-breaking, although under the robust criterion this value is a supremum that is not attained. The sender-favorable value is instead $\maxenvelopevalue$ as in \Mref{eq:max_envelope_value}. Therefore, whenever $\guilt>0$ and $\prior < \hcutoffN$, we have that $\maxenvelopevalue >\robustvalue$.

This comparison clarifies the role of robust information design in the present model. Robustness selects the lower envelope of the receiver's equilibrium-response correspondence. Since this lower envelope chooses non-investment whenever non-investment can be sustained, it coincides with the standard material best response. The collapse to standard Bayesian persuasion is therefore a property of the robust criterion, rather than a statement that guilt is irrelevant.

The robust value should be interpreted as the supremum ex ante investment probability that the sender can guarantee against the least favorable GPBE continuation-equilibrium selection, and every feasible message function yields strictly less under this selection. Equivalently, the corresponding supremum expected material payoff is $\materialpay_\sender (\NoInv) +\robustvalue \cdot \DifferenceI_\sender$. Exploiting guilt can raise the sender's payoff above this robust benchmark, but doing so exposes the sender to equilibrium-selection risk. In this sense, standard Bayesian persuasion is the conservative benchmark obtained when the sender guards against the worst possible continuation selection.

\subsection{Persuasion \& Self-Persuasion}
\label{subsec:persuasion_self-persuasion}

In the baseline model, the sender and the receiver observe the same message realization. This assumption matters because the message affects not only the receiver's posterior belief about the state, but also the receiver's belief about the sender's expectation. We now allow the sender to design information for both players. The sender commits to a joint message function that sends one message to the receiver and one message to herself. The two messages are privately observed.
	
This extension nests several cases. If the sender's message is degenerate, the sender is blind to the realized information. If the sender's message coincides with the receiver's message, the model reduces to the baseline public-message case. More generally, the joint message function may correlate the two private messages in arbitrary ways. Thus, this formulation allows the sender to choose not only what the receiver learns, but also how much the sender herself learns, and how the sender's information is correlated with the receiver's information.
	
Formally, in the following, the sender commits to a \emph{joint information structure} $\Angles { (\Messages_\sender, \Messages_\receiver) , \messagefun }$, where $\Messages_i$ is the set of messages of player $i \in \Players$, with the richness condition of \Mref{ass:message_space_richness} assumed for both $\Messages_i$, and $\messagefun \in [\ProbMeas ( \Messages_\sender \times \Messages_\receiver )]^{\States}$ is a \emph{joint message function}, where everything we just described is assumed to be (informally) commonly known. Thus, $\msg_i \in \Messages_i$ is observed \emph{only} by player $i$. Given that in the following we allow for correlation between $\msg_\sender$ and $\msg_\receiver$ conditional on the state $\state$, it should be observed that the case of two conditionally independent message functions $\messagefun \defined (\messagefun_\sender, \messagefun_\receiver)$ is the special case
\begin{equation*}
\messagefun \Rounds {\msg_\sender, \msg_\receiver | \state } = %
\messagefun_\sender \Rounds {\msg_\sender | \state } \cdot \messagefun_\receiver \Rounds {\msg_\receiver | \state } .
\end{equation*}

The joint message function and the prior induce the unconditional distribution of message pairs
\begin{equation*}
\messagefun(\msg_\sender,\msg_\receiver)
\defined
(1-\prior) \cdot \messagefun \Rounds { \msg_\sender,\msg_\receiver | \stateL}
+\prior \cdot \messagefun \Rounds { \msg_\sender,\msg_\receiver | \stateH } ,
\end{equation*}
where we use $\messagefun (\msg_\receiver)$ and $\messagefun (\msg_\sender)$ for the corresponding marginals. For a message $\msg_i$ such that $\messagefun (\msg_i)> 0$ we have $\messagefun \Rounds { \msg_j | \msg_i } \defined \dfrac{\messagefun (\msg_\sender,\msg_\receiver)}{\messagefun (\msg_i)}$, with different $i, j \in \Players$. Thus, after observing $\msg_\receiver$, given that $\messagefun (\msg_\receiver) > 0$, the receiver forms the posterior
\begin{equation*}
\posterior_{\messagefun,\msg_\receiver} =
\dfrac{\prior \displaystyle \cdot \sum_{\msg_\sender \in \Messages_\sender} 
\messagefun \Rounds { \msg_\sender,\msg_\receiver | \stateH }}
{\messagefun(\msg_\receiver)}.
\end{equation*}
Let $\eqmstrat_\receiver \Rounds { \Inv | \messagefun,\msg_\receiver }$ denote the receiver's equilibrium investment probability after his private message. Since the sender observes \emph{only} $\msg_\sender$ (i.e., she does not observe $\msg_\receiver$), given that $\messagefun (\msg_\sender) > 0$, the sender's first-order belief about investment satisfies
\begin{equation*}
\eqIbeliefs \Rounds {\Inv | \messagefun,\msg_\sender } =
\sum_{\msg_\receiver\in\Messages_\receiver}
\messagefun \Rounds { \msg_\receiver | \msg_\sender} \cdot
\eqmstrat_\receiver \Rounds { \Inv | \messagefun,\msg_\receiver }.
\end{equation*}
Therefore, the sender's expected material payoff after observing $\msg_\sender$ is
$\materialpay_\sender(\NoInv) + \eqIbeliefs \Rounds { \Inv | \messagefun,\msg_\sender} \cdot \DifferenceI_\sender$.

The receiver does not observe $\msg_\sender$. Hence, after observing $\msg_\receiver$, his second-order belief concerns the sender's first-order beliefs conditional on the sender's private message. On the path, consistency requires
\begin{equation*}
\eqIIbeliefr (\messagefun, \msg_\receiver) = %
\sum_{\msg_\sender \in \Messages_\sender} %
\messagefun \Rounds { \msg_\sender | \msg_\receiver } \cdot 
\delta_{\eqIbeliefs (\messagefun,\msg_\sender)}.
\end{equation*}
In particular, the payoff-relevant expectation of the sender's investment belief is
\begin{equation*}
\EV^{\eqIIbeliefr(\messagefun,\msg_\receiver)}
[\Ibeliefs(\Inv)] =
\sum_{\msg_\sender\in\Messages_\sender}
\messagefun \Rounds { \msg_\sender | \msg_\receiver } \cdot
\eqIbeliefs \Rounds { \Inv | \messagefun,\msg_\sender} .
\end{equation*}
Thus, after observing $\msg_\receiver$, the receiver believes that the sender's expected material payoff is $\materialpay_\sender(\NoInv) + \DifferenceI_\sender \cdot \EV^{\eqIIbeliefr(\messagefun,\msg_\receiver)}[\Ibeliefs(\Inv)]$. Choosing $\Inv$ generates no guilt, since the expectation of the sender's investment belief is at most one. Choosing $\NoInv$ generates guilt cost
\begin{equation*}
\guilt \cdot \DifferenceI_\sender \cdot
\EV^{\eqIIbeliefr (\messagefun,\msg_\receiver)}[\Ibeliefs(\Inv)].
\end{equation*}
The receiver's expected utility difference between choosing $\Inv$ and choosing $\NoInv$ is therefore
\begin{equation*}
\AdvantageI_\receiver(\posterior_{\messagefun,\msg_\receiver})
+\guilt \cdot \DifferenceI_\sender \cdot
\EV^{\eqIIbeliefr(\messagefun,\msg_\receiver)}[\Ibeliefs(\Inv)].
\end{equation*}
Sequential rationality requires this difference to be nonnegative if $\eqmstrat_\receiver \Rounds {\Inv | \messagefun,\msg_\receiver}=1$, nonpositive if $\eqmstrat_\receiver \Rounds { \Inv | \messagefun,\msg_\receiver } =0$, and zero if $\eqmstrat_\receiver \Rounds { \Inv | \messagefun,\msg_\receiver } \in (0,1)$.

The expectation $\EV^{\eqIIbeliefr(\messagefun,\msg_\receiver)}[\Ibeliefs(\Inv)]$ summarizes the self-persuasion channel. In the public-message baseline, the sender and receiver observe the same message, so this expectation equals $\eqmstrat_\receiver \Rounds { \Inv | \messagefun,\msg_\receiver}$. In the blind-sender case, the sender's private message is degenerate. Her first-order investment belief then equals the ex ante investment probability $\sum_{\msg_\receiver \in \Messages_\receiver} \messagefun (\msg_\receiver) \cdot \eqmstrat_\receiver \Rounds { \Inv | \messagefun,\msg_\receiver }$, and the receiver's payoff-relevant second-order expectation equals this same probability after every receiver message. The general model nests both cases while allowing arbitrary correlation between the players' private messages. These consistency equations concern messages of positive probability; beliefs after zero-probability private messages require a separate off-path specification.

\begin{proposition}
\label[proposition]{prop:self_persuasion}\gimvtarget{paper-private}
The maximal equilibrium investment probability is $\eqGPBErespSP (\guilt)$, where $\eqGPBErespSP (\guilt) = \maxenvelopevalue$. In particular:
\begin{itemize}[leftmargin=*]
\item if $\prior\geq \lcutoffI(\guilt)$, an uninformative message function attains investment with probability $1$;

\item if $\prior < \lcutoffI(\guilt)$, the optimum is attained by a message function that induces two receiver posteriors, $\posterior_{\messagefun,\msgH}= \lcutoffI(\guilt)$ and $\posterior_{\messagefun,\msgL}=0$, where $\messagefun(\msgH)= \dfrac{\prior}{\lcutoffI (\guilt)}$ and with investment after $\msgH$ and non-investment after $\msgL$.
\end{itemize}
At the optimum, the sender's private message can be chosen to be perfectly correlated with the receiver's message.
\end{proposition}

\Mref{prop:self_persuasion} shows that self-persuasion restores the upper-envelope value. The sender can use her own information to shape the expectation benchmark entering the receiver's guilt term. However, self-persuasion does not improve upon the sender-favorable public-message benchmark. The reason is that $\EV^{\eqIIbeliefr (\messagefun,\msg_\receiver)} [\Ibeliefs (\Inv)]$ is an expected investment probability and as such cannot exceed one. The public-message benchmark already attains this maximal value after the investment-inducing message. After $\msgH$, the receiver knows that the sender expects investment with probability $1$. No richer joint message function can make the receiver believe that the sender expected investment with probability greater than one. The result also clarifies what kind of self-persuasion is useful. The sender does not need to learn the state. Instead, she wants her own information to align her expectations with the receiver's recommendation. In the optimal construction, the sender's message is perfectly correlated with the receiver's message. Thus, the sender is, in a precise sense, as persuaded as the receiver. An optimal joint message function can be chosen to coincide with the public-message structure, not because public observability is assumed, but because perfect correlation between the two private messages implements the \say{strongest} possible expectation-steering channel.

It should be observed that \Mref{prop:self_persuasion} actually nests two polar cases, namely, sender blindness and full self-revelation, which we now address.

Regarding \emph{sender blindness}, if the sender's private message is degenerate, then the sender's expectation cannot condition on the receiver's message. Letting 
\begin{equation*}
\eaInv \defined \sum_{\msg_\receiver\in\Messages_\receiver}\messagefun (\msg_\receiver)\cdot \eqmstrat_\receiver \Rounds { \Inv | \messagefun,\msg_\receiver}
\end{equation*}
denote the \emph{ex ante investment probability}, the receiver believes after every message that the sender expects investment with probability $\eaInv$. Hence, the receiver invests at posterior $\posterior$ only if $\AdvantageI_\receiver (\posterior) +\guilt \cdot \eaInv \cdot \DifferenceI_\sender \geq 0$ or, alternatively, only if $\posterior \geq \lcutoffI (\guilt \cdot \eaInv)$. Thus, blindness pools the sender's expectations across receiver messages. This may preserve some guilt after messages that induce non-investment, but it also weakens guilt after messages that induce investment. Now, letting $\blindsInv$ denote the optimal blind-sender investment probability, when $\prior < \lcutoffI (\guilt)$, $\blindsInv$ is pinned down by $\prior = \blindsInv \cdot \lcutoffI (\guilt \cdot \blindsInv)$, whereas the joint self-persuasion optimum is
\begin{equation*}
\eqGPBErespSP (\guilt) = \dfrac{\prior}{\lcutoffI (\guilt)}.
\end{equation*}
Since $\blindsInv < 1$, we have $\lcutoffI(\guilt  \cdot \blindsInv) > \lcutoffI (\guilt)$, and therefore
\begin{equation*}
\blindsInv = \dfrac{\prior}{\lcutoffI (\guilt \cdot \blindsInv)} < \dfrac{\prior}{\lcutoffI (\guilt)} = \eqGPBErespSP (\guilt) .
\end{equation*}
Thus, self-persuasion strictly improves upon sender blindness whenever $\prior < \lcutoffI (\guilt)$.

Concerning \emph{full self-revelation}, compare two information structures when $\prior<\lcutoffI(\guilt)$. In both, the receiver's favorable message induces posterior $\lcutoffI(\guilt)$ and his other message induces posterior zero. If the sender learns which recommendation occurred, she expects investment with probability one after $\msgH$. If she learns only the state, the low state is compatible with both recommendations. Her expected investment in that state is then strictly below one. After $\msgH$ the receiver assigns positive probability to the low state, so his belief about her expectation is also strictly below one. At the binding cutoff investment is no longer optimal for him under the proposed action profile. The sender could also learn both the state and the recommendation. Observing the recommendation is sufficient to attain the bound in \Mref{prop:self_persuasion}.

\subsection{Receiver Communication}
\label{subsec:receiver_communication}

We finally consider receiver communication by focusing on two possible cases:
\begin{itemize}[leftmargin=*]
\item receiver cheap talk;

\item receiver counter-persuasion.
\end{itemize}

Concerning \emph{cheap talk}, we consider a scenario where, after observing his private message $\msg_\receiver$, the receiver can send a cheap-talk message $\cheapmsg \in \CheapMessages$ in the spirit of \cite{Crawford_Sobel_1982} to the sender before choosing his action, with the sender observing her private message $\msg_\sender$ and the cheap-talk message $\cheapmsg$, but not the receiver's message $\msg_\receiver$. 
	
Receiver cheap talk cannot increase the sender's maximal investment probability beyond $\maxenvelopevalue$. After any report her expected investment probability is at most one, so an investing receiver must still have a posterior at least $\lcutoffI(\guilt)$. The sender can attain the bound by using the joint message function of \Mref{prop:self_persuasion} in a continuation in which the receiver's report conveys no information.
	
For a fixed joint message function $\messagefun$, there is also a receiver-favorable continuation. The receiver reports his intended material best action and takes it. The sender then correctly anticipates his choice and he incurs no guilt. A different report followed by a different action cannot improve on the material payoff he already receives. If he chooses $\NoInv$ at $\hcutoffN$, the induced continuation is the lower envelope.

If this continuation is played after every sender message function, the sender's design problem has supremum $\prior/\hcutoffN$. Each feasible design gives strictly less. If instead the receiver selects $\Inv$ at material indifference, the same receiver-favorable reasoning allows the sender to attain $\prior/\hcutoffN$ with posteriors $0$ and $\hcutoffN$.

We next allow the receiver to commit to a reporting rule $\countermessagefun(\countermsg\mid\msg_\receiver)$ after the sender has chosen a joint message function. The sender observes the counter-message before the receiver acts. The report is generated from the receiver's own private message, so it supplies him with no further information about the state.
	
Before observing his message, the receiver can commit to reporting $\countermsg^{\NoInv}$ when $\posterior_{\messagefun,\msg_\receiver}\leq\hcutoffN$ and $\countermsg^{\Inv}$ otherwise. The resulting action yields his highest material payoff after every message, with zero guilt. An alternative reporting rule therefore cannot improve his ex ante payoff. If he chooses his report after observing his message, the same comparison holds for that message. This timing equivalence concerns the specified lower-envelope continuation.\footnote{The receiver may also observe the counter-message. Under the deterministic rule he already knows it from his private message.}

For each fixed sender experiment, committed reporting can therefore implement the lower envelope. The sender who anticipates that continuation faces the same supremum as under cheap talk.

Control of communication affects whose expectations the messages convey. A sender who learns the investment recommendation can attain the upper-envelope value, whereas a receiver who can announce his material best action can obtain his material payoff after every message. Since cheap talk also admits a continuation in which reports are ignored, which of these outcomes prevails under cheap talk depends on the continuation played.

\section{Discussion}
\label{sec:discussion}\gimvtarget{paper-discussion}

\paragraph{Testability} The experimental work of \cite{Dufwenberg_Gneezy_2000} and \cite{Charness_Dufwenberg_2006} suggests how one might study guilt in persuasion.\footnote{See also \cite{Ellingsen_et_al_2010} and \cite{Vanberg_2008}.} At the same posterior about the state, different labels can change investment if they change what the receiver believes the sender expects. A test would therefore need to distinguish the posterior about the state, the sender's expected investment, the receiver's belief about that expectation, and his sensitivity to disappointing it. The pure equilibria in \Sref{subsubsec:pure_strategy_equilibria} provide a benchmark for such a comparison.

\paragraph{Reduced Form Analysis} With respect to the literature on psychological game theory as exemplified by \cite{Battigalli_et_al_2019}, assuming our material game as defined in \Sref{subsec:primitives}, according to the \say{standard} way of proceeding proper of psychological game theory, a first-order belief of the sender should be a belief of the sender over the receiver's \emph{strategies}, whereas a second-order belief of the receiver should be a belief of the receiver over the sender's strategies and the sender's beliefs over the receiver's \emph{strategies}. Moreover, following the literature on guilt aversion starting from \cite{Battigalli_Dufwenberg_2007}, the sender's expectation that the receiver may disappoint should be the one she holds at the initial history, i.e., before she has committed to a given message function, with the receiver possibly updating his beliefs about it. Thus, in the present work we adopt a reduced form analysis which is built on a \say{history-contingent benchmark} both for the first-order and second-order beliefs, that focuses on the receiver's \emph{actions}, and on the sender's expectation. This modeling choice allows us to remain true to the peculiarities of a persuasion environment by additionally retaining---and introducing in that context in a minimal fashion---the disappointment-based mechanism of guilt aversion.

We evaluate disappointment against the sender's expectation after the message and before the receiver acts.

\paragraph{Guilt \& Higher-Order Beliefs} In the present work, we focus on first-order and second-order beliefs. This is in the spirit of what can be found in \cite{Battigalli_et_al_2019},\footnote{See also \cite{Battigalli_Dufwenberg_2022}.} where it is argued that first-order beliefs are enough to capture most of the psychological phenomena covered in the literature, with second-order beliefs needed for cases such as guilt. Thus, in other words, there is no need to go further by contemplating higher-order beliefs (as built, for example, in \cite{Mertens_Zamir_1985}).

\paragraph{Symmetric vs. Asymmetric Information} We assume the sender to be uninformed regarding the state before committing to the message function in the spirit of \cite{Kamenica_Gentzkow_2011}. Of course, it would have been possible to study the case in which the sender is actually informed regarding the state before committing, which would have been in the spirit of \cite{Hedlund_2017}. We opted to focus on introducing guilt in the standard Bayesian persuasion model to provide a benchmark for subsequent analyses in the presence of guilt.

\paragraph{Single vs. Multiple Receivers} We assume the presence of \emph{one} receiver. Naturally, we could have opted for an environment with \emph{multiple} receivers in the spirit of \cite{Zeng_2026}. This would be an important case to address, in particular for its potential ramifications for applications on voting (and political science at large).\footnote{See \cite{Alonso_Camara_2016}, \cite{Bardhi_Guo_2018}, and \cite{Heese_Lauermann_2025} with respect to Bayesian persuasion and voting.} Once more, we chose to address the presence of guilt in the standard Bayesian persuasion model to provide a benchmark.

\appendix
\section*{Appendix}
\addtocontents{toc}{\protect\setcounter{tocdepth}{4}}

\section{Proofs}
\label{app:proofs}

\subsection{%
\texorpdfstring{Proof of \Sref{sec:notation_benchmark}}%
{Proof of Section 4}%
}
\label{app:notation_benchmark}

\begin{proof}[Proof of \Mref{lem:Kamenica_Gentzkow_2011}]
Since $\guilt = 0$, the receiver's utility collapses to his material payoff, so that $\Inv$ is sequentially rational at a posterior $\posterior$ if and only if $\AdvantageI_\receiver (\posterior) \geq 0$, i.e., $\posterior \geq \hcutoffN$. As in the benchmark, the receiver chooses $\Inv$ at indifference.\footnote{This is the only tie-breaking compatible with the existence of a sender-optimal message function: if the receiver chose $\NoInv$ at $\hcutoffN$, the sender's supremum below would not be attained.} Hence, the sender's material payoff as a function of the receiver's posterior $\posterior$ is
\begin{equation*}
v_\sender (\posterior) \defined
\begin{cases}
\materialpay_\sender (\NoInv) & \text{if } \posterior < \hcutoffN, \\
\materialpay_\sender (\Inv) & \text{if } \posterior \geq \hcutoffN.
\end{cases}
\end{equation*}
This is a step function that jumps from $\materialpay_\sender (\NoInv)$ to $\materialpay_\sender (\Inv)$ at $\posterior = \hcutoffN$. Since $\prior < \hcutoffN$ by \Mref{ass:advantage_prior}, we have $v_\sender (\prior) = \materialpay_\sender (\NoInv)$, which is strictly below the concave closure $V_\sender (\prior)$ of $v_\sender$. By concavification \citep{Kamenica_Gentzkow_2011}, the value of the sender's optimal message function is $V_\sender (\prior)$, subject to Bayes plausibility as in \Mref{eq:Bayes_plausibility}.

Since $v_\sender (\cdot)$ is a step function taking only two values, its concave closure $V_\sender$ is the linear function connecting the points $\big(0, \materialpay_\sender (\NoInv)\big)$ and $\big(\hcutoffN, \materialpay_\sender (\Inv)\big)$ on the interval $[0, \hcutoffN]$, and equals $\materialpay_\sender (\Inv)$ for $\posterior \geq \hcutoffN$. In particular,
\begin{equation*}
V_\sender (\prior)
= \materialpay_\sender (\NoInv) + \dfrac{\prior}{\hcutoffN} \cdot \big(\materialpay_\sender (\Inv) - \materialpay_\sender (\NoInv)\big)
= \materialpay_\sender (\NoInv) + \dfrac{\prior}{\hcutoffN} \cdot \DifferenceI_\sender .
\end{equation*}
The optimal posteriors implemented by the equilibrium message function $\eqmessagefun \in \FamMessageFunsDouble$ are $\eqposterior_{\eqmessagefun, \msgH} = \hcutoffN$ and $\eqposterior_{\eqmessagefun, \msgL} = 0$, with weights $\eqmessagefun (\msgH) = \dfrac{\prior}{\hcutoffN}$ and $\eqmessagefun (\msgL) = 1 - \dfrac{\prior}{\hcutoffN}$, respectively. Bayes plausibility holds because
\begin{equation*}
\eqmessagefun (\msgH) \cdot \hcutoffN + \eqmessagefun (\msgL) \cdot 0 = \dfrac{\prior}{\hcutoffN} \cdot \hcutoffN = \prior .
\end{equation*}
Under $\eqmessagefun$, the receiver invests after $\msgH$ and does not invest after $\msgL$. The sender's expected payoff is
\begin{equation*}
V_\sender (\prior) = \dfrac{\prior}{\hcutoffN} \cdot \materialpay_\sender (\Inv) + \Rounds{ 1 - \dfrac{\prior}{\hcutoffN} } \cdot \materialpay_\sender (\NoInv) ,
\end{equation*}
which equals the concave closure evaluated at $\prior$.

Finally, the conditional probabilities in \Mref{eq:KG11} follow from Bayes' rule. Since $\eqposterior_{\eqmessagefun, \msgL} = 0$, \Mref{def:Bayes_posterior} requires
\begin{equation*}
\eqposterior_{\eqmessagefun, \msgL} = \dfrac{\prior \cdot \eqmessagefun \Rounds{ \msgL | \stateH }}{\prior \cdot \eqmessagefun \Rounds{ \msgL | \stateH } + (1 - \prior) \cdot \eqmessagefun \Rounds{ \msgL | \stateL }} = 0 ,
\end{equation*}
which implies $\eqmessagefun \Rounds{ \msgL | \stateH } = 0$ and $\eqmessagefun \Rounds{ \msgH | \stateH } = 1$. Requiring $\eqmessagefun (\msgH) = \dfrac{\prior}{\hcutoffN}$ then gives, from \Mref{eq:unconditional_prob},
\begin{equation*}
\eqmessagefun (\msgH) = \prior \cdot \eqmessagefun \Rounds{ \msgH | \stateH } + (1 - \prior) \cdot \eqmessagefun \Rounds{ \msgH | \stateL } = \prior + (1 - \prior) \cdot \eqmessagefun \Rounds{ \msgH | \stateL } = \dfrac{\prior}{\hcutoffN} ,
\end{equation*}
hence
\begin{equation*}
\eqmessagefun \Rounds{ \msgH | \stateL } = \dfrac{\prior}{(1 - \prior)} \cdot \dfrac{(1 - \hcutoffN)}{\hcutoffN} . \qedhere
\end{equation*}
\end{proof}

\subsection{%
\texorpdfstring{Proofs of \Sref{sec:analysis}}%
{Proofs of Section 6}%
}
\label{app:analysis}

\begin{proof}[Proof of \Mref{prop:outcome_equivalence}]
Fix a pure GPBE $\Rounds { \eqmessagefun, \eqstrat_{\receiver} , \eqposterior , \eqIbeliefs, \eqIIbeliefr }$ and let
\begin{equation*}
\eqeaInv \defined \sum_{\msg \in \supp \eqmessagefun} \eqmessagefun (\msg) \cdot \eqstrat_\receiver \Rounds{ \Inv | \eqmessagefun, \msg }
\end{equation*}
denote its equilibrium probability of $\Inv$.

\noindent\emph{Lower bound on $\eqeaInv$.} Fix $\varep \in (0, 1 - \hcutoffN]$ and consider the message function $\messagefun_\varep \in \FamMessageFunsDouble$ with $\messagefun_\varep \Rounds{ \msgH | \stateH } = 1$ and $\messagefun_\varep (\msgH) = \dfrac{\prior}{\hcutoffN + \varep}$, which implements $\posterior_{\messagefun_\varep, \msgH} = \hcutoffN + \varep$ and $\posterior_{\messagefun_\varep, \msgL} = 0$. At the history $(\messagefun_\varep, \msgH)$, we have $\AdvantageI_\receiver (\hcutoffN + \varep) > 0$. Since, by \Mref{eq:receiver_utility_function_NoInv}, guilt can only lower the receiver's utility from $\NoInv$, $\Inv$ is strictly optimal for every second-order belief, i.e., $\pureGPBEresp (\hcutoffN + \varep) = \{ \Inv \}$ as in \Mref{eq:BR_pure_recalled}. Hence, Property (3) of \Mref{def:GPBE} gives $\eqstrat_\receiver \Rounds{ \Inv | \messagefun_\varep, \msgH } = 1$, and the sender can guarantee investment probability at least $\dfrac{\prior}{\hcutoffN + \varep}$. Since $\eqmessagefun$ satisfies Property (1) of \Mref{def:GPBE}, we have $\eqeaInv \geq \dfrac{\prior}{\hcutoffN + \varep}$. Letting $\varep \downarrow 0$ yields
\begin{equation}
\label{eq:proof_lambda_lower_bound}
\eqeaInv \geq \dfrac{\prior}{\hcutoffN} > \prior > 0 ,
\end{equation}
where the strict inequalities use $\hcutoffN < 1$ and the full support of $\prior$. In particular, the case $\eqeaInv = 0$ cannot occur.

\noindent\emph{Case $\eqeaInv = 1$.} Then, the sender's payoff is $\materialpay_\sender (\Inv)$. Let $\eqmessagefun' \in \FamMessageFunsDouble$ be uninformative, so that the posterior after every on-path message is $\prior$. If a pure GPBE achieves $\eqeaInv = 1$, then the receiver plays $\Inv$ after every on-path message, so that $\AdvantageI_\receiver (\eqposterior_{\eqmessagefun, \msg}) \geq - \guilt \cdot \DifferenceI_\sender$ for every $\msg \in \supp \eqmessagefun$. Since $\AdvantageI_\receiver (\cdot)$ is affine and the posteriors average to $\prior$ by \Mref{eq:Bayes_plausibility}, we obtain $\AdvantageI_\receiver (\prior) \geq - \guilt \cdot \DifferenceI_\sender$, i.e., $\prior \geq \lcutoffI (\guilt)$. Hence, any $\eqthreshold \in \big[ \max \{ 0, \lcutoffI (\guilt) \}, \prior \big]$ is a GPBE-compatible threshold, because $\prior < \hcutoffN$ by \Mref{ass:advantage_prior}. Under $\eqstrat^{\eqthreshold}_\receiver$, the receiver invests after every on-path message of $\eqmessagefun'$, the sender obtains the maximal payoff $\materialpay_\sender (\Inv)$, and sequential rationality holds at every history by GPBE-compatibility. Thus, $(\eqmessagefun', \eqstrat^{\eqthreshold}_\receiver)$ is the strategy part of a pure GPBE (with Bayesian posteriors on path, arbitrary posteriors off path, and first- and second-order beliefs given by Properties (4)-(5) of \Mref{def:GPBE}).

\noindent\emph{Case $\eqeaInv \in (0,1)$.} We build a message function $\eqmessagefun' \in \FamMessageFunsDouble$ and a threshold pure strategy such that the probability of $\Inv$ is $\eqeaInv$. Set
\begin{equation*}
\eqthreshold \defined \dfrac{\prior}{\eqeaInv} .
\end{equation*}
Since $\eqeaInv \in (0,1)$, we have $\eqthreshold > \prior$. Moreover, \Mref{eq:proof_lambda_lower_bound} gives $\eqthreshold \leq \hcutoffN$.

Next, we show $\eqthreshold \geq \max \{ 0, \lcutoffI (\guilt) \}$. Since $(\eqmessagefun, \eqstrat_\receiver)$ is part of a pure GPBE with $\eqeaInv > 0$, every on-path message $\msg$ with $\eqstrat_\receiver \Rounds{ \Inv | \eqmessagefun, \msg } = 1$ satisfies $\AdvantageI_\receiver (\eqposterior_{\eqmessagefun, \msg}) \geq - \guilt \cdot \DifferenceI_\sender$, i.e., $\eqposterior_{\eqmessagefun, \msg} \geq \lcutoffI (\guilt)$. Bayes plausibility implies that the average posterior among such messages, defined by
\begin{equation*}
\bar{\posterior}_{\Inv} \defined \dfrac{1}{\eqeaInv} \sum_{\msg \in \supp \eqmessagefun} \eqmessagefun (\msg) \cdot \eqstrat_\receiver \Rounds{ \Inv | \eqmessagefun, \msg } \cdot \eqposterior_{\eqmessagefun, \msg} ,
\end{equation*}
satisfies $\prior = \eqeaInv \cdot \bar{\posterior}_{\Inv} + (1 - \eqeaInv) \cdot \bar{\posterior}_{\NoInv} \geq \eqeaInv \cdot \bar{\posterior}_{\Inv}$, where $\bar{\posterior}_{\NoInv} \geq 0$ is the average posterior among on-path messages after which the receiver plays $\NoInv$. Hence, $\bar{\posterior}_{\Inv} \leq \prior / \eqeaInv = \eqthreshold$. Combining $\bar{\posterior}_{\Inv} \geq \lcutoffI (\guilt)$ with $\bar{\posterior}_{\Inv} \leq \eqthreshold$ yields $\eqthreshold \geq \lcutoffI (\guilt)$, and $\eqthreshold > \prior > 0$. Therefore, $\eqthreshold \in \big[ \max \{ 0, \lcutoffI (\guilt) \}, \hcutoffN \big]$, i.e., $\eqthreshold$ is GPBE-compatible.

Next, we construct $\eqmessagefun'$ implementing posteriors $\eqthreshold$ and $0$ with probabilities $\eqeaInv$ and $1 - \eqeaInv$. Define
\begin{equation*}
\eqmessagefun' \Rounds{ \msgH | \stateH } \defined 1
\qquad \text{and} \qquad
\eqmessagefun' \Rounds{ \msgH | \stateL } \defined \omega ,
\end{equation*}
with $\eqmessagefun' \Rounds{ \msgL | \state } \defined 1 - \eqmessagefun' \Rounds{ \msgH | \state }$ for every $\state \in \States$, where $\omega \in (0,1)$ is chosen so that $\eqmessagefun' (\msgH) = \prior + (1 - \prior) \cdot \omega = \eqeaInv$, i.e.,
\begin{equation*}
\omega = \dfrac{\eqeaInv - \prior}{1 - \prior} .
\end{equation*}
Since $\eqeaInv \in (\prior, 1)$ by \Mref{eq:proof_lambda_lower_bound}, we have $\omega \in (0,1)$. By \Mref{def:Bayes_posterior},
\begin{equation*}
\eqposterior_{\eqmessagefun', \msgH} = \dfrac{\prior}{\prior + (1 - \prior) \cdot \omega} = \dfrac{\prior}{\eqeaInv} = \eqthreshold ,
\end{equation*}
and, since $\eqmessagefun' \Rounds{ \msgL | \stateH } = 0$, $\eqposterior_{\eqmessagefun', \msgL} = 0$. Thus, $\eqmessagefun' \in \FamMessageFunsDouble$ generates exactly two on-path posteriors: $\eqthreshold$ with probability $\eqeaInv$, and $0$ with probability $1 - \eqeaInv$.

Let the receiver play the threshold pure strategy $\eqstrat^{\eqthreshold}_\receiver$ as in \Mref{eq:nondegenerate_actions_cutoff} at every history. Since $\eqthreshold$ is GPBE-compatible, Property (3) of \Mref{def:GPBE} holds at every history, on and off path. On path, $\eqstrat^{\eqthreshold}_\receiver (\eqmessagefun', \msgH) = \Inv$ and $\eqstrat^{\eqthreshold}_\receiver (\eqmessagefun', \msgL) = \NoInv$, because $\eqposterior_{\eqmessagefun', \msgL} = 0 < \eqthreshold$.

Given the threshold strategy, for any message function $\messagefun \in \FamMessageFuns$ the probability of $\Inv$ is
\begin{equation*}
\sum_{\msg \in \supp \messagefun} \messagefun (\msg) \cdot \mathds{1} \{ \Bayesposterior_{\messagefun, \msg} \geq \eqthreshold \} ,
\end{equation*}
which, by Bayes plausibility and since posteriors are nonnegative, is at most $\prior / \eqthreshold = \eqeaInv$. This bound is attained by $\eqmessagefun'$. Hence, $\eqmessagefun'$ satisfies Property (1) of \Mref{def:GPBE}, and $(\eqmessagefun', \eqstrat^{\eqthreshold}_\receiver)$ is the strategy part of a pure GPBE (with first- and second-order beliefs given by Properties (4)-(5)).

Under $(\eqmessagefun', \eqstrat^{\eqthreshold}_\receiver)$, the receiver invests exactly when $\msgH$ occurs, and $\eqmessagefun' (\msgH) = \eqeaInv$. Hence, the two strategy parts are outcome-equivalent. We have constructed a pure GPBE that (1) is outcome-equivalent to the original one, (2) has a receiver's threshold pure strategy with GPBE-compatible threshold $\eqthreshold \in \big[ \max \{ 0, \lcutoffI (\guilt) \}, \hcutoffN \big]$, and (3) has $\eqmessagefun' \in \FamMessageFunsDouble$.
\end{proof}

\begin{proof}[Proof of \Mref{cor:outcome_equivalence}]
Fix a pure GPBE $\Rounds { \eqmessagefun, \eqstrat_{\receiver} , \eqposterior , \eqIbeliefs, \eqIIbeliefr }$ and let $\eqeaInv$ be its equilibrium probability of $\Inv$. By \Mref{prop:outcome_equivalence}, there exists an outcome-equivalent pure GPBE with $\eqmessagefun' \in \FamMessageFunsDouble$ and GPBE-compatible threshold receiver behavior. We show that the pure GPBE constructed in the proof of \Mref{prop:outcome_equivalence} weakly increases the receiver's expected utility. By \Mref{eq:proof_lambda_lower_bound}, $\eqeaInv > 0$.

In a pure GPBE the psychological term is zero on path: after an on-path message with $\eqstrat_\receiver \Rounds{ \Inv | \eqmessagefun, \msg } = 0$, Properties (4)-(5) of \Mref{def:GPBE} give $\Benchmark_\receiver [\eqIIbeliefr (\eqmessagefun, \msg)] = \materialpay_\sender (\NoInv)$, so that $\utility_\receiver = \materialpay_\receiver$ by \Mref{eq:receiver_utility_function_NoInv}; after $\Inv$ there is no guilt. Define
\begin{equation*}
M_\NoInv \defined \prior \cdot \materialpay_\receiver (\NoInv, \stateH) + (1 - \prior) \cdot \materialpay_\receiver (\NoInv, \stateL) ,
\end{equation*}
and let $\bar{\posterior}_{\Inv}$ and $\bar{\posterior}_{\NoInv}$ be as in the proof of \Mref{prop:outcome_equivalence}. Then, by the linearity of $\AdvantageI_\receiver (\cdot)$ and Bayes plausibility, the receiver's ex ante expected utility under the original GPBE is $M_\NoInv + \eqeaInv \cdot \AdvantageI_\receiver (\bar{\posterior}_{\Inv})$.

If $\eqeaInv = 1$, then $\bar{\posterior}_{\Inv} = \prior$ and the constructed GPBE (uninformative $\eqmessagefun'$, investment after every on-path message) yields the same expected utility $M_\NoInv + \AdvantageI_\receiver (\prior)$.

If $\eqeaInv \in (0,1)$, Bayes plausibility implies $\prior = \eqeaInv \cdot \bar{\posterior}_{\Inv} + (1 - \eqeaInv) \cdot \bar{\posterior}_{\NoInv}$, and, since $\bar{\posterior}_{\NoInv} \geq 0$, we have $\bar{\posterior}_{\Inv} \leq \prior / \eqeaInv$. The constructed GPBE induces posteriors
\begin{equation*}
\eqposterior_{\eqmessagefun', \msgH} = \dfrac{\prior}{\eqeaInv}
\qquad \text{and} \qquad
\eqposterior_{\eqmessagefun', \msgL} = 0 ,
\end{equation*}
with $\Inv$ after $\msgH$ and $\NoInv$ after $\msgL$. Hence, the receiver's expected utility under this GPBE is $M_\NoInv + \eqeaInv \cdot \AdvantageI_\receiver (\prior / \eqeaInv)$. Because $\AdvantageI_\receiver (\cdot)$ is strictly increasing (\Mref{rem:advantage_property}) and $\bar{\posterior}_{\Inv} \leq \prior / \eqeaInv$, the receiver's expected utility weakly increases. Thus, starting from any pure GPBE, one can find a threshold two-message pure GPBE that preserves the sender's payoff and weakly increases the receiver's expected utility.
\end{proof}

\begin{proof}[Proof of \Mref{prop:two_messages_mixed}]
Since the GPBE continuation response is posterior-measurable, there is a function $\varphi : [0,1] \to [0,1]$ such that $\eqmstrat_\receiver \Rounds{ \Inv | \messagefun, \msg } = \varphi (\Bayesposterior_{\messagefun, \msg})$ for every $\messagefun \in \FamMessageFuns$ and $\msg \in \supp \messagefun$. We first show that for every $\messagefun \in \FamMessageFuns$ there exists $\messagefun' \in \FamMessageFunsDouble$ with
\begin{equation}
\label{eq:proof_two_messages_weakly_better}
\sum_{\msg \in \supp \messagefun'} \messagefun' (\msg) \cdot \varphi (\Bayesposterior_{\messagefun', \msg}) \geq \sum_{\msg \in \supp \messagefun} \messagefun (\msg) \cdot \varphi (\Bayesposterior_{\messagefun, \msg}) .
\end{equation}

Let $\posterior_1, \dots, \posterior_K$ be the distinct posteriors induced by the on-path messages of $\messagefun$, and let $w_k$ be the total probability of the messages inducing $\posterior_k$, so that $\sum_k w_k = 1$ and $\sum_k w_k \cdot \posterior_k = \prior$ by \Mref{eq:Bayes_plausibility}. By posterior-measurability, the right-hand side of \Mref{eq:proof_two_messages_weakly_better} equals $\sum_k w_k \cdot \varphi (\posterior_k)$. Consider the problem
\begin{equation*}
\max_{(w'_k)_{k} \in \Reals^K_{\geq 0}} \ \sum_{k=1}^K w'_k \cdot \varphi (\posterior_k)
\quad \text{subject to} \quad
\sum_{k=1}^K w'_k = 1 , \quad \sum_{k=1}^K w'_k \cdot \posterior_k = \prior .
\end{equation*}
The objective and the constraints are linear in $(w'_k)_k$, so this is a (finite-dimensional) linear program; it is feasible (take $w'_k = w_k$) and bounded. Hence, it admits an optimal basic feasible solution. Since the feasible set is characterized by one scalar moment constraint (the mean) plus the normalization constraint, a basic feasible solution has at most two positive entries. Hence, there exists a distribution supported on at most two posteriors $\{ \posterior_a, \posterior_b \}$ with weights $w^*, 1 - w^*$ such that $w^* \cdot \posterior_a + (1 - w^*) \cdot \posterior_b = \prior$ and $w^* \cdot \varphi (\posterior_a) + (1 - w^*) \cdot \varphi (\posterior_b) \geq \sum_k w_k \cdot \varphi (\posterior_k)$.

Because the state space is binary, any such distribution can be implemented by a message function in $\FamMessageFunsDouble$, a standard \say{splitting} construction: with $\posterior_a \geq \posterior_b$, let
\begin{equation*}
\messagefun' \Rounds{ \msgH | \stateH } \defined \dfrac{w^* \cdot \posterior_a}{\prior} ,
\qquad
\messagefun' \Rounds{ \msgH | \stateL } \defined \dfrac{w^* \cdot (1 - \posterior_a)}{1 - \prior} ,
\end{equation*}
which lie in $[0,1]$ by the mean constraint and give $\messagefun' (\msgH) = w^*$ and, if $w^* \in (0,1)$, $\Bayesposterior_{\messagefun', \msgH} = \posterior_a$ and $\Bayesposterior_{\messagefun', \msgL} = \posterior_b$ (if $w^* \in \{0,1\}$, $\messagefun'$ is uninformative and its only on-path message induces posterior $\prior$). By posterior-measurability, the receiver's response after each message of $\messagefun'$ is $\varphi$ evaluated at its posterior, which proves \Mref{eq:proof_two_messages_weakly_better}.

Now, let $\messagefun^*$ be a maximizer as in the statement and let $\eqmessagefun \in \FamMessageFunsDouble$ be the message function obtained by applying \Mref{eq:proof_two_messages_weakly_better} to $\messagefun^*$. Thus, $\eqmessagefun$ achieves at least the maximal value, which implies that it is itself a maximizer.
\end{proof}

\begin{proof}[Proof of \Mref{lem:binding_structure_pure}]
Fix any feasible tuple $\big(\messagefun (\msgH), (\posteriorL, \posteriorH) \big)$ of \Mref{eq:sender_problem} with $\messagefun (\msgH) \in (0,1)$ and $\posteriorL < \posteriorH$. From Bayes plausibility, we rearrange \Mref{eq:Bayes_plausibility_doubleton} to obtain
\begin{equation}
\label{eq:proof_pi_formula}
\messagefun (\msgH) = \dfrac{\prior - \posteriorL}{\posteriorH - \posteriorL} .
\end{equation}
Feasibility implies $\posteriorH \geq \eqthreshold > \prior$ and, consequently, $\posteriorL < \prior$ (otherwise the mean $\prior$ could not be obtained with weight $\messagefun (\msgH) \in (0,1)$ on $\posteriorH$ and weight $1 - \messagefun (\msgH)$ on $\posteriorL$).

Holding $\posteriorH$ fixed, the expression in \Mref{eq:proof_pi_formula} strictly increases as $\posteriorL$ decreases. Formally, for $\posteriorH$ fixed and $\posterior'_{\messagefun, \msgL} < \posteriorL$, writing $x \defined \posteriorL$, $x' \defined \posterior'_{\messagefun, \msgL}$ and $y \defined \posteriorH$ to lighten notation,
\begin{equation*}
\dfrac{\prior - x'}{y - x'} - \dfrac{\prior - x}{y - x}
= \dfrac{(\prior - x') \cdot (y - x) - (\prior - x) \cdot (y - x')}{(y - x') \cdot (y - x)}
= \dfrac{(x - x') \cdot (y - \prior)}{(y - x') \cdot (y - x)} > 0 ,
\end{equation*}
because $x - x' > 0$ and $y > \prior$. Thus, replacing $\posteriorL$ by a smaller (nonnegative) value preserves feasibility (it relaxes $\posteriorL < \eqthreshold$ and $\posteriorL \leq \hcutoffN$) and strictly increases $\messagefun (\msgH)$.

Holding $\posteriorL$ fixed, \Mref{eq:proof_pi_formula} shows that $\messagefun (\msgH)$ strictly decreases in $\posteriorH - \posteriorL$ (since $\prior - \posteriorL > 0$). Hence, it strictly increases when $\posteriorH$ decreases, provided we maintain $\posteriorH \geq \eqthreshold$, which also guarantees $\posteriorH \geq \lcutoffI (\guilt)$ because $\eqthreshold \geq \max \{ 0, \lcutoffI (\guilt) \}$. Thus, the unique solution of \Mref{eq:sender_problem} sets $\posteriorL$ as low as possible (namely, $0$) and $\posteriorH$ as low as possible subject to $\posteriorH \geq \eqthreshold$ (namely, $\eqthreshold$). Substituting $\posteriorL = 0$ and $\posteriorH = \eqthreshold$ into \Mref{eq:proof_pi_formula} yields $\eqmessagefun (\msgH) = \prior / \eqthreshold \in (0,1)$, proving \Mref{eq:optimal_posteriors}. As in the proof of \Mref{lem:Kamenica_Gentzkow_2011}, these posteriors are implemented by $\eqmessagefun \Rounds{ \msgH | \stateH } = 1$ and $\eqmessagefun \Rounds{ \msgH | \stateL } = \dfrac{\prior \cdot (1 - \eqthreshold)}{(1 - \prior) \cdot \eqthreshold}$.
\end{proof}

\begin{proof}[Proof of \Mref{th:pure_GPBE}]
Fix $\eqmessagefun \in \FamMessageFunsDouble$ and a receiver's threshold pure strategy $\eqstrat^{\eqthreshold}_\receiver$ with threshold $\eqthreshold$ in the interval $\big[ \max \{ 0, \lcutoffI (\guilt) \}, \hcutoffN \big]$, so that $\eqthreshold$ is GPBE-compatible: given Bayesian posteriors on path, arbitrary posteriors off path, and first- and second-order beliefs as in Properties (4)-(5) of \Mref{def:GPBE}, Property (3) holds at every history. Hence, $(\eqmessagefun, \eqstrat^{\eqthreshold}_\receiver)$ is part of a pure GPBE if and only if $\eqmessagefun$ satisfies Property (1), i.e., if and only if $\eqmessagefun$ maximizes the probability of $\Inv$ against $\eqstrat^{\eqthreshold}_\receiver$. Given $\eqstrat^{\eqthreshold}_\receiver$, for any $\messagefun \in \FamMessageFuns$ the probability of $\Inv$ is $\sum_{\msg \in \supp \messagefun} \messagefun (\msg) \cdot \mathds{1} \{ \Bayesposterior_{\messagefun, \msg} \geq \eqthreshold \}$. We proceed case by case.

\noindent\emph{(1) Full-Investment: $\eqthreshold \leq \prior$.} The uninformative message function induces posterior $\prior \geq \eqthreshold$ after every message.  Hence, it induces investment with probability $1$, which is the maximal feasible probability since $\materialpay_\sender (\Inv) > \materialpay_\sender (\NoInv)$. Therefore, $\eqmessagefun$ is optimal if and only if it also induces investment with probability $1$, i.e., if and only if $\eqposterior_{\eqmessagefun, \msg} \geq \eqthreshold$ for every on-path $\msg$, in which case $\eqstrat^{\eqthreshold}_\receiver (\eqmessagefun, \msg) = \Inv$ for every on-path $\msg$.

\noindent\emph{(2) Persuasive Equilibria: $\prior < \eqthreshold$.} By Bayes plausibility, not all on-path posteriors can be weakly above $\eqthreshold$, and, since posteriors are nonnegative, $\prior = \sum_{\msg} \messagefun (\msg) \cdot \Bayesposterior_{\messagefun, \msg} \geq \eqthreshold \cdot \sum_{\msg} \messagefun (\msg) \cdot \mathds{1} \{ \Bayesposterior_{\messagefun, \msg} \geq \eqthreshold \}$ for every $\messagefun \in \FamMessageFuns$. Thus, no message function yields investment probability larger than $\prior / \eqthreshold \in (0,1)$. In particular, a pooling $\eqmessagefun$ (yielding $0$) is not optimal, so that in any GPBE $\eqstrat^{\eqthreshold}_\receiver (\eqmessagefun, \msgL) = \NoInv$ and $\eqstrat^{\eqthreshold}_\receiver (\eqmessagefun, \msgH) = \Inv$. Within $\FamMessageFunsDouble$, maximizing the probability of $\Inv$ is exactly \Mref{eq:sender_problem}, whose unique solution, by \Mref{lem:binding_structure_pure}, implements $\eqposterior_{\eqmessagefun, \msgL} = 0$ and $\eqposterior_{\eqmessagefun, \msgH} = \eqthreshold$ with $\eqmessagefun (\msgH) = \prior / \eqthreshold$. Conversely, this $\eqmessagefun$ attains the upper bound $\prior / \eqthreshold$ over all of $\FamMessageFuns$. Hence, it satisfies Property (1).

We have shown that $(\eqmessagefun, \eqstrat^{\eqthreshold}_\receiver)$ is part of a pure GPBE exactly in the cases (1) and (2), completing the characterization.
\end{proof}

\begin{proof}[Proof of \Mref{cor:pooling_pure_GPBE}]
Under the uninformative $\equnmessagefun \in \FamMessageFunsDouble$, the posterior equals $\prior$ after every on-path message. Since $\eqthreshold \leq \prior$, $\eqstrat^{\eqthreshold}_\receiver (\equnmessagefun, \msg) = \Inv$ for every $\msg \in \supp \equnmessagefun$, and, since $\eqthreshold \leq \prior < \hcutoffN$ by \Mref{ass:advantage_prior}, $\eqthreshold$ is GPBE-compatible. Thus, the receiver invests surely, which yields sender payoff $\materialpay_\sender (\Inv)$, which is maximal. By \Mref{th:pure_GPBE}(1), $(\equnmessagefun, \eqstrat^{\eqthreshold}_\receiver)$ is part of a pure GPBE. It remains to check that the set $\big[ \max \{ 0, \lcutoffI (\guilt) \}, \prior \big]$ of admissible thresholds is nonempty in the two cases.

\noindent\emph{(1) \Say{Yes Man} Pooling.} If $\lcutoffI (\guilt) \leq 0$, then $\AdvantageI_\receiver (\posterior) \geq - \guilt \cdot \DifferenceI_\sender$ for all $\posterior \in [0,1]$, because $\AdvantageI_\receiver (\cdot)$ is increasing and $\AdvantageI_\receiver (0) \geq \AdvantageI_\receiver \big( \lcutoffI (\guilt) \big) = - \guilt \cdot \DifferenceI_\sender$ by \Mref{rem:cutoffs}(2) (equivalently, $\AdvantageI_\receiver (0) = \DifferenceI_\receiver (\stateL) \geq - \guilt \cdot \DifferenceI_\sender$). Hence, by \Mref{eq:BR_pure_recalled}, $\Inv$ is sequentially rational at every posterior, and any $\eqthreshold \in [0, \prior]$ is admissible.

\noindent\emph{(2) High Prior Pooling.} If $\lcutoffI (\guilt) \in (0,1]$ and $\prior \geq \lcutoffI (\guilt)$, then, since $\AdvantageI_\receiver (\cdot)$ is increasing, $\AdvantageI_\receiver (\prior) \geq \AdvantageI_\receiver \big( \lcutoffI (\guilt) \big) = - \guilt \cdot \DifferenceI_\sender$, so that $\Inv$ is sequentially rational at $\prior$ by \Mref{eq:BR_pure_recalled}, and any $\eqthreshold \in [\lcutoffI (\guilt), \prior]$ is admissible.
\end{proof}

\begin{proof}[Proof of \Mref{cor:persuasive_pure_GPBE}]
Suppose that $\lcutoffI (\guilt) \in (0,1]$ and $\prior < \lcutoffI (\guilt)$, and define $\eqmessagefun$ as in the statement, i.e.,
\begin{equation*}
\eqmessagefun \Rounds{ \msgH | \stateH } = 1
\qquad \text{and} \qquad
\eqmessagefun \Rounds{ \msgH | \stateL } = \omega^* \defined \dfrac{\prior \cdot \big(1 - \lcutoffI (\guilt)\big)}{(1 - \prior) \cdot \lcutoffI (\guilt)} .
\end{equation*}
Because $\prior < \lcutoffI (\guilt) \leq 1$, we have $\omega^* \in (0,1)$. Compute the unconditional probability of $\msgH$ as in \Mref{eq:unconditional_prob},
\begin{equation*}
\eqmessagefun (\msgH) = \prior \cdot 1 + (1 - \prior) \cdot \omega^*
= \prior + (1 - \prior) \cdot \dfrac{\prior \cdot \big(1 - \lcutoffI (\guilt)\big)}{(1 - \prior) \cdot \lcutoffI (\guilt)}
= \dfrac{\prior}{\lcutoffI (\guilt)} \in (0,1) .
\end{equation*}
Now compute the posterior after $\msgH$ by \Mref{def:Bayes_posterior},
\begin{equation*}
\eqposterior_{\eqmessagefun, \msgH} = \dfrac{\prior \cdot \eqmessagefun \Rounds{ \msgH | \stateH }}{\prior \cdot \eqmessagefun \Rounds{ \msgH | \stateH } + (1 - \prior) \cdot \eqmessagefun \Rounds{ \msgH | \stateL }} = \dfrac{\prior}{\prior + (1 - \prior) \cdot \omega^*} = \lcutoffI (\guilt) .
\end{equation*}
Since $\eqmessagefun \Rounds{ \msgL | \stateH } = 0$, we have $\eqposterior_{\eqmessagefun, \msgL} = 0$.

Given posteriors $(\eqposterior_{\eqmessagefun, \msgL}, \eqposterior_{\eqmessagefun, \msgH}) = \big(0, \lcutoffI (\guilt) \big)$, consider the threshold $\eqthreshold = \lcutoffI (\guilt)$, which is GPBE-compatible because $\lcutoffI (\guilt) \in (0, \hcutoffN]$ by \Mref{rem:cutoffs}(1). Then, $\eqstrat^{\eqthreshold}_\receiver (\eqmessagefun, \msgH) = \Inv$ and $\eqstrat^{\eqthreshold}_\receiver (\eqmessagefun, \msgL) = \NoInv$ on path. Sequential rationality holds because
\begin{equation*}
\eqposterior_{\eqmessagefun, \msgH} = \lcutoffI (\guilt) \implies \AdvantageI_\receiver (\eqposterior_{\eqmessagefun, \msgH}) = \AdvantageI_\receiver \big( \lcutoffI (\guilt) \big) = - \guilt \cdot \DifferenceI_\sender ,
\end{equation*}
so that $\Inv$ is (weakly) optimal at $\msgH$ by \Mref{eq:advantage_investment}, and
\begin{equation*}
\eqposterior_{\eqmessagefun, \msgL} = 0 \implies \AdvantageI_\receiver (\eqposterior_{\eqmessagefun, \msgL}) = \AdvantageI_\receiver (0) = \DifferenceI_\receiver (\stateL) < 0 ,
\end{equation*}
so that $\NoInv$ is strictly optimal at $\msgL$. Finally, by \Mref{th:pure_GPBE}(2) with $\eqthreshold = \lcutoffI (\guilt) > \prior$, $(\eqmessagefun, \eqstrat^{\eqthreshold}_\receiver)$ is part of a pure GPBE. Since $\prior / \eqthreshold$ is decreasing in $\eqthreshold$ and every GPBE-compatible threshold satisfies $\eqthreshold \geq \lcutoffI (\guilt) > \prior$, no pure GPBE in the two-message threshold class induces $\Inv$ with higher probability. By \Mref{prop:outcome_equivalence}, every pure GPBE is outcome-equivalent to one in this class. Hence, this is the sender's best pure GPBE.
\end{proof}

\begin{proof}[Proof of \Mref{prop:sender_moderate_guilt}]
Since $\eqGPBEresp$ is posterior-measurable, the sender's objective is $\sum_{\msg \in \supp \messagefun} \messagefun (\msg) \cdot \eqGPBEresp (\posterior_{\messagefun, \msg})$ and depends on $\messagefun$ only through the induced distribution of posteriors; by the splitting construction in the proof of \Mref{prop:two_messages_mixed}, any two-point distribution of posteriors with mean $\prior$ can be implemented by some $\messagefun \in \FamMessageFunsDouble$. Under moderate guilt, $\lcutoffI (\guilt) \in (0, \hcutoffN)$.

We first show that if $\prior \geq \lcutoffI (\guilt)$, then investment with probability $1$ is achievable. Choose posteriors $1$ and $\lcutoffI (\guilt)$ with weight $w$ on $1$ so that the mean equals $\prior$, i.e.,
\begin{equation*}
\prior = w \cdot 1 + (1 - w) \cdot \lcutoffI (\guilt)
\quad \Longleftrightarrow \quad
w = \dfrac{\prior - \lcutoffI (\guilt)}{1 - \lcutoffI (\guilt)} \in [0,1] .
\end{equation*}
Since $\lcutoffI (\guilt) \leq \hcutoffN < 1$, \Mref{eq:selected_response} implies $\eqGPBEresp (1) = 1$ and $\eqGPBEresp \big( \lcutoffI (\guilt) \big) = - \AdvantageI_\receiver \big( \lcutoffI (\guilt) \big) / (\guilt \cdot \DifferenceI_\sender) = 1$, by \Mref{rem:cutoffs}(2). Hence, the probability of $\Inv$ is $1$. This is the maximal possible value because $\eqGPBEresp (\cdot) \leq 1$. Therefore, the sender attains investment probability $1$ and payoff $\materialpay_\sender (\Inv)$.

Next, we show that if $\prior < \lcutoffI (\guilt)$, then the optimal message function induces posteriors $\{0, \lcutoffI (\guilt)\}$. First, note that under the selected response, $\eqGPBEresp (\posterior) = 0$ for all $\posterior < \lcutoffI (\guilt)$ and $\eqGPBEresp (\cdot) \leq 1$. Therefore, for every $\messagefun \in \FamMessageFuns$, by Bayes plausibility and since posteriors are nonnegative,
\begin{equation*}
\sum_{\msg \in \supp \messagefun} \messagefun (\msg) \cdot \eqGPBEresp (\posterior_{\messagefun, \msg})
\leq \sum_{\msg \in \supp \messagefun} \messagefun (\msg) \cdot \mathds{1} \{ \posterior_{\messagefun, \msg} \geq \lcutoffI (\guilt) \}
\leq \dfrac{1}{\lcutoffI (\guilt)} \sum_{\msg \in \supp \messagefun} \messagefun (\msg) \cdot \posterior_{\messagefun, \msg}
= \dfrac{\prior}{\lcutoffI (\guilt)} .
\end{equation*}
Thus, to maximize the sender's objective, the sender should (i) place all mass above $\lcutoffI (\guilt)$ at the \emph{lowest} posterior that still yields $\eqGPBEresp = 1$, namely $\lcutoffI (\guilt)$; and (ii) place all remaining mass at the \emph{lowest} posterior (to satisfy the mean), namely $0$. Formally, take $\eqposterior_{\eqmessagefun, \msgH} = \lcutoffI (\guilt)$ and $\eqposterior_{\eqmessagefun, \msgL} = 0$. Bayes plausibility pins down
\begin{equation*}
\prior = \eqmessagefun (\msgH) \cdot \lcutoffI (\guilt) + \big( 1 - \eqmessagefun (\msgH) \big) \cdot 0
\quad \Longleftrightarrow \quad
\eqmessagefun (\msgH) = \dfrac{\prior}{\lcutoffI (\guilt)} \in (0,1) .
\end{equation*}
Then,
\begin{equation*}
\sum_{\msg \in \supp \eqmessagefun} \eqmessagefun (\msg) \cdot \eqGPBEresp (\eqposterior_{\eqmessagefun, \msg})
= \eqmessagefun (\msgH) \cdot \eqGPBEresp \big( \lcutoffI (\guilt) \big) + \big( 1 - \eqmessagefun (\msgH) \big) \cdot \eqGPBEresp (0)
= \dfrac{\prior}{\lcutoffI (\guilt)} ,
\end{equation*}
which attains the upper bound, proving optimality.
\end{proof}

\begin{proof}[Proof of \Mref{prop:sender_opt_high_guilt}]
Under high guilt, $\lcutoffI (\guilt) \leq 0$, so that, by \Mref{eq:selected_response}, $\eqGPBEresp (\posterior) = 1$ for every $\posterior \geq \hcutoffN$ and
\begin{equation*}
\eqGPBEresp (\posterior) = - \dfrac{\AdvantageI_\receiver (\posterior)}{\guilt \cdot \DifferenceI_\sender} = \xi \cdot (\hcutoffN - \posterior)
\quad \text{for all } \posterior \in [0, \hcutoffN) ,
\qquad \text{where} \qquad
\xi \defined \dfrac{\DifferenceI_\receiver (\stateH) - \DifferenceI_\receiver (\stateL)}{\guilt \cdot \DifferenceI_\sender} > 0 ,
\end{equation*}
because $\AdvantageI_\receiver (\posterior) = \big( \DifferenceI_\receiver (\stateH) - \DifferenceI_\receiver (\stateL) \big) \cdot (\posterior - \hcutoffN)$. In particular, $\eqGPBEresp (0) = \xi \cdot \hcutoffN = - \DifferenceI_\receiver (\stateL) / (\guilt \cdot \DifferenceI_\sender) \in (0,1]$, where the upper bound follows from $\guilt \geq - \DifferenceI_\receiver (\stateL) / \DifferenceI_\sender$.

By the proof of \Mref{prop:two_messages_mixed} (\Mref{eq:proof_two_messages_weakly_better}), since $\eqGPBEresp$ is posterior-measurable, it suffices to consider message functions in $\FamMessageFunsDouble$, i.e., two posteriors $\posteriorL \leq \prior \leq \posteriorH$ with weight $\messagefun (\msgH)$ on $\posteriorH$ (the uninformative case being $\posteriorL = \posteriorH = \prior$).

\noindent\emph{Case $\posteriorH < \hcutoffN$.} Both posteriors lie in $[0, \hcutoffN)$, where $\eqGPBEresp$ is affine. Hence, by Bayes plausibility, the objective equals $\eqGPBEresp (\prior) = \xi \cdot (\hcutoffN - \prior) < \eqGPBEresp (0)$, which is strictly below the value obtained below.

\noindent\emph{Case $\posteriorH \geq \hcutoffN$.} Since $\eqGPBEresp (\posterior) = 1$ for any $\posterior \geq \hcutoffN$ and $\eqGPBEresp (\posteriorL) \leq 1$, for fixed $\posteriorL$ the sender prefers to set $\posteriorH$ as small as possible while still ensuring $\eqGPBEresp (\posteriorH) = 1$, i.e., to choose $\posteriorH = \hcutoffN$, because this maximizes the weight $\messagefun (\msgH) = (\prior - \posteriorL)/(\posteriorH - \posteriorL)$. Thus, it suffices to optimize over $\posteriorL \in [0, \prior]$ with $\posteriorH = \hcutoffN$. With $\posteriorH = \hcutoffN$, Bayes plausibility gives $\messagefun (\msgH) = (\prior - \posteriorL)/(\hcutoffN - \posteriorL)$, and the objective is
\begin{equation*}
\mathcal{J} (\posteriorL) \defined
\dfrac{\prior - \posteriorL}{\hcutoffN - \posteriorL} \cdot 1 + \Rounds{ 1 - \dfrac{\prior - \posteriorL}{\hcutoffN - \posteriorL} } \cdot \eqGPBEresp (\posteriorL) .
\end{equation*}

\begin{claim}
\label{claim:proof_send_objective}
$\mathcal{J}$ is strictly decreasing on $[0, \prior]$, and thus maximized at $\posteriorL = 0$.
\end{claim}

\begin{proofclaim}
Recall that $\posteriorH = \hcutoffN$ and $\posteriorL \in [0, \prior]$, where $\prior < \posteriorH$. Substituting the affine formula $\eqGPBEresp (\posteriorL) = \xi \cdot (\hcutoffN - \posteriorL)$,
\begin{equation*}
\mathcal{J} (\posteriorL) = \dfrac{(\prior - \posteriorL) + (\posteriorH - \prior) \cdot \xi \cdot (\hcutoffN - \posteriorL)}{\posteriorH - \posteriorL} .
\end{equation*}
Define the numerator and denominator
\begin{equation*}
\mathcal{N} (\posteriorL) \defined (\prior - \posteriorL) + (\posteriorH - \prior) \cdot \xi \cdot (\hcutoffN - \posteriorL) ,
\qquad
\mathcal{D} (\posteriorL) \defined \posteriorH - \posteriorL ,
\end{equation*}
so that $\mathcal{J} = \mathcal{N} / \mathcal{D}$, with $\mathcal{N}' (\posteriorL) = -1 - (\posteriorH - \prior) \cdot \xi$ and $\mathcal{D}' (\posteriorL) = -1$. By the quotient rule,
\begin{equation*}
\mathcal{J}' (\posteriorL) = \dfrac{\mathcal{N}' (\posteriorL) \cdot \mathcal{D} (\posteriorL) + \mathcal{N} (\posteriorL)}{(\posteriorH - \posteriorL)^2} ,
\end{equation*}
and the numerator simplifies as follows,
\begin{align*}
\mathcal{N}' (\posteriorL) \cdot \mathcal{D} (\posteriorL) + \mathcal{N} (\posteriorL)
& = \big[ -1 - (\posteriorH - \prior) \cdot \xi \big] \cdot (\posteriorH - \posteriorL) \\
& \qquad + (\prior - \posteriorL) + (\posteriorH - \prior) \cdot \xi \cdot (\hcutoffN - \posteriorL) \\
& = (\prior - \posteriorH) + (\posteriorH - \prior) \cdot \xi \cdot (\hcutoffN - \posteriorH) \\
& = (\prior - \posteriorH) \cdot \big[ 1 + \xi \cdot (\posteriorH - \hcutoffN) \big] .
\end{align*}
Since $\prior < \posteriorH$ and $\posteriorH = \hcutoffN$, this equals $\prior - \hcutoffN < 0$. Therefore, $\mathcal{J}' (\posteriorL) < 0$ for all $\posteriorL \in [0, \prior]$, and $\mathcal{J}$ is maximized at $\posteriorL = 0$.
\end{proofclaim}

Therefore, $\eqposterior_{\eqmessagefun, \msgL} = 0$ and $\eqposterior_{\eqmessagefun, \msgH} = \hcutoffN$, and Bayes plausibility implies $\eqmessagefun (\msgH) = \prior / \hcutoffN$, with value $\mathcal{J} (0) = \prior / \hcutoffN + (1 - \prior / \hcutoffN) \cdot \eqGPBEresp (0) \geq \eqGPBEresp (0)$, which strictly exceeds the value of the case $\posteriorH < \hcutoffN$. The stated values of $\eqGPBEresp (0)$, $\eqGPBEresp (\hcutoffN)$ and $\eqGPBEresp (\posterior)$ for $\posterior > \hcutoffN$ follow from \Mref{eq:selected_response}.
\end{proof}

\begin{proof}[Proof of \Mref{prop:Vs_gamma}]
Part (1) follows from \Mref{prop:sender_moderate_guilt} and \Mref{eq:rho_star_moderate}, by substituting $\lcutoffI (\guilt) = \big( - \DifferenceI_\receiver (\stateL) - \guilt \cdot \DifferenceI_\sender \big) / \big( \DifferenceI_\receiver (\stateH) - \DifferenceI_\receiver (\stateL) \big)$ and differentiating,
\begin{equation*}
\dfrac{\diff}{\diff \guilt} \Rounds{ \dfrac{\prior \cdot \big( \DifferenceI_\receiver (\stateH) - \DifferenceI_\receiver (\stateL) \big)}{- \DifferenceI_\receiver (\stateL) - \guilt \cdot \DifferenceI_\sender} }
= \dfrac{\prior \cdot \big( \DifferenceI_\receiver (\stateH) - \DifferenceI_\receiver (\stateL) \big) \cdot \DifferenceI_\sender}{\big( - \DifferenceI_\receiver (\stateL) - \guilt \cdot \DifferenceI_\sender \big)^2} > 0 .
\end{equation*}

Part (2) follows from \Mref{prop:sender_opt_high_guilt}. We have
\begin{equation*}
\sum_{\msg \in \supp \eqmessagefun} \eqmessagefun (\msg) \cdot \eqGPBEresp \Rounds{\eqposterior_{\eqmessagefun,\msg}} = \dfrac{\prior}{\hcutoffN} \cdot 1 + \Rounds{ 1 - \dfrac{\prior}{\hcutoffN} } \cdot \eqGPBEresp (0)
\end{equation*}
and $\eqGPBEresp (0) = - \DifferenceI_\receiver (\stateL) / (\guilt \cdot \DifferenceI_\sender)$. Substituting yields \Mref{eq:Vs_high_gamma}, and, in the interior of the high-guilt region, differentiating gives
\begin{equation*}
\dfrac{\diff}{\diff \guilt} \sum_{\msg \in \supp \eqmessagefun} \eqmessagefun (\msg) \cdot \eqGPBEresp \Rounds{\eqposterior_{\eqmessagefun,\msg}}
= \Rounds{ 1 - \dfrac{\prior}{\hcutoffN} } \cdot \dfrac{\DifferenceI_\receiver (\stateL)}{\guilt^2 \cdot \DifferenceI_\sender} < 0 ,
\end{equation*}
because $\DifferenceI_\receiver (\stateL) < 0$ and $\prior < \hcutoffN$ implies $1 - \prior / \hcutoffN > 0$. Multiplying by $\DifferenceI_\sender > 0$ as in \Mref{eq:sender_payoff_selected}, the same signs hold for the sender's equilibrium expected payoff.

Part (3): This follows from \Mref{prop:sender_moderate_guilt}(1). Indeed, if $\guilt < - \DifferenceI_\receiver (\stateL) / \DifferenceI_\sender$ and $\prior \geq \lcutoffI (\guilt)$, the sender induces investment with probability $1$, so that the sender's equilibrium expected payoff is $\materialpay_\sender (\Inv)$, which does not depend on $\guilt$.

At $\lcutoffI(\guilt)=\prior$ and at $\lcutoffI(\guilt)=0$, the adjacent payoff formulas agree. At the first threshold the left derivative is positive and the right derivative is zero. At the second the left derivative is zero and the right derivative is negative.
\end{proof}

\begin{proof}[Proof of \Mref{lem:response_correspondence}]
Fix a posterior $\posterior$ and let $\mstrat_\receiver (\Inv) \in [0,1]$ denote the receiver's probability of $\Inv$ at a history inducing $\posterior$. By Properties (4)-(5) of \Mref{def:GPBE}, $\Benchmark_\receiver = \materialpay_\sender (\NoInv) + \mstrat_\receiver (\Inv) \cdot \DifferenceI_\sender$, so that, by \Mref{eq:receiver_utility_function_NoInv}, choosing $\NoInv$ generates guilt cost $\guilt \cdot \mstrat_\receiver (\Inv) \cdot \DifferenceI_\sender$, while choosing $\Inv$ generates no guilt. Hence, the receiver's expected utility difference between $\Inv$ and $\NoInv$ is $\ExpdifferenceI_\receiver (\posterior, \mstrat_\receiver (\Inv)) = \AdvantageI_\receiver (\posterior) + \guilt \cdot \mstrat_\receiver (\Inv) \cdot \DifferenceI_\sender$, as in \Mref{eq:EU_difference_receiver}.

First, consider the pure non-investment response $\mstrat_\receiver (\Inv) = 0$. Then $\Benchmark_\receiver = \materialpay_\sender (\NoInv)$, so choosing $\NoInv$ generates no guilt. Thus, $\NoInv$ is optimal if and only if the receiver's material gain from choosing $\Inv$ is weakly negative, i.e., $\AdvantageI_\receiver (\posterior) \leq 0$. Hence, $0 \in \GPBEresp (\posterior)$ if and only if $\AdvantageI_\receiver (\posterior) \leq 0$.

Now consider the pure investment response $\mstrat_\receiver (\Inv) = 1$. Then $\Benchmark_\receiver = \materialpay_\sender (\Inv)$. Choosing $\Inv$ generates no guilt, while choosing $\NoInv$ generates guilt cost $\guilt \cdot \DifferenceI_\sender$. Therefore, $\Inv$ is optimal if and only if $\AdvantageI_\receiver (\posterior) + \guilt \cdot \DifferenceI_\sender \geq 0$, i.e., if and only if $\AdvantageI_\receiver (\posterior) \geq - \guilt \cdot \DifferenceI_\sender$. Hence, $1 \in \GPBEresp (\posterior)$ if and only if $\AdvantageI_\receiver (\posterior) \geq - \guilt \cdot \DifferenceI_\sender$.

Finally, consider an interior mixed response $\mstrat_\receiver (\Inv) \in (0,1)$. In an interior mixed equilibrium the receiver must be indifferent between $\Inv$ and $\NoInv$. Therefore, $\AdvantageI_\receiver (\posterior) + \guilt \cdot \mstrat_\receiver (\Inv) \cdot \DifferenceI_\sender = 0$. Solving gives $\mstrat_\receiver (\Inv) = - \AdvantageI_\receiver (\posterior) / (\guilt \cdot \DifferenceI_\sender)$. This value lies in $(0,1)$ if and only if $- \guilt \cdot \DifferenceI_\sender < \AdvantageI_\receiver (\posterior) < 0$.

Combining the three cases gives the stated correspondence. Since $\AdvantageI_\receiver (\cdot)$ is strictly increasing, the inequalities $- \guilt \cdot \DifferenceI_\sender \leq \AdvantageI_\receiver (\posterior) \leq 0$ are equivalent to $\lcutoffI (\guilt) \leq \posterior \leq \hcutoffN$, by \Mref{rem:cutoffs}(2).
\end{proof}

\begin{proof}[Proof of \Mref{prop:response_envelopes}]
The expressions for $\lowerenvelope$ and $\upperenvelope$ follow directly from \Mref{lem:response_correspondence}. If $\AdvantageI_\receiver (\posterior) < - \guilt \cdot \DifferenceI_\sender$, then $\GPBEresp (\posterior) = \{0\}$, so both the lower and upper envelopes equal $0$. If $- \guilt \cdot \DifferenceI_\sender \leq \AdvantageI_\receiver (\posterior) \leq 0$, then both $0$ and $1$ are equilibrium responses, so the lower envelope equals $0$ and the upper envelope equals $1$. If $\AdvantageI_\receiver (\posterior) > 0$, then $\GPBEresp (\posterior) = \{1\}$, so both envelopes equal $1$.

Using the strict monotonicity of $\AdvantageI_\receiver (\cdot)$, the condition $\AdvantageI_\receiver (\posterior) \leq 0$ is equivalent to $\posterior \leq \hcutoffN$, and the condition $\AdvantageI_\receiver (\posterior) \geq - \guilt \cdot \DifferenceI_\sender$ is equivalent to $\posterior \geq \lcutoffI (\guilt)$. This gives the posterior-cutoff representation.

Finally, if $\posterior < \max \{ 0, \lcutoffI (\guilt) \}$, then all three functions are equal to $0$ by \Mref{eq:selected_response}. If $\posterior \geq \hcutoffN$, then $\eqGPBEresp (\posterior) = 1 = \upperenvelope (\posterior)$, while $\lowerenvelope (\posterior) \in \{0,1\}$. If $\posterior \in \big[ \max \{ 0, \lcutoffI (\guilt) \}, \hcutoffN \big)$, then
\begin{equation*}
\eqGPBEresp (\posterior) = - \dfrac{\AdvantageI_\receiver (\posterior)}{\guilt \cdot \DifferenceI_\sender} \in (0,1] ,
\end{equation*}
while $\lowerenvelope (\posterior) = 0$ and $\upperenvelope (\posterior) = 1$. Hence, $\lowerenvelope (\posterior) \leq \eqGPBEresp (\posterior) \leq \upperenvelope (\posterior)$ in all cases.
\end{proof}

\begin{proof}[Proof of \Mref{lem:sender_worst_receiver_best}]
Let $U_\NoInv (\posterior) \defined \EV^{\posterior} \Squares{ \materialpay_\receiver (\NoInv, \state) }$ denote the receiver's material expected payoff from choosing $\NoInv$ at posterior $\posterior$. If the receiver plays the pure non-investment equilibrium, then $\mstrat_\receiver (\Inv) = 0$. The sender's payoff is $\materialpay_\sender (\NoInv)$, and the receiver's payoff is $U_\NoInv (\posterior)$, since the guilt term vanishes. If the receiver plays the pure investment equilibrium, then $\mstrat_\receiver (\Inv) = 1$. The sender's payoff is $\materialpay_\sender (\Inv)$, and the receiver's payoff is $U_\NoInv (\posterior) + \AdvantageI_\receiver (\posterior)$.

If the receiver plays an interior mixed equilibrium, then $\mstrat_\receiver (\Inv) = - \AdvantageI_\receiver (\posterior) / (\guilt \cdot \DifferenceI_\sender)$. By the indifference condition, $\AdvantageI_\receiver (\posterior) + \guilt \cdot \mstrat_\receiver (\Inv) \cdot \DifferenceI_\sender = 0$. Thus, the receiver is indifferent between $\Inv$ and $\NoInv$ given the equilibrium benchmark. His continuation payoff is equal to the payoff from choosing $\Inv$, namely $U_\NoInv (\posterior) + \AdvantageI_\receiver (\posterior)$.

When the continuation equilibrium is unique, the statement is immediate. Consider the overlap region, where multiple continuation equilibria exist. For $\posterior < \hcutoffN$, we have $\AdvantageI_\receiver (\posterior) < 0$, so $U_\NoInv (\posterior) > U_\NoInv (\posterior) + \AdvantageI_\receiver (\posterior)$. Hence, the receiver strictly prefers the pure non-investment equilibrium, $\mstrat_\receiver (\Inv) = 0$, which is also the sender-worst equilibrium. At $\posterior = \hcutoffN$, we have $\AdvantageI_\receiver (\hcutoffN) = 0$, so the receiver is indifferent across the sender-worst and sender-best continuation equilibria. Therefore, the sender-worst continuation selection is receiver-best, weakly at the boundary and strictly below it.
\end{proof}

\begin{proof}[Proof of \Mref{prop:envelope_values}]
We first characterize the lower envelope value. By \Mref{prop:response_envelopes}, under the lower envelope, investment occurs only after posteriors $\posterior$ such that $\posterior > \hcutoffN$. Fix $\messagefun \in \FamMessageFuns$ and let $\eaInv$ be the ex ante investment probability under the lower envelope, i.e., the probability assigned to such posteriors. Since $\messagefun$ induces finitely many posteriors, there is $\varep > 0$ such that investment is induced only at posteriors at least $\hcutoffN + \varep$, so that Bayes plausibility gives $\prior = \sum_{\msg} \messagefun (\msg) \cdot \posterior_{\messagefun, \msg} \geq \eaInv \cdot (\hcutoffN + \varep)$. Thus,
\begin{equation*}
\eaInv \leq \dfrac{\prior}{\hcutoffN + \varep} < \dfrac{\prior}{\hcutoffN} .
\end{equation*}
Conversely, for every $\varep \in (0, 1 - \hcutoffN]$, the sender can induce two posteriors, i.e., $\hcutoffN + \varep$ and $0$, with probability $\prior / (\hcutoffN + \varep)$ on the high posterior. Bayes plausibility holds because
\begin{equation*}
\prior = \dfrac{\prior}{\hcutoffN + \varep} \cdot (\hcutoffN + \varep) + \Rounds{ 1 - \dfrac{\prior}{\hcutoffN + \varep} } \cdot 0 .
\end{equation*}
Under the lower envelope, investment occurs after $\hcutoffN + \varep$ and not after $0$. Hence, the investment probability is $\prior / (\hcutoffN + \varep)$. Letting $\varep \downarrow 0$ gives the supremum $\minenvelopevalue = \prior / \hcutoffN$ (which, by the strict inequality above, is not attained).

We now characterize the upper envelope value. By \Mref{prop:response_envelopes}, under the upper envelope, investment occurs if and only if $\posterior \geq \lcutoffI (\guilt)$. If $\prior \geq \lcutoffI (\guilt)$, the sender can choose an uninformative message function. The posterior is always $\prior$, and investment occurs with probability $1$. Hence, $\maxenvelopevalue = 1$.

Suppose instead that $\prior < \lcutoffI (\guilt)$, so that $\lcutoffI (\guilt) > 0$. Let $\eaInv$ be the ex ante investment probability under the upper envelope, i.e., the probability assigned to posteriors at least $\lcutoffI (\guilt)$. Since all posteriors are nonnegative, Bayes plausibility implies $\prior \geq \eaInv \cdot \lcutoffI (\guilt)$. Thus, $\eaInv \leq \prior / \lcutoffI (\guilt)$. This upper bound is attained by the message function in $\FamMessageFunsDouble$ that induces posterior $\lcutoffI (\guilt)$ with probability $\prior / \lcutoffI (\guilt)$ and posterior $0$ with the remaining probability. Bayes plausibility holds because
\begin{equation*}
\prior = \dfrac{\prior}{\lcutoffI (\guilt)} \cdot \lcutoffI (\guilt) + \Rounds{ 1 - \dfrac{\prior}{\lcutoffI (\guilt)} } \cdot 0 .
\end{equation*}
Under the upper envelope, investment occurs after $\lcutoffI (\guilt)$ and not after $0$. Thus, $\maxenvelopevalue = \prior / \lcutoffI (\guilt)$.
\end{proof}

\begin{proof}[Proof of \Mref{cor:envelope_values}]
Since $\guilt > 0$, \Mref{rem:cutoffs}(1) gives $\lcutoffI (\guilt) < \hcutoffN$. If $\prior < \lcutoffI (\guilt)$, then, by \Mref{prop:envelope_values},
\begin{equation*}
\maxenvelopevalue = \dfrac{\prior}{\lcutoffI (\guilt)} > \dfrac{\prior}{\hcutoffN} = \minenvelopevalue .
\end{equation*}
If instead $\lcutoffI (\guilt) \leq \prior < \hcutoffN$, then
\begin{equation*}
\maxenvelopevalue = 1 > \dfrac{\prior}{\hcutoffN} = \minenvelopevalue .
\end{equation*}
Therefore, $\minenvelopevalue < \maxenvelopevalue$ whenever $\prior < \hcutoffN$.
\end{proof}

\hypertarget{proof-receiver-welfare}{}
\begin{proof}[Receiver welfare in \Sref{subsec:equilibrium-response_envelopes}]
Let $\eqeaInv$ be the equilibrium probability of investment and let $M_\NoInv$ be the receiver's expected material payoff from always choosing $\NoInv$. This is his payoff in the benchmark of \Mref{lem:Kamenica_Gentzkow_2011}, since he invests only at $\hcutoffN$, where he is materially indifferent. The sender can induce a posterior just above $\hcutoffN$ with probability arbitrarily close to $\prior/\hcutoffN$. Investment there is strictly optimal in every continuation. Hence $\eqeaInv\geq\prior/\hcutoffN$, and \Mref{prop:envelope_values} gives $\eqeaInv\leq\maxenvelopevalue$.

The probability of investing in $\stateH$ is at most $\prior$. Since investment has a larger material gain in $\stateH$ than in $\stateL$, and guilt weakly lowers utility, the receiver's ex ante expected utility is at most
\[
M_\NoInv+\prior\,\DifferenceI_\receiver(\stateH)+(\eqeaInv-\prior)\DifferenceI_\receiver(\stateL)
= M_\NoInv+(\eqeaInv-\prior/\hcutoffN)\DifferenceI_\receiver(\stateL).
\]
The equality follows from the definition of $\hcutoffN$. Since $\DifferenceI_\receiver(\stateL)<0$, the bound is strictly below $M_\NoInv$ whenever $\eqeaInv>\prior/\hcutoffN$. For $\eqeaInv<1$, the threshold $\eqthreshold=\prior/\eqeaInv$ in \Mref{th:pure_GPBE} attains the bound because the receiver invests in every high state and incurs no guilt. For $\eqeaInv=1$, the pooling equilibrium in \Mref{cor:pooling_pure_GPBE} attains it.
\end{proof}

\subsection{%
\texorpdfstring{Proofs of \Sref{sec:extensions}}%
{Proofs of Section 7}%
}
\label{app:extensions}

\begin{proof}[Proof of \Mref{prop:self_persuasion}]
Fix any joint message function $\messagefun \in [\ProbMeas ( \Messages_\sender \times \Messages_\receiver )]^{\States}$ and any equilibrium of the corresponding game. Let $\eaInv$, as defined in \Sref{subsec:persuasion_self-persuasion}, be the induced equilibrium probability of investment. Consider any receiver message $\msg_\receiver$ after which investment occurs with positive probability, so that $\eqmstrat_\receiver \Rounds{ \Inv | \messagefun, \msg_\receiver } > 0$. Sequential rationality requires $\Inv$ to be weakly optimal at $\msg_\receiver$, and therefore
\begin{equation*}
\AdvantageI_\receiver (\posterior_{\messagefun, \msg_\receiver}) + \guilt \cdot \DifferenceI_\sender \cdot \EV^{\eqIIbeliefr (\messagefun, \msg_\receiver)} [\Ibeliefs (\Inv)] \geq 0 .
\end{equation*}
Since $\EV^{\eqIIbeliefr (\messagefun, \msg_\receiver)} [\Ibeliefs (\Inv)]$ is an expectation of probabilities, it is at most $1$. Hence, $\AdvantageI_\receiver (\posterior_{\messagefun, \msg_\receiver}) + \guilt \cdot \DifferenceI_\sender \geq 0$. By \Mref{rem:cutoffs}(2) and the strict monotonicity of $\AdvantageI_\receiver (\cdot)$, this implies $\posterior_{\messagefun, \msg_\receiver} \geq \lcutoffI (\guilt)$. Thus, in any equilibrium of any joint message function, investment can occur only after receiver messages whose posterior is at least $\lcutoffI (\guilt)$. It follows that $\eaInv \leq \sum_{\msg_\receiver} \messagefun (\msg_\receiver) \cdot \mathds{1} \{ \posterior_{\messagefun, \msg_\receiver} \geq \lcutoffI (\guilt) \}$, which, as in the proof of \Mref{prop:envelope_values}, is bounded above by the upper envelope value. Hence, $\eaInv \leq \maxenvelopevalue$.

It remains to show that this bound is attainable. If $\prior \geq \lcutoffI (\guilt)$, take an uninformative message function and let the receiver invest with probability $1$. Then the sender expects investment with probability $1$ after every private message, so that $\EV^{\eqIIbeliefr (\messagefun, \msg_\receiver)} [\Ibeliefs (\Inv)] = 1$. Since the posterior is $\prior$ and $\prior \geq \lcutoffI (\guilt)$, investment is sequentially rational.

Now suppose $\prior < \lcutoffI (\guilt)$. Let the receiver's message space contain $\{ \msgL, \msgH \}$ and choose a joint message function whose receiver marginal induces posteriors $\posterior_{\messagefun, \msgH} = \lcutoffI (\guilt)$ and $\posterior_{\messagefun, \msgL} = 0$, with probabilities
\begin{equation*}
\messagefun (\msgH) = \dfrac{\prior}{\lcutoffI (\guilt)} ,
\qquad
\messagefun (\msgL) = 1 - \dfrac{\prior}{\lcutoffI (\guilt)} .
\end{equation*}
Bayes plausibility holds by construction. Let the receiver invest after $\msgH$ and not invest after $\msgL$.

Let the sender's message space contain $\{ \msg^{H}_{\sender}, \msg^{L}_{\sender} \}$ and make the sender's message perfectly correlated with the receiver's message, i.e., $\messagefun \Rounds{ \msg^{H}_{\sender} | \msgH } = \messagefun \Rounds{ \msg^{L}_{\sender} | \msgL } = 1$. Then, after $\msgH$, the receiver knows that the sender observed $\msg^{H}_{\sender}$ and expects investment with probability $1$, so $\EV^{\eqIIbeliefr (\messagefun, \msgH)} [\Ibeliefs (\Inv)] = 1$. Therefore,
\begin{equation*}
\AdvantageI_\receiver (\posterior_{\messagefun, \msgH}) + \guilt \cdot \DifferenceI_\sender \cdot 1 = \AdvantageI_\receiver \big( \lcutoffI (\guilt) \big) + \guilt \cdot \DifferenceI_\sender = 0 ,
\end{equation*}
and investment is sequentially rational after $\msgH$.

Similarly, after $\msgL$, the receiver knows that the sender observed $\msg^{L}_{\sender}$ and expects investment with probability zero, so $\EV^{\eqIIbeliefr (\messagefun, \msgL)} [\Ibeliefs (\Inv)] = 0$. Therefore,
\begin{equation*}
\AdvantageI_\receiver (\posterior_{\messagefun, \msgL}) + \guilt \cdot \DifferenceI_\sender \cdot 0 = \AdvantageI_\receiver (0) = \DifferenceI_\receiver (\stateL) < 0 ,
\end{equation*}
and non-investment is strictly optimal after $\msgL$. The induced probability of investment is $\messagefun (\msgH) = \prior / \lcutoffI (\guilt)$, which attains the upper bound. 

To complete the assessment, consider any other joint message function. Start with non-investment at every receiver message of positive probability. Given any pure action profile, use Bayes' rule to compute the sender's expected investment at each of her messages, and then take its conditional expectation at each receiver message. Both operations preserve the ordering of action profiles. Let each receiver type invest exactly when investment is strictly better at the resulting expectation. This best-response map is increasing. Iterating it from non-investment gives a nondecreasing sequence of pure profiles and therefore a fixed point after finitely many steps. Use this continuation after the alternative message function, with beliefs specified at zero-probability messages and an optimal action there. Since the upper bound applies to every such continuation, no alternative can improve the sender's payoff.
\end{proof}

\phantomsection\addcontentsline{toc}{section}{References}
\hypersetup{linkcolor=green!50!black}


\begin{thebibliography}{200}
\providecommand{\natexlab}[1]{#1}
\expandafter\ifx\csname urlstyle\endcsname\relax
  \providecommand{\doi}[1]{doi:\discretionary{}{}{}#1}\else
  \providecommand{\doi}{doi:\discretionary{}{}{}\begingroup
  \urlstyle{rm}\Url}\fi

\setlength{\itemsep}{\baselineskip}

\bibitem[{Alonso \& C\^amara(2016)}]{Alonso_Camara_2016}
\textsc{Alonso, R., C\^amara, O.} (2016).
\newblock Persuading Voters.
\newblock \emph{American Economic Review}, \textbf{106}, 3590--3605.

\bibitem[{Bardhi \& Guo(2018)}]{Bardhi_Guo_2018}
\textsc{Bardhi, A., Guo, Y.} (2018).
\newblock Modes of Persuasion toward Unanimous Consent.
\newblock \emph{Theoretical Economics}, \textbf{13}, 1111--1149.

\bibitem[{Battigalli \& Dufwenberg(2007)}]{Battigalli_Dufwenberg_2007}
\textsc{Battigalli, P., Dufwenberg, M.} (2007).
\newblock Guilt in Games.
\newblock \emph{American Economic Review}, \textbf{97}, 170--176.

\bibitem[{Battigalli \& Dufwenberg(2009)}]{Battigalli_Dufwenberg_2009}
--{}---{}--- (2009).
\newblock Dynamic Psychological Games.
\newblock \emph{Journal of Economic Theory}, \textbf{144}, 1--35.

\bibitem[{Battigalli \& Dufwenberg(2022)}]{Battigalli_Dufwenberg_2022}
--{}---{}--- (2022).
\newblock Belief-Dependent Motivations and Psychological Game Theory.
\newblock \emph{Journal of Economic Literature}, \textbf{60}, 833--882.

\bibitem[{Battigalli et al.(2013)}]{Battigalli_et_al_2013}
\textsc{Battigalli, P., Charness, G., Dufwenberg, M.} (2013).
\newblock Deception: The Role of Guilt.
\newblock \emph{Journal of Economic Behavior \& Organization}, \textbf{93}, 227--232.

\bibitem[{Battigalli et al.(2019)}]{Battigalli_et_al_2019}
\textsc{Battigalli, P., Corrao, R., Dufwenberg, M.} (2019).
\newblock Incorporating Belief-Dependent Motivation in Games.
\newblock \emph{Journal of Economic Behavior \& Organization}, \textbf{167}, 185--218.

\bibitem[{Baumeister et al.(1994)}]{Baumeister_et_al_1994}
\textsc{Baumeister, R. F., Stillwell, A. M., Heatherton, T. F.} (1994).
\newblock Guilt: An Interpersonal Approach.
\newblock \emph{Psychological Bulletin}, \textbf{115}, 243--267.

\bibitem[{Bergemann \& Morris(2016{\natexlab{a}})}]{Bergemann_Morris_2016a}
\textsc{Bergemann, D., Morris, S.} (2016{\natexlab{a}}).
\newblock Bayes Correlated Equilibrium and the Comparison of Information Structures in Games.
\newblock \emph{Theoretical Economics}, \textbf{11}, 487--522.

\bibitem[{Bergemann \& Morris(2016{\natexlab{b}})}]{Bergemann_Morris_2016b}
--{}---{}--- (2016{\natexlab{b}}).
\newblock Information Design, Bayesian Persuasion, and Bayes Correlated Equilibrium.
\newblock \emph{American Economic Review}, \textbf{106}, 586--591.

\bibitem[{Bergemann \& Morris(2019)}]{Bergemann_Morris_2019}
--{}---{}--- (2019).
\newblock Information Design: A Unified Perspective.
\newblock \emph{Journal of Economic Literature}, \textbf{57}, 44--95.

\bibitem[{Blackwell(1953)}]{Blackwell_1953}
\textsc{Blackwell, D.} (1953).
\newblock Equivalent Comparisons of Experiments.
\newblock \emph{The Annals of Mathematical Statistics}, \textbf{24}, 265--272.

\bibitem[{Charness \& Dufwenberg(2006)}]{Charness_Dufwenberg_2006}
\textsc{Charness, G., Dufwenberg, M.} (2006).
\newblock Promises and Partnership.
\newblock \emph{Econometrica}, \textbf{74}, 1579--1601.

\bibitem[{Crawford \& Sobel(1982)}]{Crawford_Sobel_1982}
\textsc{Crawford, V. P., Sobel, J.} (1982).
\newblock Strategic Information Transmission.
\newblock \emph{Econometrica}, \textbf{50}, 1431--1451.

\bibitem[{DellaVigna et al.(2012)}]{DellaVigna_et_al_2012}
\textsc{DellaVigna, S., List, J. A., Malmendier, U.} (2012).
\newblock Testing for Altruism and Social Pressure in Charitable Giving.
\newblock \emph{Quarterly Journal of Economics}, \textbf{127}, 1--56.

\bibitem[{Dufwenberg \& Gneezy(2000)}]{Dufwenberg_Gneezy_2000}
\textsc{Dufwenberg, M., Gneezy, U.} (2000).
\newblock Measuring Beliefs in an Experimental Lost Wallet Game.
\newblock \emph{Games and Economic Behavior}, \textbf{30}, 163--182.

\bibitem[{Dworczak \& Pavan(2022)}]{Dworczak_Pavan_2022}
\textsc{Dworczak, P., Pavan, A.} (2022).
\newblock Preparing for the Worst but Hoping for the Best: Robust (Bayesian) Persuasion.
\newblock \emph{Econometrica}, \textbf{90}, 2017--2051.

\bibitem[{Eilat \& Eliaz(2026)}]{Eilat_Eliaz_2026}
\textsc{Eilat, R., Eliaz, K.} (2026).
\newblock Strategic Communication with Negative Reciprocity and Endogenous Preferences.
\newblock \emph{Mimeo}.

\bibitem[{Ellingsen et al.(2010)}]{Ellingsen_et_al_2010}
\textsc{Ellingsen, T., Johannesson, M., Tj{\o}tta, S., Torsvik, G.} (2010).
\newblock Testing Guilt Aversion.
\newblock \emph{Games and Economic Behavior}, \textbf{68}, 95--107.

\bibitem[{Elster(1989)}]{Elster_1989}
\textsc{Elster, J.} (1989).
\newblock Social Norms and Economic Theory.
\newblock \emph{Journal of Economic Perspectives}, \textbf{3}, 99--117.

\bibitem[{Elster(1996)}]{Elster_1996}
\textsc{Elster, J.} (1996).
\newblock Rationality and the Emotions.
\newblock \emph{The Economic Journal}, \textbf{106}, 1386--1397.

\bibitem[{EMA(2005)}]{EMA_2005}
\textsc{European Medicines Agency} (2005).
\newblock Guideline on Data Monitoring Committees.
\newblock \emph{EMEA/CHMP/EWP/5872/03 Corr}.

\bibitem[{FDA(2006)}]{FDA_2006}
\textsc{Food and Drug Administration} (2006).
\newblock Establishment and Operation of Clinical Trial Data Monitoring Committees: Guidance for Clinical Trial Sponsors.
\newblock \emph{Guidance Document}, March.

\bibitem[{Fudenberg \& Tirole(1991)}]{Fudenberg_Tirole_1991}
\textsc{Fudenberg, D., Tirole, J.} (1991).
\newblock Perfect Bayesian Equilibrium and Sequential Equilibrium.
\newblock \emph{Journal of Economic Theory}, \textbf{53}, 236--260.

\bibitem[{Geanakoplos et al.(1989)}]{Geanakoplos_et_al_1989}
\textsc{Geanakoplos, J., Pearce, D., Stacchetti, E.} (1989).
\newblock Psychological Games and Sequential Rationality.
\newblock \emph{Games and Economic Behavior}, \textbf{1}, 60--79.

\bibitem[{Hedlund(2017)}]{Hedlund_2017}
\textsc{Hedlund, J.} (2017).
\newblock Bayesian Persuasion by a Privately Informed Sender.
\newblock \emph{Journal of Economic Theory}, \textbf{167}, 229--268.

\bibitem[{Heese \& Lauermann(2025)}]{Heese_Lauermann_2025}
\textsc{Heese, C., Lauermann, S.} (2025).
\newblock Persuasion and Information Aggregation in Elections.
\newblock \emph{Journal of Political Economy}, \textbf{133}, 3305--3348.

\bibitem[{Kamenica(2019)}]{Kamenica_2019}
\textsc{Kamenica, E.} (2019).
\newblock Bayesian Persuasion and Information Design.
\newblock \emph{Annual Review of Economics}, \textbf{11}, 249--272.

\bibitem[{Kamenica \& Gentzkow(2011)}]{Kamenica_Gentzkow_2011}
\textsc{Kamenica, E., Gentzkow, M.} (2011).
\newblock Bayesian Persuasion.
\newblock \emph{American Economic Review}, \textbf{101}, 2590--2615.

\bibitem[{Kamenica et al.(2021)}]{Kamenica_et_al_2021}
\textsc{Kamenica, E., Kim, K., Zapechelnyuk, A.} (2021).
\newblock Bayesian Persuasion and Information Design: Perspectives and Open Issues.
\newblock \emph{Economic Theory}, \textbf{72}, 701--704.

\bibitem[{Koessler \& Skreta(2023)}]{Koessler_Skreta_2023}
\textsc{Koessler, F., Skreta, V.} (2023).
\newblock Informed Information Design.
\newblock \emph{Journal of Political Economy}, \textbf{131}, 3186--3232.

\bibitem[{Lipnowski \& Mathevet(2018)}]{Lipnowski_Mathevet_2018}
\textsc{Lipnowski, E., Mathevet, L.} (2018).
\newblock Disclosure to a Psychological Audience.
\newblock \emph{American Economic Journal: Microeconomics}, \textbf{10}, 67--93.

\bibitem[{Mariotti et al.(2023)}]{Mariotti_et_al_2023}
\textsc{Mariotti, T., Schweizer, N., Szech, N.,
von Wangenheim, J.} (2023).
\newblock Information Nudges and Self-Control.
\newblock \emph{Management Science}, \textbf{69}, 2182--2197.

\bibitem[{Mathevet et al.(2020)}]{Mathevet_et_al_2020}
\textsc{Mathevet, L., Perego, J., Taneva, I.} (2020).
\newblock On Information Design in Games.
\newblock \emph{Journal of Political Economy}, \textbf{128}, 1370--1404.

\bibitem[{Mertens \& Zamir(1985)}]{Mertens_Zamir_1985}
\textsc{Mertens, J.-F., Zamir, S.} (1985).
\newblock Formulation of Bayesian Analysis for Games with Incomplete Information.
\newblock \emph{International Journal of Game Theory}, \textbf{14}, 1--29.

\bibitem[{Rivera Mora(2024)}]{RiveraMora_2024}
\textsc{Rivera Mora, E.} (2024).
\newblock Mechanism Design with Belief-Dependent Preferences.
\newblock \emph{Journal of Economic Theory}, \textbf{216}, 105782.

\bibitem[{Schweizer \& Szech(2018)}]{Schweizer_Szech_2018}
\textsc{Schweizer, N., Szech, N.} (2018).
\newblock Optimal Revelation of Life-Changing Information.
\newblock \emph{Management Science}, \textbf{64}, 5250--5262.

\bibitem[{Taneva(2019)}]{Taneva_2019}
\textsc{Taneva, I.} (2019).
\newblock Information Design.
\newblock \emph{American Economic Journal: Microeconomics}, \textbf{11}, 151--185.

\bibitem[{Vanberg(2008)}]{Vanberg_2008}
\textsc{Vanberg, C.} (2008).
\newblock Why Do People Keep Their Promises? An Experimental Test of Two Explanations.
\newblock \emph{Econometrica}, \textbf{76}, 1467--1480.

\bibitem[{Weinger(2024)}]{Weinger_2024}
\textsc{Weinger, A.} (2024).
\newblock Donation Levels: Creating Donation Tiers That Drive Revenue.
\newblock \emph{Double the Donation}, May 28.

\bibitem[{Zeng(2026)}]{Zeng_2026}
\textsc{Zeng, Y.} (2026).
\newblock Persuasion of Interacting Receivers.
\newblock \emph{Games and Economic Behavior}, \textbf{158}, 563--583.

\end{thebibliography}
\end{document}